\documentclass[11pt,a4paper]{article}
\pdfoutput=1
\usepackage{graphics}
\usepackage{jheppub}
\usepackage{amsmath,amssymb,amsfonts}
\usepackage{enumitem}
\usepackage{multirow}
\usepackage{array,booktabs}
\usepackage{slashed}
\usepackage[utf8]{inputenc}
\usepackage[dvipsnames]{xcolor}

\usepackage[only,llbracket,rrbracket]{stmaryrd}

\newcommand{\bg}{\bar{\gamma}}
\newcommand{\cE}{\mathcal{E}}      
\newcommand{\cM}{\mathcal{M}}      
\newcommand{\cU}{\mathcal{U}}      
\newcommand{\cW}{\mathcal{W}}      
\newcommand{\cB}{\mathcal{B}}
\newcommand{\cK}{\mathcal{K}}
\newcommand{\cP}{\mathcal{P}}
\newcommand{\cX}{\mathcal{X}}
\newcommand{\cI}{\mathcal{I}}
\newcommand{\cJ}{\mathcal{J}} 
\newcommand{\cC}{\mathcal{C}} 
\newcommand{\cO}{\mathcal{O}}
\newcommand{\cT}{\mathcal{T}} 

\newcommand{\tR}{\tilde{R}} 
\newcommand{\tS}{\tilde{\Sigma}} 

\newcommand{\pn}[1]{U_{#1\mathrm{PN}}}

\newcommand{\pb}[2]{\{#1,#2\}}
\newcommand{\PM}[1]{^{[#1]}}

\newcommand{\rs}{\bar{r}}
\newcommand{\as}{\bar{a}}
\newcommand{\xs}{\bar{x}}
\newcommand{\ys}{\bar{y}}
\newcommand{\ps}{\bar{p}}
\newcommand{\Rs}{\bar{R}}
\newcommand{\Ss}{\bar{\Sigma}}
\newcommand{\Rc}{\check{R}}
\newcommand{\Dc}{\check{\Delta}}

\newcommand{\tth}{\texttt{h}}
\newcommand{\tx}{\mathtt{x}}
\newcommand{\ty}{\mathtt{y}}

\DeclareMathOperator{\arccosh}{arccosh}
\newcommand{\bm}{\bar{m}}

\newcommand{\cons}{\mathrm{cons}}
\newcommand{\Ccons}{\overline C^{\cons}}

\title{Covariant spinning Effective-One-Body model}  

\author[a]{Hojin Lee}
\author[b]{Kanghoon Lee}
\author[a,b]{Sangmin Lee}
\author[b]{Tabasum Rahnuma} 

\affiliation[a]{School of Physics, Korea Institute for Advanced Study, 
\\ 85 Hoegi-ro Dongdaemun-gu, Seoul 02455, Korea}
\affiliation[b]{Quantum Universe Center, Korea Institute for Advanced Study, 
\\ 85 Hoegi-ro Dongdaemun-gu, Seoul 02455, Korea}

\emailAdd{hojinlee@kias.re.kr, kanghoon.lee1@gmail.com,\\ sangminlee@kias.re.kr, tabasum03@kias.re.kr}

\abstract{
We propose a new effective-one-body (EOB) model which realizes global Poincar\'e invariance exactly even if the dynamical input is truncated at a fixed perturbative order. 
It is based on a Lorentz-covariant action with a potential-like scalar function whose arguments are Lorentz-scalars. 
In the spin-less case, our model is equivalent to an earlier model by Damour-Nagar-Placidi-Rettegno, up to a change of coordinates and a gauge condition. 
In the spinning case, our model is the first EOB model to our knowledge that operates entirely in the covariant spin gauge. 
After laying down the kinematics of the model, we illustrate how to incorporate the dynamical information from post-Newtonian, post-Minkowskian and self-force approximations, at low orders in the conservative 
sector.  
We determine the conservative potential for generic mass ratios through 3PM in the spin-less sector, for two Kerr black holes with generic spin orientation to all orders in spin at 1PM, and through quadratic order in spin at 2PM. 
We also derive closed-form probe potentials for a spin-less particle in Kerr and a spinning particle in Schwarzschild at linear order in the probe spin. 
To the orders covered in this paper, the potential function of our model is regular at the threshold between the scattering regime and the bound regime. 
Extending our EOB model to include non-local-in-time effects and dissipation is left for future work. 
}

\begin{document}

\maketitle

\section{Introduction} 

Post-Newtonian (PN) and Post-Minkowskian (PM) expansions are two of the most common approximation schemes for gravitational binaries in general relativity (GR); see 
Refs.~\cite{Blanchet:2013haa,Schafer:2018kuf,Levi:2018nxp,Bjerrum-Bohr:2022blt,Kosower:2022yvp,Buonanno:2022pgc,Goldberger:2022ebt} for modern reviews.
In a fixed reference frame in the sense of special relativity (SR), the two approaches offer Hamiltonians of the form, 
\begin{subequations}
\label{PN-PM} 
   \begin{align}
   \label{H-PN-intro}
    \mbox{(PN):} \quad H &= \frac{\vec{p}_1^2}{2m_1} + \frac{\vec{p}_2^2}{2m_2}  - \frac{Gm_1m_2}{r} \; +\;  H_\text{PN}(\vec{r},\vec{p}_1 ,\vec{p}_2) \,,
    \\
    \mbox{(PM):} \quad H &=  \sqrt{\vec{p}_1^2 + m_1^2} +  \sqrt{\vec{p}_2^2 + m_2^2} \; + \; H_\text{PM}(\vec{r},\vec{p}_1 ,\vec{p}_2) \,,
    \label{H-PM-intro}
\end{align} 
\end{subequations}
where $(\vec{x}_a, \vec{p}_a)$ $(a=1,2)$ are the canonical phase space variables of the two bodies and $\vec{r} \equiv \vec{x}_1 - \vec{x}_2$, $r \equiv |\vec{r}|$. In both approaches, the Hamiltonians are calculated perturbatively. 
Useful as they are, the Hamiltonians above have known drawbacks; we address two.

The first is the coordinate gauge ambiguity, a remnant of the general covariance of GR. The Hamiltonian is defined only up to canonical transformations, 
\begin{align}
    H' \cong H 
    \quad 
    \mbox{iff} 
    \quad 
    H' = e^{\{C, \circ\}} H = H + \{ C , H\} + \frac{1}{2} \{C ,\{ C, H\}\} + \cdots \,, 
\end{align}
where $C$ is assumed to vanish as $G/r \rightarrow 0$. 
The second problem is the lack of manifest Poincar\'e invariance. 
The Hamiltonians in \eqref{PN-PM} can be written down in any reference frame, and Lorentz boosts are expected to connect Hamiltonians in different frames. 
In the PN approach, the $(1+3)$d split is performed at an early stage, so that the boost symmetry is hard to recognize. Only after the Hamiltonian is computed in some gauge is 
the boost generator constructed 
to confirm that the boost symmetry is maintained  \cite{Damour:2000kk}. 
Even in the PM approach, where a direct computation of Poincar\'e invariant scattering observables is feasible, the fixed-frame Hamiltonian in \eqref{H-PM-intro} requires a similar construction of boost generators \cite{Lee:2023nkx,Lee:2023zuu}. 

In this paper, we propose a new variant of the effective-one-body (EOB) approach \cite{Buonanno:1998gg}, which solves the Poincar\'e invariance problem completely 
(in the conservative local-in-time sector), and suggests a gauge choice that alleviates slightly the coordinate gauge problem. 
The Hamiltonian of the EOB approach is organized as 
\begin{align}
\label{H-EOB}
    H_\text{EOB} = M \sqrt{ 1+ 2\nu(H_\text{eff}/\mu -1 ) } \,, 
    \quad 
    M = m_1 + m_2 \,,\quad \mu = \frac{m_1 m_2}{m_1 + m_2} \,,
    \quad 
    \nu = \frac{\mu}{M} \,.
\end{align}
In the probe limit, $\nu \rightarrow 0$, $H_\text{EOB} - M \rightarrow H_\text{eff} - \mu$. It shows that $H_\text{eff}$ can be read off from the spin-less probe motion in a fixed (Schwarzschild or Kerr) background, to all orders in $G$ and the velocity of the probe. To ensure better agreement for a generic mass ratio, more terms are added to $H_\text{eff}$ such that the expansion of $H_\text{EOB}$ matches those of $H_\text{PN}$ or $H_\text{PM}$. 
Thus, EOB combines PN, PM and self-force (SF) 
approximations all in a single unifying framework. 

In the spin-less case, our proposal is a simple Lorentz-covariant action functional: 
\begin{align}
\label{intro-cov-action}
    S = \int d\tau \sum_{a=1,2} \left[ p_{a,\mu} \frac{dx_a^\mu}{d\tau}  - e_a \left( \frac{1}{2} (p_a^2 + m_a^2) + \mu^2 U\right)  \right] \,.
\end{align}
The two bodies share a world-line parameter $\tau$. 
The two Lagrange multipliers $e_{1,2}$ impose the mass-shell constraints:
\begin{align}
\label{mass-shell-U}
    \varphi_a \equiv  \frac{1}{2} (p_a^2 + \bar{m}_a^2) \equiv  \frac{1}{2} (p_a^2 +m_a^2) + \mu^2 U =0  \,, 
\end{align}
deformed by the same ``potential'' $U$. 
The normalization renders $U$ dimensionless and simplifies subsequent equations.
The first-class consistency $\{ \varphi_1, \varphi_2\} =0$ puts restrictions on $U$. 
Under the restrictions, 
the potential $U$ becomes a function of some Lorentz scalars (to be specified in later sections) 
such that 
all Poincar\'e generators including the boost generators 
follow directly from the action functional as Noether charges. 
In the COM frame, the constraint reduces to the isotropic energy-dependent mass shell familiar from the impetus formula and the energy gauge of EOB \cite{Damour:2017zjx,Kalin:2019rwq,Bjerrum-Bohr:2019kec,Damour:2019lcq,Damour:2022ybd}. 
Within the EOB approach, what is new is its covariant completion:
the same $U$ determines the dynamics and Poincar\'e generators in any frame. 
In particular, the Hamiltonian and the boost generators are
\begin{align}
\label{main-non-spin-intro}
     H = \cE_1 + \cE_2 \,,
    \quad 
    \vec{G} = \cE_1 \vec{x}_1 + \cE_2 \vec{x}_2 \,, 
    \qquad
    \cE_a = (\vec{p}_a^{\,2} + m_a^2 + 2\mu^2 U)^{1/2} \,.
\end{align}

A short historical remark. The idea of describing a relativistic two-body problem using a common potential has a long history. Restricting our attention to works after Dirac's formulation of constrained Hamiltonian dynamics, Todorov's work \cite{Todorov:1976,Fiziev:2000mh} appears to be the closest to ours. See also Refs.~\cite{Brezin:1970zr,Komar:1978hd,Rizov:1984uk,Crater:1997hn,Droz-Vincent:2010vxi}. 

One of the Lorentz scalars entering $U$, called $\ell$, 
reduces to $ \vec{r} \cdot \vec{p} = r\,p_r$ in the COM frame. 
In the PM literature, the isotropic gauge in which $H_\text{COM}$ is free of $p_r$ is popular since the relation to amplitude methods becomes transparent in this gauge. We will show that, 
for spin-less binaries, the requirement that $U$ be independent of $\ell$ fixes the coordinate gauge uniquely in the perturbative PM expansion, extending the COM isotropic gauge to an arbitrary frame.

Our $U$-based EOB approach (UEOB) extends to spinning binaries straightforwardly, through the same dressed masses. The phase space is constructed from the Hanson-Regge spherical top model \cite{Hanson:1974qy} supplemented with 
spin-gauge constraints of Refs.~\cite{Steinhoff:2015ksa,Kim:2021rda,Kim:2026bqi}. 
Again the mass-shell constraints are dressed by a single scalar function $U$ as in \eqref{mass-shell-U}. 
A notable difference from the spin-less case is that the (Pauli-Lubanski) spin vectors contribute more Lorentz scalars to $U$. 
Consequently, $U$ being independent of $\ell$ no longer fixes the coordinate gauge completely. We will discuss the residual gauge ambiguity. 

While we do not attempt to compare systematically our UEOB with other EOB models 
(see {\it e.g.} Refs.~\cite{vandeMeent:2023ols,Khalil:2023kep,Nagar:2023zxh,Buonanno:2024byg}), we note that in the spin-less case, our model is equivalent to a recent model based on a Lagrange multiplier (LEOB) \cite{Damour:2025uka}. 
A canonical transformation in the extended phase space including the time coordinate is needed to establish the equivalence. 
    
The novelty of our UEOB is much more pronounced for spinning binaries. 
To the best of our knowledge, all standard two-body spinning EOB models (see Refs.~\cite{Rettegno:2023ghr,Albanesi:2025txj,Gamboa:2026jht,Pompili:2026yxq} and references therein) are formulated in terms of canonical Pryce–Newton–Wigner (PNW) spin variables, 
even when covariant Tulczyjew–Dixon (TD) spin variables are used at an intermediate stage in PM scattering and test-body EOB mappings \cite{Bini:2017xzy,Bini:2018ywr,Vines:2017hyw,Vines:2018gqi}. 
The Lorentz-invariant nature of the potential $U$ in UEOB strongly favors covariant spin variables. While the transformation between the two types of spin variables (in flat spacetime) is straightforward, we will show that the covariant spin description reveals hidden simplicity not uncovered in earlier work.

A notable feature of UEOB is that it cleanly separates kinematics from dynamics. 
On the kinematics side, two issues remain in the spinning case: the residual coordinate gauge and the condition $\bar{m}_a^2 > 0$ required by our spin gauge.
For dynamics, UEOB must follow the same path as earlier EOB models: incorporate perturbative data from PN/PM/SF computations. 
In the current paper, we restrict attention to the conservative sector at low PM orders (through 3PM without spin and 2PM with spin), before non-local-in-time conservative (tail) effects enter at 4PM. 
Higher order terms and dissipative effects are left for future work. 

Even at low orders, especially in the spinning case, the Lorentz-invariant organization of terms makes UEOB look different from other EOB models. A reassuring feature of $U$, to be emphasized repeatedly in this paper, is that the scattering domain and the bound domain are smoothly connected to the orders considered here.

The rest of this paper is organized as follows. 
In Section~\ref{sec:kin-no-spin}, we present the manifestly covariant action \eqref{intro-cov-action} and study its properties. The world-line gauge fixing in a particular reference frame reproduces the Poincar\'e generators of Refs.~\cite{Lee:2023nkx,Lee:2023zuu}. 
In Section~\ref{sec:dyn-no-spin}, we explain how to fix perturbatively some terms in $U$. A probe motion in a Schwarzschild background is used to fix the 0SF terms, which suffice to fix all 1PM and 2PM terms. The 3PM-1SF terms are added by matching with the 3PM radial action. The matching can also be done from the PN perspective. 
In Section~\ref{sec:kin-spin}, we extend our UEOB model to include spin. The model is still described by the potential $U$, but spins contribute more Lorentz-scalar arguments to $U$. 
Section~\ref{sec:dyn-spin} shows how to fix low order terms in $U$. The 0SF data are extracted from two distinct source-probe configurations: a spin-less probe in Kerr metric and a spinning probe in Schwarzschild metric. The 1PM exact-in-spin results are imported from the corresponding Hamiltonian of Ref.~\cite{Chung:2020rrz}. At 2PM, we determine the terms linear and quadratic in spins, through the Magnusian matching using the results of Ref.~\cite{Bohnenblust:2024hkw}. 
We close the paper with a brief discussion in Section~\ref{sec:discussion}.
Appendix~\ref{sec:poincare} presents a bottom-up construction of the UEOB model based on the Poincar\'e algebra. Other appendices provide technical aspects of the arguments in the main text. 

Our conventions for the flat metric and Levi-Civita tensor are
\begin{align}
    \eta_{\mu\nu} = \operatorname{diag}(-,+,+,+) \,,
    \quad 
    \epsilon_{0123} = +1 \,. 
\end{align}
Other conventions will be defined as needed.

\section{Kinematics without spin} \label{sec:kin-no-spin}

\subsection{Covariant action and constraint algebra} \label{no-spin-top-down}

For a spin-less binary, the phase space variables are four-vectors 
with the Poisson brackets, 
\begin{align}
\label{eq:PB-xp-cov}
     \pb{x_a^\mu}{p_{b,\nu} }=\delta_{ab}\,\delta^\mu{}_\nu \qquad     (a, b=1,2)  \,.
\end{align}
It is useful to introduce some covariant combinations, 
\begin{align}
\label{eq:rstar}
\begin{split}
    &P^\mu = p_1^\mu  + p_2^\mu \,,
    \quad 
    \cM^2 = - P^\mu P_\mu \,,
\quad 
    \Pi^{\mu\nu} = \eta^{\mu\nu} +\frac{P^\mu P^\nu}{\cM^2}\,,
    \quad 
    \ps^\mu = \frac{1}{2} \Pi^{\mu\nu} (p_1 - p_2)_\nu \,,
    \\ 
    &x^\mu = (x_1 - x_2)^\mu \,,
    \quad 
    \xs^\mu = \Pi^\mu{}_\nu  x^\nu \,,
    \quad 
    \rs = (\xs^2)^{1/2} \,,
    \quad 
    \ell = \ps \cdot \xs \,, 
\end{split}
\end{align}
and some functions of $\cM$ only, 
\begin{align}
\label{bg-h}
\begin{split}
    &\bg \equiv \frac{\cM^2-m_1^2-m_2^2}{2m_1m_2} \,,
    \quad 
    h \equiv \frac{\cM}{M} = \sqrt{1+ 2\nu(\bg-1)} \,,
    \\
    &p_\infty^2 \equiv \frac{m_1^2 m_2^2}{\cM^2}(\bg^2-1) = \frac{\mu^2}{h^2}(\bg^2-1) \,. 
\end{split}
\end{align}
Our proposal for the covariant action functional is 
\begin{align}
\label{eq:action-cov}
    S = \int d\tau \sum_{a=1,2} \left[ p_{a,\mu} \frac{dx^\mu_a}{d\tau} - e_a \varphi_a \right] \,, 
\end{align}
where $e_a$ are the Lagrange multipliers imposing the constraints
\begin{align}
    \varphi_a = \frac{1}{2} (p_a^2 + m_a^2) + \mu^2 U = \frac{1}{2} (p_a^2 + \bar{m}_a^2) = 0\,. 
\end{align}
The interaction $U$ is common to both mass-shell constraints.
It depends on the positions only through $x^\mu$, and only through Lorentz scalars, so \eqref{eq:action-cov} is invariant under the Poincar\'e group acting on each $x_a^\mu$, $p_a^\mu$ as on a point and on a four-vector. The Noether charges are 
\begin{align}
   P^\mu = \sum_a p_a^\mu \,, \quad 
   M^{\mu\nu}=\sum_a(x_a^\mu p_a^\nu-x_a^\nu p_a^\mu)   \,.
\end{align}
Covariant constrained systems of this type, with a common interaction in both constraints, have been considered in Refs.~\cite{Todorov:1976,Fiziev:2000mh,Brezin:1970zr,Komar:1978hd,Rizov:1984uk,Crater:1997hn,Droz-Vincent:2010vxi}.

\paragraph{First-class constraints} Since $\pb{p_1^2}{p_2^2}=0$ and $\pb{U}{U}=0$, we have
\begin{equation}
\pb{\varphi_1}{\varphi_2} = \frac{\mu^2}{2} \pb{p_1^2-p_2^2}{U} 
= -\mu^2 \left( p_1^\nu \frac{\partial}{\partial x_1^\nu} - p_2^\nu \frac{\partial}{\partial x_2^\nu} \right) U \,. 
\end{equation}
It is easy to check that 
\begin{align}
   \left( p_1^\nu \frac{\partial}{\partial x_1^\nu} - p_2^\nu \frac{\partial}{\partial x_2^\nu} \right)  x^\mu = P^\mu \,.
\end{align}
The same transformation leaves $P^\mu$, $\ps^\mu$ and $\xs^\mu$ unchanged. Thus, 
$\pb{\varphi_1}{\varphi_2} = 0$ 
provided that $U$ is a function of Lorentz invariants of $P^\mu$, $\ps^\mu$ and $\xs^\mu$:
\begin{align}
\label{U-cU-cov}
    U(x, p_1,p_2) = \cU(\cM,\rs,\ell) \,.
\end{align}
Strictly speaking, the first-class condition alone also allows $\ps^2$ as arguments. However, as we will see below, 
the weak equality $\ps^2 \approx p_\infty^2(\cM) - 2\mu^2 U$ under the constraint $\varphi_-=0$ allow us to bring $U$ back to the form in \eqref{U-cU-cov}. 

\paragraph{$\ell$-free gauge} 

In the COM frame, $\ell$ reduces to $(\vec{p}\cdot\vec{r})$. 
In the PM literature, $H_\text{COM}$ being independent of $(\vec{p}\cdot\vec{r})_\text{COM}$ is called the isotropic gauge. 
Generalizing it away from the COM frame, we require that $U$ be independent of $\ell$, and call this the $\ell$-free gauge:
\begin{align}
    U(x, p_1,p_2)_{\ell\text{-free}} = \cU(\cM,\rs) \,.
\end{align}
In the spin-less case, it is possible to show that this gauge choice determines $\cU$ uniquely.
We will come back to this issue in Section~\ref{sec:coord-uniqueness}.

\paragraph{Reparametrization} 

For a single probe particle, $\varphi = \frac{1}{2} (p^2 +m^2)$ is the gauge generator associated with the world-line reparametrization symmetry. 
In our action \eqref{eq:action-cov}, the two bodies share the same world-line parameter $\tau$ but have two separate gauge generators $\varphi_a$. 
Define the two linear combinations, 
\begin{align}
\label{varphi-minus}
\varphi_+ \equiv  \frac{1}{2}(\varphi_1 + \varphi_2) \,,
\quad \varphi_- \equiv \varphi_1 - \varphi_2 = \frac{1}{2} (p_1^2 -p_2^2 + m_1^2-m_2^2) \,.
\end{align}
Intuitively, $\varphi_+$ accounts for the overall reparametrization. 
The relative generator $\varphi_-$ 
induces a relative shift of the two clocks and is related to the choice of an inertial frame.
Introducing $e_+ = e_1 + e_2$ and $e_- = \frac{1}{2} (e_1 - e_2)$, we can write 
\begin{align}
    e_1 \varphi_1 + e_2 \varphi_2 = e_+ \varphi_+ + e_- \varphi_- =  e_+ \tilde{\varphi}_+ + \tilde{e}_- \varphi_- \,, 
\end{align}
where 
\begin{align}
\label{CU-cov}
    \tilde{\varphi}_+ \equiv \varphi_+ - \left(\frac{m_1^2-m_2^2-\varphi_-}{2\cM^2} \right)\varphi_- = \frac{1}{2} \ps^2  + \mu^2 U - \frac{\mu^2}{2h^2} (\bg^2-1) 
\end{align}
is the energy shell condition of the relative motion,  
and $\tilde{e}_-$ denotes the compensating shift:
\begin{align}
 \tilde{e}_- \equiv   e_- + e_+\frac{m_1^2-m_2^2-\varphi_-}{2\cM^2} \,.
\end{align}
Since we already required that $\{\varphi_- , U\} = 0$, 
$\{\tilde{\varphi}_+, \varphi_-\}=0$ holds strongly, and we may write the action as 
\begin{align}
\label{eq:action-cov-pm}
    S_\text{cov} = \int d\tau \left[\sum_{a=1,2}  p_{a,\mu} \frac{dx^\mu_a}{d\tau} - e_+ \tilde{\varphi}_+ - \tilde{e}_- \varphi_- \right] \,.
\end{align}
The values of $e_a$ are a matter of gauge-fixing of the reparametrization.

\paragraph{Canonical coordinates on the Poincar\'e-invariant sector} 

For later convenience, we define Lorentz-scalar coordinates on the Poincar\'e-invariant sector of the phase space. 
Any Poincaré-invariant phase-space function $F$ obeys 
\begin{align}
    \{F, P^\mu\} = 0 \quad \mbox{and} \quad \{F, M^{\mu\nu}\} = 0, 
\end{align} 
so it depends on $(x_a^\mu, p_a^\mu)$ solely through Lorentz scalars built from the three four-vectors $(x^\mu, p_1^\mu, p_2^\mu)$. 
Three four-vectors have $12$ components, and the Lorentz group, of dimension $6$, acts on generic triples without continuous stabilizer. This leaves $12-6=6$ independent scalars, for which one may take the six inner products of $(x^\mu, p_1^\mu, p_2^\mu)$. No parity-odd scalar exists, since $\epsilon_{\mu\nu\rho\sigma}$ needs four independent vectors. 
We choose the six invariants 
\begin{align}
\label{eq:six_invariants}
\begin{split}
   \cM, \quad  \cJ^2 \equiv \ps^2\rs^2-\ell^2 \,, 
   \quad
   \mathcal{K} \equiv \frac{\ps^2}{2\mu}, \quad 
   \mathcal{T} \equiv \frac{\ell}{2\mathcal{K}} \,,
    \quad 
   \varphi_- \,,
   \quad 
   \tau_\text{rel} \equiv -\frac{x\cdot P}{\cM^2} \,.
\end{split}
\end{align}
Here $\cJ$ reduces to the magnitude of the orbital angular momentum in the COM frame, $\cK$ is the kinetic energy of the relative motion, and $\cT$ is the time conjugate to $\cK$. 
The 6-scalar Poisson algebra factorizes cleanly into three mutually commuting sectors:
\begin{equation}
  \{\tau_\text{rel}, \varphi_- \} = 1 , \qquad
  \{\cT, \cK\} = 1 , \qquad
  \text{all other brackets vanish.}
  \label{eq:six_algebra}
\end{equation}
In addition, we define the impact vector as
\begin{align}
\label{eq:def-impact}
 b^\mu=\xs^\mu-\frac{\cT}{\mu} \ps^\mu \,, 
 \qquad 
 b\cdot \ps = 0 \,,
 \qquad 
 b = \sqrt{b^2} = \frac{\cJ}{\sqrt{2\mu \mathcal{K}}} \,.
\end{align}
The flow generated by $\cK$ describes free relative motion: it advances $\cT$ at unit rate and leaves $b^\mu$ and $\ps^\mu$ fixed. Hence $b$ is the impact parameter of the free trajectory and $\cT$ is the time measured from closest approach.

\subsection{Equation of motion and equal-time reduction}

In the $\ell$-free gauge, the covariant EoM derived from \eqref{eq:action-cov} is 
\begin{subequations}
  \label{eq:eom-cov}
\begin{align}
\label{eom-cov-x}
      \frac{dx_a^\mu}{d\tau} &= e_a p_a^\mu - \mu^2 e_+ \left[ \frac{P^\mu}{\cM} \partial_{\cM} \,\cU  - \frac{x\cdot P}{\cM^2}\frac{\xs^\mu}{\rs}\partial_{\rs} \cU\right]\,,
    \\
    \frac{dp_1^\mu}{d\tau} &= - \frac{dp_2^\mu}{d\tau}  = - \mu^2 e_+\frac{\xs^\mu}{\rs}\partial_{\rs} \cU \,.
    \label{eom-cov-p}
\end{align}  
\end{subequations}
Clearly, $P^\mu$ is conserved.  Since $P\cdot \xs = 0$,  
$p_1 \cdot \xs = -p_2 \cdot \xs = \ps \cdot \xs$, so that
\begin{align}
\begin{split}
     \frac{d }{d\tau} \left( \frac{1}{2}p_a^2 \right) &= - \mu^2 e_+\frac{\ps \cdot \xs}{\rs} \partial_{\rs} \cU \,,
    \\
    \frac{d }{d\tau} \cU &= \frac{dx_\mu}{d\tau} \frac{\xs^\mu}{\rs} \partial_{\rs} \cU = + e_+\frac{\ps \cdot \xs}{\rs} \partial_{\rs} \cU \,.
\end{split}
\end{align}
It follows that $d\varphi_a/d\tau =0$; the EoM is compatible with the constraints $\varphi_a =0$.
It is also straightforward to check the conservation of the global Lorentz charges, 
\begin{align}
    \frac{d}{d\tau} M^{\mu\nu} = 0 \,. 
\end{align}

 We see from \eqref{eq:eom-cov} that the relative orbit $(\xs^\mu, \ps^\mu)$ depends only on $e_+$, 
\begin{align}
\label{EoM-relative}
    \frac{d \xs^\mu}{d \tau}= e_{+} \ps^\mu  \,, 
    \qquad 
    \frac{d \ps^\mu}{d \tau}=- \mu^2 e_{+}\frac{\xs^\mu}{\rs} \partial_{\rs} \mathcal{U} \,. 
\end{align}
To see the role of $\tilde{e}_-$, note that 
\begin{align}
    \frac{d(x \cdot P)}{d \tau}= e_1 \, p_1 \cdot P-e_2\, p_2 \cdot P \approx - \mathcal{M}\left(e_1 \mathcal{E}_{1, \mathrm{C}}-e_2 \cE_{2, \mathrm{C}}\right) \,,
\end{align}
where $\cE_{a,\text{C}}$ are the Lorentz-invariant expressions for the dressed COM energies:
\begin{align}
    \cE_{1, \mathrm{C}} \equiv\frac{
\cM^2+m_1^2-m_2^2}{2 \cM} \approx - \frac{p_1 \cdot P}{ \cM} \,,
    \quad 
       \cE_{2, \mathrm{C}} \equiv \frac{\cM^2-m_1^2+m_2^2}{2 \cM} \approx - \frac{p_2 \cdot P}{ \cM} \,.
\end{align}
The weak equality $(\approx)$ holds on the constraint surface:   $\varphi_- = 0$. 
Next we note that 
\begin{align}
\tilde{e}_{-} & \approx e_{-}+e_{+} \frac{m_1^2-m_2^2}{2\mathcal{M}^2} 
 = \frac{1}{\mathcal{M}}\left(e_1 \mathcal{E}_{1, C}-e_2 \mathcal{E}_{2, C}\right) .
\end{align}
Consequently, 
\begin{align}
\label{eq:drift}
    \frac{d(x \cdot P)}{d \tau} \approx-\mathcal{M}^2 \,\tilde{e}_{-} \,.
\end{align}
Hence $\tilde{e}_-$ controls the drift of the relative COM coordinate time $\cM \tau_\text{rel} = -(x\cdot P)/\cM$. 

One interesting choice of $e_a$ is the ``quasi-Newtonian'' gauge, 
\begin{align}
\label{quasi-N-first}
    e_a = \frac{1}{m_a} \quad \Longrightarrow \quad e_+ = \frac{1}{\mu}\,. 
\end{align}
In this gauge, asymptotically $(\rs \rightarrow\infty)$ $\dot{x}_a \rightarrow p_a/m_a$, so $\tau$ is simultaneously the asymptotic proper time of both bodies. 
The relative EoM \eqref{EoM-relative} now reads
\begin{align}
\label{EoM-relative-re}
    \frac{d \xs^\mu}{d \tau}= \frac{1}{\mu} \ps^\mu  \,, 
    \qquad 
    \frac{d \ps^\mu}{d \tau} = - \mu \frac{\xs^\mu}{\rs} \partial_{\rs} \mathcal{U} \,, 
\end{align}
justifying the name quasi-Newtonian. To push the analogy further, we note that 
\begin{align}
\label{q-Newton-final}
   \mathcal{H} \equiv  \frac{1}{\mu} \tilde{\varphi}_+ = \cK  - \cK_\infty + \mu U  \,,
   \quad
   \cK_\infty \equiv \frac{p_\infty^2}{2\mu} = \frac{\mu}{2h^2} (\bg^2-1) \,, 
\end{align}
with $\cK$ defined in \eqref{eq:six_invariants}. So, $\cK$ is the kinetic energy and $\mu U$ is the potential energy of the relative motion. 

A slight disadvantage of the quasi-Newtonian gauge is that, for $m_1\neq m_2$, $x\cdot P$ drifts linearly in time according to \eqref{eq:drift}.
To avoid drift, we set 
\begin{align}
\label{e-drift-free}
   e_1=\frac{\mathcal{E}_{2, C}}{\mathcal{M}} e_{+}, \quad e_2=\frac{\mathcal{E}_{1, C}}{\mathcal{M}} e_{+} \,.
\end{align}
We still have the freedom to choose $e_+$.

\paragraph{Equal-time reduction - 1} 

Define the two Lorentz-scalar clocks
\begin{align}
    t_a=-\frac{P \cdot x_a}{\mathcal{M}} \,.
\end{align}
In the COM frame $t_a = x_a^0$. Contracting \eqref{eom-cov-x} with $(-P_\mu/\cM)$, we obtain 
\begin{align}
    \frac{d t_a}{d \tau}= e_a \cE_{a, C}- \mu^2 e_{+} \partial_{\mathcal{M}} U \,.
\end{align}
The term proportional to $\partial_{\rs}U$ drops out by orthogonality.
In the drift-free gauge \eqref{e-drift-free}, setting $t_1=t_2=t$ gives
\begin{align}
\label{t-tau-cov}
    \frac{d t}{d \tau}= e_{+}\left(\frac{\mathcal{E}_{1, C} \mathcal{E}_{2, C}}{\mathcal{M}}-\mu^2 \partial_{\mathcal{M}} U\right) \,.
\end{align}

\paragraph{Equal-time reduction - 2} 

For completeness, and to prepare for the spinning case, we discuss the Dirac-bracket approach to the equal-time reduction. 
The gauge-fixing functions, conjugate to the generators $\varphi_a$, are
\begin{align}
    \chi_a \equiv x^0_a - t 
    \qquad (a=1,2) \,. 
\end{align}
The matrix $A_{ab} = \pb{\chi_a}{\varphi_b}$ on the constraint surface $(\varphi_a = 0 = \chi_a)$ has 
\begin{equation*}
\det A=p_1^0p_2^0 \left(1-\mu^2\sum_{a=1,2}\frac{1}{p_a^0}\frac{\partial U}{\partial p_a^0}\right) \,,
\end{equation*}
so that $A_{ab}$ is invertible in the perturbative regime. 
The Dirac bracket is 
\begin{align}
    \{ F, G \}_* = \{ F, G\} - \{F, \varphi_a\}(A^{-1})^{ab} \{\chi_b,G\} + \{G, \varphi_a\}(A^{-1})^{ab} \{\chi_b,F\} \,.
\end{align}
Since
$\pb{\vec x_a}{\chi_b}=0 = \pb{\chi_b}{\vec p_a}$,
the reduced variables $(\vec x_a,\vec p_a)$ remain canonical. On the gauge slice, 
\begin{align}
   \sum_ap_{a\mu}dx_a^\mu=\sum_a\vec p_a\cdot d\vec x_a-(p_1^0+p_2^0)\,dt \,, 
\end{align} 
so the reduced Hamiltonian is 
\begin{align}
    H=p_1^0+p_2^0 = \cE_1 +\cE_2 \,.
\end{align} 
The boost charge restricted to the gauge slice is also as expected, 
\begin{equation}
M^{i0}=\sum_a\big(x_a^ip_a^0-x_a^0p_a^i\big)=\cE_1x_1^i+\cE_2x_2^i-t P^i = (\vec{G} - t \vec{P})^i \,. 
\end{equation}
Conversely, given the ansatz \eqref{main-non-spin-intro} for $H$ and $\vec{G}$ with a common $U$, the Poincar\'e algebra alone forces $U$ to take the form \eqref{U-cU-cov}, as we show in Appendix~\ref{sec:poincare} without reference to the covariant action. The appendix also relates $\vec{G}$ to the 1PM and 2PM boost generators of Refs.~\cite{Lee:2023nkx,Lee:2023zuu}, and gives the explicit map between $U$ and the fixed-frame Hamiltonian through 3PM.

\paragraph{No-interaction theorem}
The theorem of Currie, Jordan and Sudarshan \cite{Currie:1963rw} states that if the positions are canonical and transform under boosts as events on world-lines, then the particles move freely. The world-line condition reads 
\begin{align}
    \pb{x_a^i}{G^j}=x_a^j\pb{x_a^i}{H}:
\end{align}
a boost followed by the time translation that restores simultaneity. Free particles satisfy it. 
For $\vec G=\sum_b\cE_b\vec x_b$ and $H=\sum_b\cE_b$, the canonical brackets give instead
\begin{equation}
\pb{x_1^i}{G^j}-x_1^j\pb{x_1^i}{H}= (x_2^j-x_1^j) \{x_1^i,\cE_2\}  = (x_2^j-x_1^j)  \frac{\mu^2}{\cE_2}\,\frac{\partial U}{\partial p_{1,i}},
\end{equation}
and similarly for body 2. 
Only the cross term survives: each body's own energy satisfies the world-line condition,
and the obstruction is $\{\vec x_1,\mathcal E_2\}\neq0$, which is nonzero whenever $U$
depends on the momenta, as it must through $\mathcal M$, $\rs$ and $\ell$. In the covariant
language of this section, a boost tilts the slice $x_1^0=x_2^0=t$, and restoring it requires a
reparametrization of body~2 generated by $\varphi_2$. Since $\varphi_2$ contains $U(p_1,\dots)$,
this flow also displaces $x_1^\mu$. The covariant positions do transform as four-vectors, but
the event that the equal-time gauge assigns to body~1 depends on the parametrization of
body~2. The construction thus keeps canonical positions and Poincar\'e invariance, and gives up
the world-line condition, consistently with the theorem.

\subsection{COM action and equivalence to LEOB}

\paragraph{COM action} 

Fixing the relative time by setting $t_1=t_2$, $\varphi_- = 0$ and imposing $\vec{P}= 0$ yields the COM action: 
\begin{align}
\label{COM-action-U}
    S = \int d\tau\left[ \vec{p} \cdot \frac{d\vec{r}}{d\tau} - H\frac{dt}{d\tau} - e_U \,\cC_U \right] \,. 
\end{align}
Here, $\vec{r}$ and $\vec{p}$ are the spatial components of $\bar{x}^\mu$ and $\bar{p}^\mu$, respectively. In the COM frame, $\cM = H$ and $\rs = r \equiv |\vec{r}|$. $H$ is regarded as an independent variable in an extended phase space, conjugate to $(-t)$. 
The Lagrange multiplier is renamed: $e_U = e_+$. 
The energy shell \eqref{CU-cov} in the COM frame is denoted by  
\begin{align}
\label{U-shell}
    \cC_U \equiv \tilde{\varphi}_+|_\text{COM} =  \frac{1}{2} \vec{p}^{\,2} + \mu^2 \cU(H,r) - \frac{1}{2} p^2_\infty(H)  \approx 0 \,,
    \quad 
    p^2_\infty(H) = \frac{m_1^2 m_2^2}{H^2}(\bar{\gamma}^2-1) \,.
\end{align}
The variation of the action \eqref{COM-action-U} gives 
\begin{align}
\label{eom-com}
    \frac{d\vec{r}}{d\tau} = e_U \vec{p} \,,
    \quad 
     \frac{d\vec{p}}{d\tau} = - \mu^2 e_U\vec{\nabla}_r\, \cU \,,
     \quad 
     \frac{dt}{d\tau} = - e_U \partial_H \cC_U\,,
     \quad 
     \frac{dH}{d\tau} = 0 \,,
     \quad 
     \mathcal{C}_U = 0 \,.
\end{align}
The equation for $dt/d\tau$ agrees with \eqref{t-tau-cov}, thanks to the useful identity
\begin{align}
    \frac{d p_{\infty}^2}{d \mathcal{M}}=\frac{2 \mathcal{E}_{1, C} \mathcal{E}_{2, C}}{\mathcal{M}} \,,
\end{align}
which follows immediately from the definition of $p_\infty^2$. 

The world-line reparametrization invariance still requires a gauge-fixing. In the physical time gauge, $\tau = t$, define 
\begin{align}
\label{eq:2D}
    D \equiv - \partial_H \cC_U = \frac{1}{2} \frac{dp_\infty^2}{dH} - \mu^2 \partial_H \cU(H,r) \,.
\end{align}
As long as $D\neq 0$, we can set $e_U=1/D$ such that the EoM becomes 
\begin{align}
\label{D-eom-com}
    \frac{d\vec{r}}{dt} = \frac{1}{D} \vec{p}\,,
    \qquad 
     \frac{d\vec{p}}{dt} = - \frac{\mu^2}{D} \vec{\nabla}_r\, \cU \,.
\end{align}
Since $H$ is conserved, $\cU$ and $D$ evolve in time through $r$ only. 

The gauge $e_U=1/\mu$ avoids the $1/D$, and gives the evolution in fictitious time $\tau$:
\begin{align}
\label{COM-probe-gauge}
 \frac{d\vec r}{d\tau}=\frac{\vec p}{\mu}\,,
 \qquad
\frac{d\vec p}{d\tau}=-\mu\vec\nabla_r\,\mathcal U\,,
\qquad
\frac{dt}{d\tau}=\frac{D}{\mu}\,.
\end{align}
The EoM for $(\vec{r},\vec{p})$ looks Newtonian with $\mu U$ being the potential. 

\paragraph{Equivalence to LEOB}

In the COM frame, our action functional \eqref{COM-action-U} is equivalent 
to that of the Lagrange-multiplier-based EOB (LEOB) model of Ref.~\cite{Damour:2025uka}. 
The energy shell condition \eqref{U-shell} should be matched with that of  
the LEOB model. The latter uses a condition natural for a single probe particle, 
\begin{align}
\label{CL-LEOB}
\cC_L= (\vec{p}{\,'})^2 + \cW(H, r') - \mu^2(\bg^2-1) = 0  \,. 
\end{align}
This relation assumes an isotropic representation of LEOB, whereas Ref.~\cite{Damour:2025uka} mostly uses the Just-Schwarzschild gauge in the spin-less sector. 
To map our variables $(\vec{r},\vec{p})$ to the EOB variables $(\vec{r}{\,'}, \vec{p}{\,'})$ 
with the same values of $H$ (or $\bg$), 
we apply the scaling
\begin{align}
    \vec{p}{\,'} = h \vec{p} \,,
    \quad 
     \vec{r}{\,'} = \frac{1}{h} \vec{r} \,, 
     \qquad 
     \cW(H,r') = 2\mu^2 h^2\, \cU(H,r) \,. 
\end{align}
The scaling preserves the orbital angular momentum $\vec{L} = \vec{r} \times \vec{p}$. 
To show that the two approaches describe the same dynamics, 
we perform the change of variable inside the action functional, 
\begin{align}
\label{action-transf}
\begin{split}
    S &= \int \left[ \vec{p} \cdot d\vec{r} - H dt  - e_U\cC_U d\tau\right]       
    \\
    &= \int \left[ \frac{1}{h}\vec{p}{\,'} \cdot d\left( h\vec{r}{\,'}\right) - H dt  - e_U\cC_U d\tau\right] 
    \\
        &= \int \left[ \vec{p}{\,'}\cdot d\vec{r}{\,'} + \frac{dH}{H} (\vec{p}\cdot \vec{r})- H dt  - e_U\cC_U d\tau\right]   \,.
\end{split}
\end{align}
A further change of variables, 
\begin{align}
    t' = t + \frac{\vec{r}\cdot \vec{p}}{H} \,,
    \quad 
    e_L = \frac{1}{2h^2} e_U \,,
    \quad 
    \cC_L = 2h^2 \cC_U \,,
\end{align}
takes $S$ to the LEOB side, 
\begin{align}
    S = \int \left[ \vec{p}{\,'}\cdot d\vec{r}{\,'} - H dt'  - e_L \cC_L d\tau + d (\vec{p}\cdot \vec{r})\right]  \,.
\end{align}
The last total derivative term does not affect the EoM. Thus we have shown that our model is equivalent to LEOB, although the physical interpretation of the variables deserves some caution. 
A separate discussion is needed for how a coordinate-gauge choice in one model translates to the other side.

\subsection{Coordinate gauge and uniqueness} 
\label{sec:coord-uniqueness}

In the $\ell$-free gauge, the potential admits the PM expansion
\begin{equation}
  \cU(\cM, \rs) = \frac{1}{h} \sum_{n \ge 1} \left(\frac{GM}{\rs}\right)^n u_n(\bar{\gamma}) \,.
  \label{eq:PM_U}
\end{equation}

\paragraph{Uniqueness without spin} 

Suppose that two potentials $\cU$ and $\cU'$ of the form \eqref{eq:PM_U} are related by a Poincar\'e-invariant canonical transformation $e^{\{C,\circ\}}$, up to a redefinition of the einbeins $e_a$. We assume that the generator $C = \sum_{k\ge 1} C^{[k]}$, with $C^{[k]} = \cO(G^k)$, is regular: each $C^{[k]}$ is smooth wherever $\rs > 0$, including the head-on configurations. Then $\cU' = \cU$ to all orders in $G$. The only transformations left are world-line reparametrizations and flows generated by functions of $\cM$ alone. 

The reason is simple. Let $n$ be the lowest order at which the two potentials may differ, with $\delta u_n = u'_n - u_n$. 
Recall $\cT$ and $b$ from \eqref{eq:six_invariants} and \eqref{eq:def-impact}. On a free trajectory, $2\mu\cK = p_\infty^2$.
Once the trivial transformations at lower orders are removed, the leading generator $C^{[n]}$ should satisfy, along every free trajectory, 
\begin{align}
\label{eq:uniqueness-sketch}
    \frac{\partial C^{[n]}}{\partial \cT} = \frac{\mu}{h} \left(\frac{GM}{\rs}\right)^n \delta u_n(\bg) \,, 
    \qquad 
    \rs^2 = b^2 + \left(\frac{p_\infty}{\mu}\right)^2 \cT^2 \,.
\end{align}
By dimensional analysis and regularity, $C^{[n]}$ is bounded by a constant times $\rs^{\,1-n}$ at fixed momenta. 
For $n\ge 2$, it vanishes at both ends of the trajectory, whereas the integral of the right-hand side over $\cT$ is a non-zero multiple of $\delta u_n/b^{n-1}$. Hence $\delta u_n = 0$. 
For $n=1$, $C^{[1]}$ remains bounded, whereas the integral diverges logarithmically unless $\delta u_1 = 0$. 

The full proof is given in Appendix~\ref{sec:uniqueness-proof}. There we also show that the $\ell$-free gauge can always be reached from a generic gauge, with $u_n$ for $n\ge 2$ given by a weighted angular average of the original potential. 

\paragraph{Non-uniqueness with spin} 

When spins are included, the potential depends on more Lorentz scalars, and $\ell$-independence no longer fixes $\cU$ uniquely. In Section~\ref{sec:spin-1PM}, we will see an explicit example: two different $\ell$-free potentials at 1PM, \eqref{eq:U1_kerr_exp} and \eqref{eq:U1_amp_exp}, which are canonically equivalent.

\section{Dynamics without spin} \label{sec:dyn-no-spin}

The kinematics of the previous section holds as long as the potential $U$ is a function of certain Lorentz scalars. It can be applied to gravitational and electromagnetic interactions in the same way. 
We now turn to the question of dynamics: how to determine each term in $u_n$ by matching with some known PM/PN/SF data. 
Most of the material in this section is neither new nor comprehensive. The purpose of this section is to familiarize the reader with the procedure so as to make the spinning case easier to follow.

\subsection{Spin-less probe in Schwarzschild} 
\label{sec:probe-sch}

Consider a probe particle of mass $\mu$ in the Schwarzschild metric of mass $M$. 
In the isotropic coordinates, the metric is 
\begin{align}
\label{sch-iso}
    ds^2 = - A(r)\, dt^2 + B(r)\, d\vec{x}^{\,2} \,,
    \quad 
    A(r) = \left(\frac{1-GM/2r}{1+GM/2r} \right)^2 \,,
    \quad 
    B(r) = \left(1+ \frac{GM}{2r}\right)^4 \,.
\end{align}
The conserved energy of the probe is $E_\text{probe} = -p_0 = \mu \gamma$. 

The action functional of the probe particle is 
\begin{align}
\label{S-probe-sch}
    S = \int d\tau \left[ p_\mu \frac{dx^\mu}{d\tau} - \frac{e}{2} (g^{\mu\nu} p_\mu p_\nu + \mu^2) \right] \,.
\end{align}
Our goal is to reproduce the same dynamics from an effective action of the form 
\begin{align}
\label{S-eff-sch}
      S_\text{eff} = \int d\tau \left[ p_\mu \frac{dx^\mu}{d\tau} - \frac{\tilde{e}}{2} (\eta^{\mu\nu} p_\mu p_\nu + \mu^2 + 2\mu^2 U_\text{probe} ) \right] \,.
\end{align}
With the isotropic metric \eqref{sch-iso}, there is a simple trick to derive $U_\text{probe}$ directly from the original action \eqref{S-probe-sch}. Note that 
\begin{align}
   g^{\mu\nu} p_\mu p_\nu + \mu^2 = - \frac{1}{A} (p_0)^2 + \frac{1}{B}\vec{p}^{\,2} + \mu^2 = \frac{1}{B} \left[ \mu^2 \left( -\frac{B}{A}\gamma^2  + B\right) + \vec{p}^{\,2} \right] \,. 
\end{align}
Absorbing the overall $1/B$ by setting $e = B \,\tilde{e}$, 
we arrive at the effective action \eqref{S-eff-sch} with 
\begin{align}
\label{U-probe-sch}
    U_\text{probe,Sch} 
    = \frac{1}{2} \left[ \gamma^2 \left(1 - \frac{B}{A} \right) + (B-1) \right] \,. 
\end{align}

Going from the probe limit to a generic mass ratio is an extrapolation, 
which leaves some ambiguity. 
We take the most naive substitution rule, $\gamma \to \bg$ and $r \to \rs$, and insert a factor $1/h = M/\cM$, so that 
\begin{align}
\label{U-0SF-sch}
    \cU_\text{0SF}(\cM,\rs) 
      = \frac{1}{2h} \left[ \bg^2 \left(1 - \frac{B(\rs)}{A(\rs)} \right) + B(\rs)-1 \right] \,.
\end{align}
The $1/h$ factor simplifies the difference $\Delta u_n = (u_n)_\text{full} - (u_n)_\text{0SF}$ and facilitates comparison with other EOB models. 
Reading off the $u_n$ coefficients following \eqref{eq:PM_U}, we find 
\begin{align}
\label{u123-0SF}
   u_1(\bg)_\text{0SF} = - (2\bg^2-1) \,,
    \quad 
    u_2(\bg)_\text{0SF} = -\frac{3}{4} (5\bg^2-1) \,,
    \quad 
    u_3(\bg)_\text{0SF} = -\frac{1}{4} (18\bg^2-1) \,. 
\end{align}
At 1PM and 2PM, $\Delta u_n = 0$. 
For 3PM and higher orders, a more detailed check is needed.

\subsection{Up to 3PM from radial action} \label{sec:3PM}

The scattering Magnusian (a.k.a. classical eikonal) \cite{Gonzo:2024zxo,Kim:2024svw,Kim:2025hpn,Kim:2025olv,Kim:2025gis,Kim:2025sey} is a single scalar function that encodes all scattering observables. 
Our sign convention for the Magnusian is 
\begin{align}
    \mathcal{O}_\text{out} = e^{\{\circ, N \}} \mathcal{O}_\text{in} \,. 
\end{align}
Equivalently, our $N$ is minus the classical limit of the $N$-matrix defined by $S = e^{iN/\hbar}$. 
In the PM expansion, the Magnusian can be computed by a variety of methods which integrate out the gravitational field. 
Our goal here is to match the Magnusian from the UEOB against that from GR to determine $u_n(\bg)$ order by order. The whole procedure can be performed while maintaining manifest covariance.

\paragraph{Free flow} 
The perturbative Magnusian is built upon a classical interaction picture around the free trajectory. 
In the quasi-Newtonian gauge, the action \eqref{eq:action-cov-pm} and \eqref{q-Newton-final} give the generator 
\begin{equation}
 \mathcal{H}_\text{full} =\sum_{a=1}^2\frac{p_a^2+m_a^2+2\mu^2 U}{2m_a}
 = \mathcal{H} + \tilde{e}_- \varphi_- \,, 
 \qquad 
 \mathcal{H} = \cK - \cK_\infty + \mu U \,.
\end{equation}
Although the relative time $(-x\cdot P)/\cM$ generally drifts in this gauge, the drift drops out of the projected relative position $\xs^\mu$ and hence of the interaction Hamiltonian. 
In the quasi-Newtonian gauge, both $\tilde{e}_-$ and $\varphi_-$ commute strongly with every function of $(\mathcal{T}, \mathcal{K}, \cJ, \cM)$. So for any such function $F$, 
the following equality holds even off shell: 
\begin{align}
\{ F, \mathcal{H}_\text{full} \} = \{ F, \mathcal{H} \} \,.
\end{align}

The free flow generated by $\mathcal{H}_0 =  \cK-\cK_\infty $ is 
\begin{equation}
 X^\mu(\tau) = \xs^\mu + \frac{\ps^\mu}{\mu} \tau = b^\mu+ \frac{\ps^\mu}{\mu} (\mathcal{T}+\tau),\qquad
 \{X^\mu(\tau_1),X^\nu(\tau_2)\}=-\frac{1}{\mu} (\tau_1-\tau_2)\Pi^{\mu\nu} \,. 
\end{equation}
The interaction Hamiltonian $V(\tau)$ is $\mu U$ evaluated on $X^\mu(\tau)$. In the $\ell$-free gauge,
\begin{align}
\label{V-tau}
    V(\tau) \equiv \mu U|_{\rs = |X(\tau)|} = \sum_{n\ge 1}   \frac{v_n}{[\cJ^2/(2\mu\mathcal{K})+2\mathcal{K}(\mathcal{T}+\tau)^2/\mu]^{n/2}},\quad
 v_n = \frac{\mu (GM)^n}{h} u_n \,.
\end{align}
Each $v_n$ is central in the algebra of \eqref{eq:six_algebra}. 

\paragraph{Radial action} 

In the spin-less case, the Magnusian coincides with the radial action (up to an overall sign), 
so we can avoid nested Poisson brackets and nested integrals. In terms of the scalar variables introduced earlier, we can derive a remarkably concise formula:
\begin{align}
\label{radial-V}
    N = \sum_{n\ge 1} \frac{(-1)^{n-1}}{n!} (\partial_\mathcal{K})^{n-1} \int_{-\infty}^{+\infty} d\tau \, V(\tau)^n\,.
\end{align}
Its  derivation is relegated to Appendix~\ref{sec:radial-action}. 

Since the brackets have already been evaluated and the integrals in \eqref{radial-V} run over all $\tau$, we may shift $\tau$ to absorb $\cT$. 
With $V(\tau)$ given in \eqref{V-tau}, the sole integral required is
\begin{align}
\begin{split}
   I_n&=\int_{-\infty}^{+\infty} \frac{d\tau}{[\cJ^2/(2\mu\mathcal{K})+2\mathcal{K}\tau^2/\mu]^{n/2}}
 =\frac{\mu^{n/2}\sqrt\pi\,\Gamma((n-1)/2)}{\Gamma(n/2)}
 \frac{(2\mathcal{K})^{(n-2)/2}}{\cJ^{n-1}} \,.
\end{split}
\end{align}
The $m$-PM radial action $N_{(m)}$ receives contributions 
from $n\le m$ terms in \eqref{radial-V}:
\begin{equation}
\label{chi123-almost}
\begin{aligned}
 N_{(1)}&= v_1 I_1 \,,\\
 N_{(2)}&= v_2 I_2 - \frac{1}{2}v_1^2  \partial_\mathcal{K} I_2 \,, \\
 N_{(3)}&= v_3I_3 - v_1v_2\partial_{\mathcal{K}} I_3
    + \frac{1}{6} v_1^3\partial_{\mathcal{K}}^2 I_3 \,.
 \end{aligned}
\end{equation}
The $v_1^2$ iteration term drops out because $\partial_{\mathcal{K}} I_2=0$.  
With infrared reference length $b_0$ for the log-divergent $I_1$, the final result is
\begin{subequations}
\begin{align}
 \frac{N_{(1)}}{Gm_1m_2}
 &=- \frac{u_1}{\sqrt{\bg^2-1}}\ln\frac{b^2}{b_0^2} \,,
 \\
 \frac{N_{(2)}}{Gm_1m_2}
 &=\left( \frac{GM}{b}\right) \frac{\pi u_2}{\sqrt{\bg^2-1}} \,,
 \\
 \frac{N_{(3)}}{Gm_1m_2}
 &= \left(\frac{GM}{b}\right)^2\!
 \frac{2}{\sqrt{\bg^2-1}}
 \left[u_3 - \frac{h u_1u_2}{\bg^2-1}
             -\frac{h^2u_1^3}{6(\bg^2-1)^2}\right] \,,
 \label{chi3-UEOB}
\end{align}
\label{chi123-UEOB}
\end{subequations}
where we imposed the on-shell condition $\mathcal{K} = \mathcal{K}_\infty$
after all the integrations and the actions of $\partial_\mathcal{K}$, 
and eliminated $\cJ$ in favor of $b$.

\paragraph{Matching with PM data} 

The perturbative Magnusian is well known in the literature. 
In the scattering domain, $\bg$ coincides with the asymptotic incoming relative Lorentz factor; in our notation, the first two orders are 
\begin{equation}
\label{chi12-PM}
\begin{aligned}
 N_{(1)}&= - G m_1 m_2 \frac{2 \bg^2-1}{\sqrt{\bg^2-1}} \ln \frac{b_0^2}{b^2} \,, \quad
 N_{(2)}= - \frac{3 \pi}{4} G^2 m_1 m_2 M\frac{5 \bg^2-1}{\sqrt{\bg^2-1}} \frac{1}{b} \,.
 \end{aligned}
\end{equation}
Matching it against \eqref{chi123-UEOB} recovers the familiar form of $u_1$, $u_2$ in \eqref{u123-0SF}. 
In Ref.~\cite{Kim:2024svw}, the conservative part of the 3PM radial action obtained earlier in Refs.~\cite{Kalin:2020fhe,Bjerrum-Bohr:2021din,Damgaard:2021ipf,Brandhuber:2021eyq} was expressed as 
\begin{equation}
\frac{N_{(3),\text{cons}}}{Gm_1m_2} = 
 - \frac{1}{3\sqrt{\bg^2-1}}\left( \frac{GM}{b} \right)^2 
 \left[(1-2\nu)X_{(3,0)}+ \nu X_{(3,1c)}\right] \,,
\label{chi3-PM}
\end{equation}
where
\begin{subequations}
 \begin{align}
 X_{(3,0)}&=\frac{64\bg^6-120\bg^4+60\bg^2-5}{(\bg^2-1)^2},\\
 X_{(3,1c)}&=\frac{2\bg(36\bg^6-114\bg^4+132\bg^2-55)}{(\bg^2-1)^2}
 -\frac{12(4\bg^4-12\bg^2-3)}{\sqrt{\bg^2-1}}\arccosh\bg .
\end{align}   
\end{subequations}
Equating \eqref{chi3-PM} and \eqref{chi3-UEOB} 
gives
\begin{equation}
\begin{aligned}
 u_{3,\text{cons}}={} &-\frac{(1-2\nu)X_{(3,0)}+\nu X_{(3,1c)}}{6}
     +\frac{h u_1u_2}{\bg^2-1}
     +\frac{h^2u_1^3}{6(\bg^2-1)^2} \,.
 \end{aligned}
 \label{eq:u3-UEOB}
\end{equation}
The arccosh term is regular at $\bg=1$ since 
\begin{align}
    \frac{\arccosh \bg}{\sqrt{\bg^2-1}} = 1 -\frac{1}{3}(\bg-1) + \cO{(\bg-1)^2} \,,
\end{align}
and analytically continues to $\arccos\bg/\sqrt{1-\bg^2}$ for $\bg \in (-1,+1)$. 

To expose the mass-ratio dependence, it is convenient to use the combination in Eqs.~(6.1)--(6.3) of Ref.~\cite{Damour:2020tta},
\begin{align}
\begin{split}
   \Ccons(\bg) &=\frac{2}{3} \bg(14\bg^2+25)
 +2(4\bg^4-12\bg^2-3)\frac{\arccosh\bg}{\sqrt{\bg^2-1}} 
 \\
 &= \frac{1}{6} \left( 2\bg X_{(3,0)} -  X_{(3,1c)}\right) \,.  
\end{split}
\end{align}
Recalling $h^2 = 1+ 2\nu(\bg-1)$, we find  
\begin{align}
\begin{split}
       &(1-2\nu)X_{(3,0)}+\nu X_{(3,1c)} =h^2X_{(3,0)} -6\nu\Ccons(\bg) 
\\
    \Longrightarrow \quad &u_3 =-\frac{h^2}{6}X_{(3,0)}+\nu\Ccons(\bg)+\frac{hu_1u_2}{\bg^2-1}+\frac{h^2u_1^3}{6(\bg^2-1)^2}\,. 
\end{split}
\end{align}
In the probe limit, $h \to 1$, $\nu \to 0$, it reduces to 
\begin{align}
     (u_3)_{\mathrm{0SF}}=-\frac{1}{6}X_{(3,0)}+\frac{u_1u_2}{\bg^2-1}+\frac{u_1^3}{6(\bg^2-1)^2} = -\frac{1}{4}{(18\bg^2-1)} \,,
\end{align}
in agreement with \eqref{u123-0SF}. 
Using $h^2-1=2\nu(\bg-1)$ once again, we find
\begin{align}
    u_3=h^2(u_3)_{\mathrm{0SF}}+\nu\Ccons(\bg)-\frac{2\nu h \,u_1u_2}{(h+1)(\bg+1)}\,,
\end{align}
confirming that $u_3$ is regular at $\bg=1$. 

\paragraph{UEOB vs. LEOB}

This regularity is to be contrasted with LEOB \cite{Damour:2025uka}, where the 2PM coefficient $a_2$ has a pole at $\bg^2 =1/3$ and the 3PM coefficient $a^0_3$ has poles at $\bg^2=1/3,1/4$.  
The discrepancy is a coordinate-gauge artifact. In the spin-less case, 
LEOB adopts the Just-Schwarzschild gauge which differs from our $\ell$-free gauge. 
With some effort, one can find a set of relations between our $u_n$  
and the $a_n^0$ of LEOB with $\bg$-dependent coefficients. 
For instance, 
\begin{align}
    \frac{2 u_2}{h}=-\frac{3}{2}\left(5 \bar{\gamma}^2-1\right)+\frac{3 \bar{\gamma}^2-1}{2} a_2 \,.
\end{align}
The relations are linear through 3PM, but starting at 4PM nonlinear terms such as $(a_2)^2$ appear. 
We will not pursue the full comparison here.

\subsection{PN perspective} 

We have been fixing $u_n$ coefficients by matching with PM data. 
This subsection illustrates the fact that the matching can be done from the PN perspective as well.  

For the COM frame PN Hamiltonian, the expansion parameters are 
\begin{align}
    \frac{GM}{r} \,,\quad \frac{\vec{p}^{\,2}}{\mu^2} \,.
\end{align}
In our model, the natural PN expansion parameters are 
\begin{equation}
 \tx =\frac{GM}{\rs},\qquad \ty =\bg^2-1 \,.
\end{equation}
The PN expansion takes the form
\begin{align}
    U=U_{\rm N}+\pn{1}+\pn{2}+\pn{3}+ \cdots \,,
\end{align} 
where $\pn{n}$ is a homogeneous polynomial of $\tx$, $\ty$ of degree $n+1$. The $\ty^{n+1}$ ``kinetic'' term, being 0PM, is excluded from $U$. Up to 3PN, the explicit results are  
\begin{subequations}
 \label{eq:3pn}
 \begin{align}
  U_{\rm N} &=-\tx \,,
 \\
 \pn{1}
 &=-\left(2-\frac{\nu}{2}\right)\tx\ty-3\tx^2 \,,
 \\
 \pn{2}
 &=\frac{\nu(7-3\nu)}{8}\tx\ty^2
 -\left(\frac{15}{4}-\frac{3\nu}{2}\right)\tx^2 \ty
 -\left(\frac{17}{4}-\frac{5\nu}{2}\right)\tx^3 \,,
 \\
 \begin{split}
  \pn{3}
 &=\frac{\nu(5\nu^2-9\nu-3)}{16}\tx\ty^3
 +\frac{3\nu(4-3\nu)}{8} \tx^2 \ty^2
 +\left(-\frac{9}{2}+\frac{91}{8}\nu-\frac{13}{8}\nu^2\right)\tx^3\ty
 \\
 &\quad+\left[-4+\left(\frac{80}{3}-\frac{41\pi^2}{64}\right)\nu
 -\frac{7}{4}\nu^2\right]\tx^4 \,.    
 \end{split}
\end{align}
\end{subequations}
Almost all terms presented here can be obtained by expanding the PM results in the previous subsections. The only exception is the static $\tx^4$ term of $\pn{3}$; the information needed to fix it was available from the 3PN dynamics analyzed in  Refs.~\cite{Jaranowski:1998wy,Blanchet:2000nv,Damour:2000we}, finalized by the resolution of the static ambiguity in Ref.~\cite{Damour:2001bu}. 
It was later confirmed by a 4PM computation \cite{Bern:2021dqo}. 

The incorporation of the PN data into our $U$ potential can be regarded as a covariant completion of the PN Hamiltonian. 
Clearly, higher PN order terms can be added.

\paragraph{Positivity of the dressed mass squared} 

The dressed mass squared $\bar{m}_a^2 = m_a^2 + 2\mu^2 U$ can become negative.
Without loss of generality, assume $m_1 \le m_2$. The dressed mass of the lighter body is the first to vanish, at the threshold
\begin{equation}
\bar m_1^2 = m_1^2 + 2\mu^2 U = 0
\quad\Longrightarrow\quad
U = -\frac{1}{2}\left(1+\frac{m_1}{m_2}\right)^2 .
\label{eq:threshold}
\end{equation}
The threshold value ranges from $-1/2$ in the probe limit to $-2$ for equal masses. Since $\bar m_1^2 = - p_1^2$, it is the point where $p_1^\mu$ becomes null with respect to the \emph{flat} metric. The physical world-line remains timelike.

Circular orbits show where this happens. For a probe in the Schwarzschild background, with the potential \eqref{U-0SF-sch}, a circular orbit of the Schwarzschild radius $R$ has
\begin{equation}
\frac{\bar m_1^2}{m_1^2} = \frac{1}{1-3GM/R}\left[\left(1-\frac{2GM}{R}\right)^2 - \frac{GM}{R}\,\frac{R^2}{\bar r^2}\right],
\qquad
R = \bar r\left(1+\frac{GM}{2\bar r}\right)^2 .
\label{eq:mbar-circ}
\end{equation}
At the innermost stable circular orbit (ISCO), $R = 6GM$, we find $U \approx -0.30$ and $\bar m_1^2 \approx 0.40\, m_1^2$, so $\bar m_1^2$ is positive on every stable circular orbit. The threshold is crossed at $R \approx 4.82\,GM$ ($\bar r \approx 3.75\,GM$), on the unstable branch between the ISCO and the marginally bound orbit at $R = 4GM$. As the probe gets closer to the source, $\bar m_1^2$ is negative and diverges at the light ring, $R = 3GM$, where $\gamma \to \infty$. On non-circular orbits the location depends on the energy. A probe plunging from the ISCO crosses the threshold at $R \approx 4.75\,GM$, and one falling from rest at infinity at $R \approx 5.17\,GM$. In every case the crossing precedes the horizon, $R = 2GM$ ($\bar r = GM/2$), where $U \to -\infty$.

Comparable masses are more favorable, because the threshold value of $U$ is lower. For equal masses, the potentials \eqref{U-0SF-sch} and \eqref{eq:3pn} give $\bar m_1^2/m_1^2 \approx 0.85$ and $0.72$ at their respective ISCOs.

Unlike the horizon, the light ring and the ISCO, the threshold has no invariant meaning. It refers to the canonical momentum in our $\ell$-free gauge, and nothing singular happens to the spin-less dynamics there, which requires only $\mathcal{E}_{a,\mathrm{C}}^2 = \ps^2 + \bar m_a^2 > 0$. The sign of $\bar m_a^2$ matters once spin is included, since the covariant spin gauge of Section~\ref{sec:kin-spin} uses the unit vector $p_a^\mu/\bar m_a$. 
When spins are present, the UEOB model  with our gauge choices is valid only in the region of phase space where $\bar m_a^2 > 0$.

\section{Kinematics with spin} \label{sec:kin-spin}

We now include the spins of the two bodies. 
Each body is a relativistic spherical top with spin-gauge symmetry. The two bodies interact through a common potential $U$ in their mass-shell constraints 
in a way compatible with the spin-gauge symmetry. 

\subsection{Covariant action with spin-gauge symmetry} 

A spinning body is described by the spherical top of Hanson and Regge \cite{Hanson:1974qy}. We use the Hamiltonian form of Refs.~\cite{Steinhoff:2015ksa,Kim:2021rda,Kim:2026bqi}. The phase space has coordinates 
\begin{align}
   x^\mu\,, \quad p_\mu \,, \quad \Lambda^\mu{}_A\in \mathrm{SO}^+(1,3) \,,\quad S_{\mu\nu} \in \mathrm{so}(1,3) \,, 
\end{align} 
with symplectic potential 
\begin{align}
   \theta=p_\mu dx^\mu+\frac12S_{\mu\nu}\Lambda^{\mu A}d\Lambda^\nu{}_A \,. 
\end{align} 
The non-vanishing brackets are 
\begin{subequations}
\begin{align}
\pb{x^\mu}{p_\nu} &=\delta^\mu{}_\nu \,,
\\
\pb{\Lambda^\rho{}_A}{S^{\mu\nu}} &= -\left(\eta^{\rho\mu}\Lambda^\nu{}_A-\eta^{\rho\nu}\Lambda^\mu{}_A\right),
\\
\pb{S^{\mu\nu}}{S^{\rho\sigma}} &=-\left(\eta^{\nu\rho}S^{\mu\sigma}-\eta^{\mu\rho}S^{\nu\sigma}-\eta^{\nu\sigma}S^{\mu\rho}+\eta^{\mu\sigma}S^{\nu\rho}\right).
\end{align}    
\end{subequations}
With $|p|=\sqrt{-p^2}$ and $\hat p=p/|p|$, the spin-gauge generators
\begin{equation}
\psi_i=\frac12 (\hat p^\mu +\Lambda^\mu{}_0 ) S_{\mu\nu}\Lambda^\nu{}_i\qquad(i=1,2,3) 
\label{eq:spingauge}
\end{equation}
commute among themselves and with $p^2$. 
Two combinations are invariant under the spin-gauge flow, the covariant position and the normalized Pauli-Lubanski spin vector,
\begin{align}
\label{eq:ytilde}
\begin{split}
  y^\mu=x^\mu-\frac{S^{\mu\nu}p_\nu}{|p|^2},\quad s^\mu=-\frac12\epsilon^{\mu\nu\rho\sigma}\hat p_\nu S_{\rho\sigma}\,,  
  \quad
  \pb{\psi_i}{y^\mu} = 0 = \pb{\psi_i}{s^\mu} \,. 
\end{split}
\end{align}
We consider two standard gauge-fixing conditions \cite{Kim:2021rda,Lee:2023nkx}.
\begin{subequations}
    \begin{align}
        \mbox{Covariant (TD):} & \quad (\chi_\text{cov})_i \equiv  \hat{p}_\mu \Lambda^\mu{}_i = 0 \,,
        \\
        \mbox{Canonical (PNW):} &\quad (\chi_\text{can})_i \equiv  l_\mu \Lambda^\mu{}_i = 0 \,,
    \end{align}
\end{subequations}
where $l$ defines the time-axis of a fixed reference frame ($l\cdot l = -1$, $l^0 >0$). 
The covariant gauge enforces $\Lambda^\mu{}_0=\hat p^\mu$ and $S^{\mu\nu}p_\nu=0$. The canonical gauge sets $\Lambda^\mu{}_0=l^\mu$. 

For two massive spinning bodies, with $P$, $\cM$ and $\ps$ as in \eqref{eq:rstar}, 
the relative position vector $y^\mu$ is now defined with respect to the spin-gauge-invariant positions,  
\begin{equation}
y^\mu = (y_1 - y_2)^\mu,\qquad \ys^\mu= \Pi^\mu{}_\nu y^\nu  \,, 
\quad 
\rs = (\ys^2)^{1/2} \,,
\quad 
\ell = \ps \cdot \ys \,. 
\end{equation}
Our proposal for the action functional is 
\begin{equation}
\begin{gathered}
S_\text{cov,spin} = \int d\tau\sum_a\left[p_{a\mu}\frac{dx_a^\mu}{d\tau}+\frac{1}{2} (S_a)_{\mu\nu}(\Lambda_a)^{\mu A}\frac{d(\Lambda_a)^\nu{}_A}{d\tau}-e_a\varphi_{a} -\kappa_a^i\psi_{a,i}\right] \,,
\end{gathered}
\label{eq:action-spin}
\end{equation}
where $e_a$, $\kappa_a^i$ are Lagrange multipliers and 
$\varphi_a$ are the dressed mass-shell conditions:
\begin{align}
    \varphi_{a} = \frac{1}{2} (p_a^2+m_a^2) + \mu^2 U = \frac{1}{2} (p_a^2 + \bm_a^2)\,.
\end{align}
The potential $\cU$ is a function of the Lorentz scalars built from $P$, $\ps$, $\ys$, $s_1$, $s_2$. A complete, though redundant, set of invariants for generic on-shell configurations at fixed spin lengths is
\begin{align}
\begin{split}
&\cM, \quad \rs \,, \quad  \ell \,,
\\
&s_a\cdot P\,,\quad s_a\cdot \ys \,,\quad \lambda_a \,,\quad s_1\cdot s_2 \,.    
\end{split}
\label{eq:spin-invariants-cov}
\end{align}
Here $\lambda_a$ is the normalized spin-orbit coupling of body $a$. In terms of the covariant spin-length vectors $a_a^\mu \equiv s_a^\mu / m_a$ $(a_a\cdot p_a = 0)$, it is defined by 
\begin{align}
    \lambda_a \equiv \frac{1}{m_1 m_2}\, \epsilon[p_1, p_2, \ys, a_a] \,, 
    \qquad 
    \epsilon[A,B,C,D] \equiv \epsilon_{\mu\nu\rho\sigma} A^\mu B^\nu C^\rho D^\sigma \,.
\label{eq:lambda_def}
\end{align}
We also define the total spin-length vector and its $P$-orthogonal projection, 
\begin{equation}
a^\mu \equiv a_1^\mu + a_2^\mu \,, 
\quad
\as^\mu \equiv \Pi^\mu{}_\nu a^\nu = a^\mu + \frac{a\cdot P}{\cM^2} P^\mu \,, 
\label{eq:a0_def}
\end{equation}
and the total spin-orbit coupling 
\begin{equation}
\lambda \equiv \lambda_1 + \lambda_2 
= \frac{1}{m_1 m_2}\,\epsilon[p_1,  p_2, \ys, \as]
= - \frac{1}{m_1 m_2}\,\epsilon[P,\ps, \ys, \as] \,. 
\label{eq:lambda_total}
\end{equation}
In the rest frame of body 2, $\lambda_a = \vec{a}_a\cdot(\vec{y}\times\vec{p}_1)/m_1$ for both $a=1$ and $a=2$. In the probe limit, the same expression therefore applies whether the spin is carried by the probe or by the background. 

\paragraph{First class constraints} 

As in Section~\ref{no-spin-top-down}, $\pb{\varphi_1}{\varphi_2} = \frac{1}{2} \mu^2 \pb{p_1^2-p_2^2}{U}$. The flow of $p_1^2-p_2^2$ moves $x_1$ along $p_1$ and $x_2$ along $-p_2$ and leaves the momenta, frames and spins unchanged. 
It moves $y_a^\mu$ in the same way as $x_a^\mu$, hence $y^\mu$ along $P^\mu$, and leaves $(P^\mu,\ps^\mu,\ys^\mu,s_a^\mu)$ unchanged, so $\pb{\varphi_1}{\varphi_2}=0$ identically. 
The $p_a^2$ commute with the $\psi_{b,i}$, and $\cU$ commutes strongly with them because it is built from spin-gauge invariants. All of $\varphi_a$, $\psi_{a,i}$ are therefore first class. 

Conversely, a Poincar\'e- and spin-gauge-invariant $U$ that does not depend on the orientation of the bodies is a function of the $p_a$, $y_a$ and $s_a$; translation invariance leaves $y^\mu$, and compatibility allows $y^\mu$ only through $\ys^\mu$. The scalars \eqref{eq:spin-invariants-cov} are therefore the most general arguments.

\paragraph{Covariant EoM}

The covariant EoM can in principle be derived from the action \eqref{eq:action-spin}. 
A more convenient way is to use the covariant Dirac bracket \cite{Kim:2024grz,Alessio:2025flu,Kim:2026bqi}:
\begin{align}
    \{ F , G \}_\circ = \{F,G\}-\sum_{a=1,2}\left(\{F, \vec{\psi}_{a}\} \cdot \{\vec{\chi}_{{\rm cov},a},G\}-\{G,\vec{\psi}_{a}\} \cdot \{\vec{\chi}_{{\rm cov},a},F\}\right)\,.
\end{align}
The constraint terms take a simple form without an inverse matrix because $\{\chi_{\text{cov},i} , \psi_j \} \approx \delta_{ij}$ and $\{\chi_{\text{cov},i} , \chi_{\text{cov},j} \} =0$. 
Explicitly, the non-vanishing brackets are 
\begin{align}
\begin{split}
      \{ y^\mu_a , p_{b,\nu} \}_\circ = \delta_{ab} \delta^\mu{}_\nu \,, 
      &\quad 
       \{  s^\mu_a , s_b^\nu \}_\circ = \delta_{ab} \Sigma_a^{\mu\nu} \,, 
            \\
      \{ y^\mu_a ,  s_b^\nu \}_\circ = \delta_{ab} \frac{ s_a^\mu p_a^\nu}{|p_a|^2} \,,
      &\quad 
           \{ y^\mu_a , y_b^\nu \}_\circ = \delta_{ab} \frac{\Sigma_a^{\mu\nu}}{|p_a|^2} \,, 
\end{split} 
\label{eq:covariant-brackets}
\end{align}
where 
\begin{align}
 |p_a|^2 = - p_a^2 \,,
 \quad 
 \hat{p}_a^\mu = \frac{p_a^\mu}{|p_a|} \,,
 \quad \Sigma_a^{\mu\nu} = \epsilon^{\mu\nu\rho\sigma} \hat{p}_{a,\rho} s_{a,\sigma} \,. 
\end{align}
Under this algebra, the general EoM reads
\begin{align}
    \frac{dF}{d\tau} = \{ F, e_1 \varphi_1 + e_2 \varphi_2 \}_\circ \,.
\end{align}
For the phase space coordinates, we find 
\begin{align}
     \begin{aligned}
& \frac{d p_a^\mu}{d \tau} = - \mu^2 e_{+} \eta^{\mu \nu} \frac{\partial U}{\partial y_a^\nu} \,, 
\\
& \frac{d s_a^\mu}{d \tau} = \mu^2 e_{+}\left(\Sigma^{\mu\nu} _a\frac{\partial U}{\partial s_a^\nu} - \frac{p_a^\mu s_a^\nu}{|p_a|^2} \frac{\partial U}{\partial y_a^\nu}\right) \,, 
\\
& \frac{d y_a^\mu}{d \tau} = e_a p_a^\mu + \mu^2 e_{+}\left(\frac{\partial U}{\partial p_{a \mu}} + \frac{\Sigma^{\mu\nu}_a}{|p_a|^2} \frac{\partial U}{\partial y_a^\nu} + \frac{s_a^\mu p_a^\nu}{|p_a|^2} \frac{\partial U}{\partial s_a^\nu}\right) \,. 
\end{aligned}
\end{align}
In the quasi-Newtonian gauge $e_a = 1/m_a$, the EoM reads 
\begin{align}
     \begin{aligned}
& \frac{d p_a^\mu}{d \tau} = - \mu \eta^{\mu \nu} \frac{\partial U}{\partial y_a^\nu} \,, 
\\
& \frac{d s_a^\mu}{d \tau} = \mu \left(\Sigma^{\mu\nu} _a\frac{\partial U}{\partial s_a^\nu} - \frac{p_a^\mu s_a^\nu}{|p_a|^2} \frac{\partial U}{\partial y_a^\nu}\right) \,,  
\\
& \frac{d y_a^\mu}{d \tau} = \frac{p_a^\mu}{m_a} + \mu \left(\frac{\partial U}{\partial p_{a \mu}} + \frac{\Sigma^{\mu\nu}_a}{|p_a|^2} \frac{\partial U}{\partial y_a^\nu} + \frac{s_a^\mu p_a^\nu}{|p_a|^2} \frac{\partial U}{\partial s_a^\nu}\right) \,.
\end{aligned}
\end{align}
The decomposition \eqref{varphi-minus}--\eqref{CU-cov} continues to hold in the presence of spin. Since the relative generator $\varphi_-$ commutes with $\ys^\mu,\ps^\mu,s_a^\mu$, the evolution of these variables depends on the einbeins only through $e_+$. In the quasi-Newtonian gauge \eqref{quasi-N-first}, the corresponding Hamiltonian is again given by \eqref{q-Newton-final}, with the spin-dependent potential $U$.

To verify the consistency conditions for the EoM, 
\begin{align}
 \frac{d}{d\tau}(s_a^2) = 0 \,, 
    \quad
    \frac{d}{d\tau}(p_a \cdot s_a) = 0 \,,
    \quad 
    \frac{d}{d\tau}(p_a^2) = - 2\mu^2 \frac{dU}{d\tau}\,, 
\end{align}
we need to use
\begin{align}
    \left(p_1^\mu \frac{\partial}{\partial y_1^\mu} - p_2^\mu \frac{\partial}{\partial y_2^\mu} \right) U = 
    - \frac{1}{2} \pb{p_1^2 - p_2^2}{U}_\circ = 0 \,.
\end{align}

\subsection{Canonical gauge fixing} 

While we prefer the covariant gauge, for a comparison with the PN literature, 
the EoM in the equal-time world-line gauge and the canonical spin gauge may be useful.

To pass to the canonical description in an inertial frame with time direction $l^\mu = (1, \vec 0)$, we impose the eight gauge-fixing conditions
\begin{subequations}
\begin{align}
\chi_a \equiv x_a^0 - t &= 0 \qquad (a = 1, 2) \,, 
\\
(\chi_\text{can})_{a,i} = -(\Lambda_a)^0{}_i &= 0 \qquad (a = 1, 2;\; i = 1, 2, 3) \,.
\end{align}  
\label{eq:gauge_fix}
\end{subequations}
It implies that $(\Lambda_a)^\mu{}_0 = l^\mu = (1, \vec 0)$, with the remaining spatial block $(\Lambda_a)^j{}_i \in \mathrm{SO}(3)$.

Define the three-dimensional canonical spin vectors 
\begin{align}
\label{cano-spin-vector}
  S_a^i \equiv \frac{1}{2}\epsilon^{ijk}(S_a)_{jk}  
  \quad \Longrightarrow\quad 
  (S_a)_{jk} = \epsilon_{jkl} S_a^l \,.
\end{align}
In free theory, it is well known that the Dirac bracket in the canonical gauge fixing leads to 3d canonical variables (see Ref.~\cite{Lee:2023nkx} for a review):  
\begin{align}
\label{eq:can_brackets}
    \{x_a^i,\, p_b^j\} = \delta_{ab}\delta^{ij}, \qquad
\{S_a^i,\, S_b^j\} = \delta_{ab}\epsilon^{ijk} S_a^k \,.
\end{align} 
The same spin-gauge-fixing works in UEOB with the dressed mass and energy: $m_a \to \bar{m}_a$, $E_a \to \cE_a$. 
On the canonical gauge slice, the symplectic potential of the covariant action \eqref{eq:action-spin} reduces to 
\begin{align}
\begin{split}
    &\sum_{a=1,2}\left[p_{a\mu}dx_a^\mu + \frac{1}{2}(S_a)_{\mu\nu}(\Lambda_a)^{\mu A} d(\Lambda_a)^\nu{}_A\right]
    \\
&\quad= \sum_{a=1,2}\left[\vec p_a\cdot d\vec x_a + \frac{1}{2}(S_a)_{jk}(\Lambda_a)^{ji} d(\Lambda_a)^k{}_i\right] - (p_1^0 + p_2^0)\,dt,
\end{split}
\end{align}
so the reduced Hamiltonian generating physical-time evolution is
\begin{equation}
H = p_1^0 + p_2^0 = \cE_1 + \cE_2, \qquad
\cE_a = \sqrt{\vec p_a^2 + \bar{m}_a^2}, \qquad
\bar{m}_a= \sqrt{m_a^2 + 2\mu^2 U}.
\label{eq:H_red}
\end{equation}

Imposing $(\chi_\text{can})_{a,i} = 0$ in $\psi_{a,i} = 0$ yields the Pryce-Newton-Wigner SSC,  
\begin{align}
    (\cE_a + \bar{m}_a)(S_a)_{0k} + p_a^j (S_a)_{jk} = 0 \,,
\end{align}
which determines the boost components of the spin tensor algebraically:
\begin{equation}
(S_a)_{0k} = \frac{(\vec p_a\times\vec S_a)_k}{\cE_a + \bar{m}_a}, \qquad
(S_a)^{k0} = -(S_a)^{0k} = +(S_a)_{0k} = -\frac{(\vec S_a\times\vec p_a)^k}{\cE_a + \bar{m}_a}.
\label{eq:S0k}
\end{equation}
Restricting the covariant Lorentz generator $M^{\mu\nu} = \sum_a(x_a^\mu p_a^\nu - x_a^\nu p_a^\mu + S_a^{\mu\nu})$ to the gauge slice \eqref{eq:gauge_fix} immediately gives $M^{i0} = (\vec G - t\vec P)^i$ with the boost generator
\begin{align}
\label{eq:Gspin-re}
    \vec{G} = \sum_{a} \left( \cE_a \vec{x}_a-\frac{\vec{S}_a \times \vec{p}_a}{ \cE_a + \bm_a}\right) \,. 
\end{align}
The 1PM spin-exact Hamiltonian requires a dynamical input, to be revisited in Section~\ref{sec:spin-1PM}. 
The relation between $\vec{G}\PM{1}$ and $H\PM{1}$ is purely kinematical. 
Expanding \eqref{eq:Gspin-re} gives 
\begin{align}
    \vec{G}^{[1]}=H^{[1]}\left[\vec{X}+z_2 \frac{\vec{S}_1 \times \vec{p}_1}{m_1\left(E_1+m_1\right)}+z_1 \frac{\vec{S}_2 \times \vec{p}_2}{m_2\left(E_2+m_2\right)}\right] \,,
\end{align}
in agreement with Ref.~\cite{Lee:2023nkx}. See \eqref{E12-z12} and \eqref{eq:X-r}  for a reminder of our notations.

\paragraph{Canonical EoM} 

On the equal-time PNW slice \eqref{eq:gauge_fix}, the function $U(\vec x_a, \vec p_a, \vec S_a)$ is determined implicitly by
\begin{equation}
U = \cU\big(p_a(U),\, y_a(U),\, s_a(U)\big),
\label{eq:implicit_U}
\end{equation}
where $(p_a^\mu, y_a^\mu, s_a^\mu)$ depend on $U$ through $\cE_a = (\vec p_a^2 + m_a^2 + 2\mu^2 U)^{1/2}$ and $\bar{m}_a = (m_a^2 + 2\mu^2 U)^{1/2}$. For any variation $\delta$ of the canonical variables $(\vec x_a, \vec p_a, \vec S_a)$, differentiating~\eqref{eq:implicit_U} gives
\begin{equation}
\delta U = \delta_U\cU + \frac{\partial\cU}{\partial U}\,\delta U
\quad\Longrightarrow\quad
\delta U = \frac{1}{1 - \partial_U\cU}\,\delta_U\cU,
\label{eq:dU_implicit}
\end{equation}
where $\delta_U\cU$ differentiates $(\vec x_a, \vec p_a, \vec S_a)$ holding $U$ (and hence $\bar{m}_a $) fixed, while $\partial_U\cU$ differentiates the explicit $U$-dependence holding $(\vec x_a, \vec p_a, \vec S_a)$ fixed. 
Since 
\begin{align}
    \delta H = \sum_a \frac{\vec p_a\cdot\delta\vec p_a}{\cE_a} + \mu^2 \frac{\cE_1 + \cE_2}{\cE_1\cE_2}\,\delta U,
\end{align} 
we obtain
\begin{equation}
\delta H = \sum_{a=1,2}\frac{\vec p_a\cdot\delta\vec p_a}{\cE_a} + f \,\delta_U\cU,
\qquad
f \equiv \frac{\mu^2(\cE_1 + \cE_2)}{\cE_1\cE_2\big(1 - \partial_U\cU\big)}.
\label{eq:dH_compact}
\end{equation}
With the canonical brackets~\eqref{eq:can_brackets}, Hamilton's equations 
\begin{align}
    \dot{\vec x}_a = \vec\nabla_{p_a} H \,,\quad 
    \dot{\vec p}_a = -\vec\nabla_{x_a} H \,, \quad 
    \dot{\vec S}_a = \{\vec S_a, H\} = \vec\nabla_{S_a} H \times \vec S_a \,, 
\end{align}
take the remarkably compact form:
\begin{equation}
\frac{d\vec x_a}{dt} = \frac{\vec p_a}{\cE_a} + f\left.\frac{\partial\cU}{\partial\vec p_a}\right|_U, \qquad
\frac{d\vec p_a}{dt} = -f \left.\frac{\partial\cU}{\partial\vec x_a}\right|_U, \qquad
\frac{d\vec S_a}{dt} = f \left.\frac{\partial\cU}{\partial\vec S_a}\right|_U \times \vec S_a \,.
\label{eq:eom_compact}
\end{equation}
The apparent simplicity of this EoM is somewhat deceptive. To use it, we need to evaluate the derivative $\partial_U \cU$ and the partial derivatives of the spin-gauge-invariant variables 
$(y_a^\mu, p_a^\mu, s_a^\mu)$ with respect to the canonical variables $(\vec{x}_a, \vec{p}_a, \vec{S}_a)$. We omit the details since we will not use the canonical EoM in the rest of this paper. 

As a final check, note that 
in the spin-less COM limit, with $U = \cU(H,r)$, one has 
\begin{align}
    \partial_U \mathcal{U}=\frac{\mu^2 H}{\mathcal{E}_1 \mathcal{E}_2} \partial_H \mathcal{U} \,.
\end{align}
Using \eqref{eq:2D}, we find 
\begin{align}
    D=\frac{\mathcal{E}_1 \mathcal{E}_2}{H}-\mu^2 \partial_H \mathcal{U} 
    \quad \Longrightarrow\quad 
    1-\partial_U \mathcal{U}=\frac{H D}{\mathcal{E}_1 \mathcal{E}_2}, \quad f=\frac{\mu^2}{D}\,.
\end{align}
It follows that \eqref{eq:eom_compact} reduces exactly to \eqref{D-eom-com}.

\section{Dynamics with spin} \label{sec:dyn-spin}

\subsection{Spin-less probe in Kerr} \label{sec:kerr-probe}

The coordinate gauge in which the potential is independent of $\ell$ has been very convenient. 
To continue using it, we first rewrite the Kerr metric in a new coordinate system. 

\paragraph{Kerr metric and coordinate change} 

We begin with the Boyer-Lindquist (BL) form, 
\begin{align}
\label{Kerr-BL}
\begin{split}
        ds^2 &= - \frac{\Delta}{\Sigma}(dt-a\sin^2\theta \,d\phi)^2 + \frac{\sin^2\theta}{\Sigma}[(R^2+a^2)d\phi -a\, dt]^2
    + \frac{\Sigma}{\Delta} dR^2 + \Sigma\, d\theta^2 \,, 
    \\
    &\quad \Delta = R^2 -2GM R + a^2 \,,
    \qquad 
    \Sigma = R^2 + a^2 \cos^2\theta \,. 
\end{split}
\end{align}
As an intermediate step, we define another radius $\tilde{R}$ by \cite{Brandt:1996si,Barausse:2009aa}
\begin{align}
    \frac{dR}{\sqrt{\Delta}} = \frac{d\tR}{\sqrt{\tR^2+a^2}} \,,
    \qquad 
    R_{G=0} = \tilde{R} \,, 
    \qquad 
    \lim_{R\rightarrow\infty} \frac{\tilde{R}}{R} = 1\,. 
\end{align}
The relation between the two coordinates can be written as 
\begin{align}
\label{R-tR-1}
    Q \equiv R - GM + \sqrt{\Delta} = \tR + \sqrt{\tR^2+a^2} \,. 
\end{align}
Equivalently, we can also write 
\begin{align}
\label{R-tR-2}
    R - GM = \tR  + \frac{(GM)^2}{2Q} \,,
    \qquad 
    \sqrt{\Delta} = \sqrt{\tR^2+a^2}-\frac{(GM)^2}{2Q} \,.
\end{align}
For $a=0$, $Q=2\tR$ and $R=\tR(1+GM/2\tR)^2$: $\tR$ is the isotropic Schwarzschild radius.

Next, we introduce Cartesian coordinates
\begin{equation}
\vec{x} = \left(\sqrt{\tR^2+a^2}\,\sin\theta\cos\phi,\;\sqrt{\tR^2+a^2}\,\sin\theta\sin\phi,\;\tR\cos\theta\right)\,,
\end{equation}
with the BL $(\theta,\phi)$. 
The spin-length of the Kerr metric defines a constant vector $\vec{a} = (0,0,a)$. 
In the coordinates $(t, \vec{x})$, with $t$ the BL time, the Kerr metric reads
\begin{align} 
\label{kerr-iso}
\begin{split}
  ds^2 &= -\left (1-\frac{2GMR}{\Sigma}\right)dt^2-\frac{4GMR}{\Sigma}\,dt\,\omega
+ \left(\frac{2GMR}{\Sigma}-\frac{R^2-\tR^2}{\tS}\right)\omega^2 +\frac{\Sigma}{\tS}\,d\vec{x}^{\,2}  \,, 
\\
&\quad \omega=\frac{(\vec a\times\vec{x})\cdot d\vec{x}}{\tR^2+a^2} = a \sin^2\theta\, d\phi \,, 
\quad
\Sigma=R^2 + \frac{(\vec{a}\cdot \vec{x})^2}{\tR^2} \,,
\quad 
\tS=\tR^2 +\frac{(\vec{a}\cdot \vec{x})^2}{\tR^2} \,. 
\end{split}
\end{align}
The radius $\tR$ is the oblate radius of $\vec{x}$,
\begin{equation}
\tR^2=\frac{1}{2}\left[ \vec{x}^{\,2}-\vec{a}^2+\sqrt{(\vec{x}^{\,2}-\vec{a}^2)^2+4(\vec{a}\cdot \vec{x})^2} \right] \,.
\label{eq:Rks}
\end{equation}
The $R$ in \eqref{kerr-iso} is a function of $\tilde{R}$ as in \eqref{R-tR-2}, 
and $\tilde{R}$ is a function of $(\vec{x},\vec{a})$. 

At $a=0$, the metric reduces to the isotropic Schwarzschild metric \eqref{sch-iso}. 
At $G=0$, $R=\tR$ and the metric becomes flat. 
The spatial metric is the flat $d\vec{x}^{\,2}$ times the conformal factor $\Omega=\Sigma/\tS$, plus a rank-one term along $\omega$. The $\omega^2$ term accounts for the departure from conformal flatness, in accordance with the obstruction discussed in Ref.~\cite{Garat:2000pn}.

Some global features of the new coordinates such as coordinate singularities and horizons are discussed in Appendix~\ref{sec:kerr-more}.

\paragraph{Spin-less probe in Kerr} 

For a spin-less probe, we can read off $U_\text{probe}$ from the Kerr metric. 
The inverse metric of \eqref{kerr-iso} is 
\begin{align} 
\label{kerr-iso-inv}
\begin{split}
  \left(\frac{\partial}{\partial s}\right)^2=\frac{\tilde{\Sigma}}{\Sigma}\left(-\partial_t^2+\vec{\nabla}_x^2\right)+\frac{1}{\Sigma}\left(\frac{[(\tilde{R}^2+a^2) \partial_t+\xi]^2}{\tilde{R}^2+a^2}-\frac{[(R^2+a^2) \partial_t+\xi]^2}{\Delta}\right)\,, 
\end{split}
\end{align}
where 
\begin{align}
    \xi = a\,\partial_\phi = (\vec{a}\times \vec{x})\cdot \vec{\nabla}_x \,. 
\end{align}
Proceeding as in Section~\ref{sec:probe-sch} and noting that 
\begin{align}
    g^{\mu \nu} p_\mu p_\nu+\mu^2=\frac{\tilde{\Sigma}}{\Sigma}\left(\eta^{\mu \nu} p_\mu p_\nu+\mu^2+2 \mu^2 U_\text{probe,Kerr}\right) \,,
\end{align}
we find 
\begin{equation}
U_\text{probe,Kerr}  = \frac{1}{2\tilde\Sigma}\left[\frac{[(\tilde R^2+a^2)\gamma-\lambda]^2}{\tilde R^2+a^2}-\frac{[(R^2+a^2)\gamma-\lambda]^2}{\Delta}+(R^2-\tilde R^2)\right],
\label{U-probe-Kerr}
\end{equation}
where $E_\text{probe} = -p_0 = \mu\gamma$ as before and $\lambda$ is the spin-orbit coupling \eqref{eq:lambda_total} in the rest frame of the black hole, 
\begin{align}
\label{lambda-kerr-probe}
    \mu \lambda = \vec{a} \cdot \vec{L} = \vec{a} \cdot (\vec{x}\times \vec{p}) \,.
\end{align}
In the spin-less limit, $a=0$, $\lambda$ vanishes. The constant term converges to
\begin{align}
    \frac{1}{\tS}(R^2- \tR^2) = \frac{1}{\tS}(\Sigma- \tS) 
    \quad  \rightarrow\quad  B - 1 \,.
\end{align}
The coefficient of $\gamma^2$ converges to 
\begin{align}
   \frac{1}{\tS}\left(  \tR^2-\frac{R^4}{R^2-2GMR} \right) 
   \quad \rightarrow \quad 1 - \frac{B}{A} \,.
\end{align}
Thus \eqref{U-probe-Kerr} reduces to \eqref{U-probe-sch} in the $a\rightarrow 0$ limit as expected. 

To extrapolate to a generic mass ratio, 
we apply the substitution rule:
$\gamma \to \bg$,  $r \to \rs$, and multiply by $1/h$. 
The spin-orbit coupling $\lambda$ is already covariant. For the other scalars from the probe setup, we introduce the covariant lift: 
\begin{align}
    \begin{gathered}
\zeta \equiv \as \cdot \ys \,, \quad 
\Rs^2=\frac{1}{2}\left[\rs^2-\as^2+\sqrt{(\rs^2-\as^2)^2+4 \zeta^2}\right] \,, \quad
\Ss=\Rs^2+\frac{\zeta^2}{\Rs^2} \,, 
\\
\Rc=\Rs+G M+\frac{(G M)^2}{2(\Rs+\sqrt{\Rs^2+\as^2})} \,, \quad
\Dc=\Rc^2-2 G M \Rc+\as^2 \,.
\end{gathered}
\label{eq:oblate-cov}
\end{align}
Compared with the probe variables, the map is $\tR \to \Rs$, $\tS \to \Ss$, $R \to \Rc$, $\Delta \to \Dc$, where a bar marks the flat ($G$-independent) quantities and a check marks the BL ones. 
The extension of \eqref{U-probe-Kerr} to a generic mass ratio is then 
\begin{align}
\label{U0SF-Kerr}
    \cU_\text{0SF,Kerr}  = \frac{1}{2h\Ss}\left[\frac{[(\Rs^2+\as^2)\bg-\lambda]^2}{\Rs^2+\as^2}-\frac{[(\Rc^2+\as^2)\bg-\lambda]^2}{\Dc}+(\Rc^2-\Rs^2)\right].
\end{align}
The probe calculation determines the potential when the spin is carried by the background black hole. The replacement of the background spin by the total spin-length vector constitutes an additional extrapolation. As we will see below, this extrapolation reproduces the complete Kerr-binary potential at 1PM. Starting at 2PM, the contributions from the background spin and the probe spin must be distinguished.

\paragraph{PM expansion} 

For a later comparison, we do the PM expansion of $\cU_\text{0SF}$. 
At 1PM, 
\begin{align}
\begin{split}
    \mathcal U_{\rm 0SF,1PM} &= -\frac{GM\Rs}{h\Ss}\left[(2\bg^2-1)-\frac{2\bg \lambda }{\Rs^2+\as^2}\right]
    \\
 &= -\frac{GM}{h \rs}(2\bg^2-1)\left[1+\frac{\as^2\rs^2-3\zeta^2}{2\rs^4}\right]+\frac{2GM\bg \lambda}{h \rs^3}+\mathcal O(\as^3)\,.
\end{split}
\label{eq:kerr-probe-1PM}
\end{align}
At 2PM, with $\varsigma\equiv\sqrt{\Rs^2+\as^2}$, 
\begin{align}
\begin{split}
    \cU_\text{0SF,2PM} &= -\frac{(GM)^2}{2h\Ss}\left[\bg^2\,\frac{4\Rs\varsigma\,(\Rs^2+\Rs\varsigma+\varsigma^2)+3\varsigma^4}{\varsigma^3\,(\Rs+\varsigma)}-\frac{4\bg \lambda}{\varsigma^2}+\frac{\lambda^2}{\varsigma^3\,(\Rs+\varsigma)}-\frac{2\Rs+\varsigma}{\Rs+\varsigma}\right]  
    \\
    &=
-\frac{3(GM)^2}{4h\rs^2}\,(5\bg^2-1)+\frac{2(GM)^2\bg \lambda}{h\rs^4}
\\
&\quad +\frac{(GM)^2}{16 h\rs^6}\left[-(27\bg^2-11)\,\as^2\rs^2+24\,(5\bg^2-1)\,\zeta^2-4\lambda^2\right]
+\mathcal O(\as^3).
\end{split}
\label{eq:kerr-probe-2PM}
\end{align}
The PM expansions here are performed at fixed covariant arguments, so $\cU_{n\text{PM}}$ differs from $U\PM{n}$ in Appendix~\ref{sec:poincare}.

\subsection{Spinning probe in Schwarzschild}\label{spin_sch}

We consider a spinning probe in a Schwarzschild background. To the linear order in the probe spin, the coupling of the spin to the background metric is universal, and the motion is described by the Mathisson-Papapetrou-Dixon (MPD) equations. 

When the probe carries spin, a key subtlety is that both the spinning-particle action in GR and the effective action with $U$ possess spin-gauge symmetry enforcing a spin supplementary condition (SSC), but the two constraints depend differently on the gravitational interaction:
\begin{itemize}
\item In GR, the spin-gauge constraint $\psi_i^{\text{GR}}$ is constructed from the curved-space (kinetic) momentum $\pi_\mu$, whose on-shell norm is the bare mass $|\pi| = \mu$. Its local energy is $\pi^{\hat{0}} = \mu \gamma/\sqrt{A(r)} + \mathcal{O}(S)$, where $\mu\gamma$ is the conserved Killing energy.
\item In the effective $U$-theory, the spin-gauge constraint $\psi_i^{\text{eff}}$ is constructed from the flat-space momentum $p_\mu$, whose on-shell Minkowski norm is the dressed mass $|p| = \bar{\mu} \equiv \mu \sqrt{1 + 2U}$ and whose energy is $p^0 = \mu \gamma$.
\end{itemize}
Consequently, the covariant position variables of the two theories do \emph{not} share the same symplectic structure and cannot be equated directly. 
A clean way to bridge the two theories is a canonical matching. We impose the canonical (PNW) gauge in both theories and identify the canonical variables as well as the mass-shell constraint. In the final step, we invert the effective theory's spin-gauge-invariant map to express $U(x, p, S)$ as a function $\cU(\cM, \rs, \lambda_1)$ of the covariant invariants.
See Appendix~\ref{sec:sch-probe-derivation} for details.

The resulting potential linear in probe spin is 
\begin{align}
\label{U-probe-Sch-spin}
    U^{(s^1)}_{\rm probe,Sch} = \frac{\lambda_1}{2\rs}\,\frac{\partial}{\partial \rs}\ln\left[\frac{A(\rs)}{B(\rs)}\left(\frac{\gamma+\hat\mu(\rs,\gamma)}{\gamma+\sqrt{A(\rs)}}\right)^2\right],
\end{align}
where $\hat{\mu}$ is the dimensionless dressed mass evaluated at $U_0 = U_\text{probe,Sch}$ from \eqref{U-probe-sch}:
\begin{align}
\label{hat-mu-def}
    \hat\mu(\rs,\gamma) = \frac{1}{\mu}\bar\mu(\rs,\gamma)\Big|_{U_0} = \sqrt{1+2U_0(\rs,\gamma)} = \sqrt{B(\rs)-\gamma^2\left(\frac{B(\rs)}{A(\rs)}-1\right)}\,,
\end{align}
and $\lambda_1$ is the spin-orbit coupling \eqref{eq:lambda_def} of the probe. 
This formula appears to have poles at  $\gamma = - \sqrt{A}$ and  $\gamma = -\hat{\mu}$, but the two cancel out identically because $\hat{\mu} \rightarrow \sqrt{A}$ as $\gamma \rightarrow -\sqrt{A}$. 

Remarkably, \eqref{U-probe-Sch-spin} gives a pure odd polynomial in $\gamma$ at every PM order. 
Using \eqref{hat-mu-def}, one can show that $(\tx = GM/\rs)$
\begin{align}
\label{U-probe-Sch-spin-odd}
\begin{split}
     U^{(s^1)}_{\rm probe,Sch} &= \gamma\,\frac{\lambda_1}{\rs}\left[\frac{\partial_{\rs}\hat\mu}{\gamma^2-\hat\mu^2}-\frac{\partial_{\rs}\sqrt A}{\gamma^2-A}\right]
    \\
 &= \frac{\lambda_1}{2\rs^2}\left[4\gamma\mathtt x+(8\gamma^3-\gamma)\mathtt x^2+\Big(24\gamma^5+\gamma^3+\frac92\gamma\Big)\mathtt x^3+\cdots\right] \,.
\end{split}
\end{align}
The extrapolation to an arbitrary mass ratio can be written as 
\begin{align}
    \mathcal U^{(s^1)}_{\rm 0SF} = \frac{\lambda_1}{2h\,\rs}\,\frac{\partial}{\partial \rs}\ln\left[\frac{A(\rs)}{B(\rs)}\left(\frac{\bar\gamma+\hat\mu(\rs,\bar\gamma)}{\bar\gamma+\sqrt{A(\rs)}}\right)^2\right] \,.
\end{align}
This $\cU$ can reproduce the Hamiltonian in Eq.~(5.7) of Ref.~\cite{Barausse:2009aa} through the $U$ vs. $H$ relation 
in Appendix~\ref{sec:poincare}.

\subsection{1PM exact in spin} \label{sec:spin-1PM}

For a pair of Kerr black holes, we present two ways to derive the 1PM potential that is exact in spin. 
One is to truncate the 0SF potential to 1PM and symmetrize in the two spins. 
The other is the matching with the exact 1PM COM Hamiltonian of 
Ref.~\cite{Chung:2020rrz}. 
The two methods give canonically equivalent results. 
The second method can be generalized to spinning bodies that are not Kerr black holes.

\paragraph{From Kerr probe} 

The $\mathcal{O}(G)$ truncation of the 0SF Kerr potential \eqref{U0SF-Kerr}, lifted to arbitrary masses and both spins via $a_\text{Kerr} \to a = a_1 + a_2$, gives 
\begin{align}
\label{U1PM-spin-Kerr}
    \mathcal U^{\rm (Kerr)}_{\rm 1PM} = \frac{GM}{h}\,\frac{\Rs}{\Ss}\left[-(2\bg^2-1)+\frac{2\bg \lambda}{\Rs^2+\as^2}\right],
\end{align}
where the covariant oblate spheroidal variables $\Rs$ and $\Ss$ are defined in \eqref{eq:oblate-cov}. 
Expanding \eqref{U1PM-spin-Kerr} perturbatively in spin gives 
\begin{align}
\label{eq:U1_kerr_exp}
    \mathcal U^{\rm (Kerr)}_{\rm 1PM} = \frac{GM}{h}\left[-\frac{2\bg^2-1}{\rs}+\frac{2\bg \lambda}{\rs^3}-\frac{2\bg^2-1}{2\rs^5}\Big(\rs^2\as^2-3(\as\cdot \ys)^2\Big)+\mathcal O(\as^3)\right].
\end{align}
The $\mathcal{O}(\as^1)$ term is compatible with the last term in \eqref{eq:kerr-probe-1PM} as well as the first term in \eqref{U-probe-Sch-spin-odd}. 

Both oblate-spheroidal factors in \eqref{U1PM-spin-Kerr} 
have a simple Cartesian representation with a complex displacement, 
\begin{subequations}
  \begin{align}
   \frac{\Rs}{\Ss} &= \operatorname{Re} \frac{1}{\sqrt{(\ys + i\as)^2}} \,, 
\\
\frac{\Rs}{\Ss(\Rs^2 + \as^2)} &= \frac{1}{\as^2 \bar{r}^2-(\as \cdot \ys)^2} \operatorname{Im}\left[\frac{\as \cdot\left(\ys+i \as\right)}{\sqrt{(\ys+i \as)^2}}\right]\,. 
\end{align}  
\end{subequations}
The apparent singularity for $\as\parallel \ys$ in the second expression is removable. 
Alternatively, in terms of the Legendre polynomials $P_n(z)$ and their derivatives $P'_n(z) \equiv dP_n/dz$, with $|\as| \equiv \sqrt{\as^2}$ and $z \equiv \as\cdot \ys / (|\as|\,\rs)$, 
\begin{subequations}
 \begin{align}
\frac{\Rs}{\Ss}
&= \frac{1}{\rs}\sum_{k=0}^{\infty} (-1)^k \left(\frac{|\as|}{\rs}\right)^{2k} P_{2k}\!\left(\frac{\as\cdot \ys}{|\as|\,\rs}\right), 
\\
\frac{\Rs}{\Ss(\Rs^2 + \as^2)}
&= \frac{1}{\rs^3}\sum_{k=0}^{\infty} \frac{(-1)^k}{2k+1} \left(\frac{|\as|}{\rs}\right)^{2k} P'_{2k+1}\!\left(\frac{\as\cdot \ys}{|\as|\,\rs}\right).
\label{eq:legendre_factors}
\end{align}   
\end{subequations}
Because $P_{2k}(z)$ and $P'_{2k+1}(z)$ are strictly even polynomials, $|\as|$ enters only through even powers $\as^2$.

\paragraph{From amplitudes} 
The 1PM COM Hamiltonian for two Kerr black holes, constructed from an amplitude computation,
was given in Eq.~(2.38) of Ref.~\cite{Chung:2020rrz}:
\begin{align}
\label{H-1PM-spin-re}
    H\PM{1}_\text{COM} = -\frac{G m_1^2 m_2^2}{2 E_1 E_2} \sum_{s= \pm 1} e^{2 s \vartheta}\left|\vec{r}+s \frac{E\left(\vec{p} \times \vec{a}_0^{\,\mathrm{can}}\right)}{m_1 m_2 \sinh \vartheta}-\frac{\vec{p} \times \vec{a}_1^{\,\mathrm{can}}}{E_1 + m_1 }-\frac{\vec{p} \times \vec{a}_2^{\,\mathrm{can}}}{E_2 + m_2}\right|^{-1} \,,
\end{align}
where $\vartheta$ is defined by $\cosh\vartheta = \gamma \equiv (E_1 E_2 - \vec{p}_1 \cdot \vec{p}_2)/(m_1 m_2)$ (see Appendix~\ref{sec:poincare}), which coincides with $\bg$ at 0PM. 
The Thomas-Wigner shifts $(\vec{p} \times \vec{a}_a^{\,\mathrm{can}})/(E_a + m_a)$ are absorbed into the definition of the covariant relative position. 
The fixed-frame Hamiltonian \eqref{H-1PM-spin-re} is written in canonical spin variables defined as
\begin{align}
    \vec{a}_a^{\,\mathrm{can}} \equiv \frac{\vec{S}_a}{m_a}, \quad \vec{a}_0^{\,\mathrm{can}}=\vec{a}_1^{\,\mathrm{can}}+\vec{a}_2^{\,\mathrm{can}} \,.
\end{align}
The relation between the canonical and covariant spin variables follows from Eqs.~\eqref{eq:ytilde}, 
\eqref{cano-spin-vector}, \eqref{eq:S0k}. Explicitly, 
\begin{align}
\vec{y}_a=\vec{x}_a-\frac{\vec{p}_a \times \vec{a}_a^{\,\mathrm{can}}}{E_a+m_a}+\mathcal{O}(G), 
\qquad
\vec{a}_a=\vec{a}_a^{\,\mathrm{can}}+\frac{\vec{p}_a\left(\vec{p}_a \cdot \vec{a}_a^{\,\mathrm{can}}\right)}{m_a\left(E_a+m_a\right)}+\mathcal{O}(G) .
\end{align}
The second equation implies 
\begin{align}
    \vec{p} \times \vec{a}_a=\vec{p} \times \vec{a}_a^{\,\mathrm{can}}+\mathcal{O}(G) 
\end{align}
in the COM frame. The first equation accounts for both Thomas-Wigner shifts.

To restore full covariance, 
define the dual transverse total spin-length vector
\begin{equation}
\tilde{w}^\mu \equiv \frac{1}{m_1 m_2}\,\epsilon^{\mu\nu\rho\sigma} p_{1\nu} p_{2\rho} a_{\sigma}
= -\frac{1}{m_1 m_2}\,\epsilon^{\mu\nu\rho\sigma} P_\nu \ps_\rho a_{\sigma},
\quad
w^\mu \equiv   \frac{\tilde{w}^\mu}{\sqrt{\bg^2 - 1}} \,, 
\label{eq:w0_def}
\end{equation}
such that, on the 0PM mass shell $\ps^2 = m_1^2m_2^2(\bg^2-1)/\cM^2$, 
\begin{align}
    \tilde{w} \cdot \ys = \lambda \,,
    \quad 
    w^2=\as^2-\frac{\left(\as \cdot \ps\right)^2}{\ps^2}=\as^2-\frac{\mathcal{M}^2\left(\as \cdot \ps\right)^2}{m_1^2 m_2^2\left(\bar{\gamma}^2-1\right)} \,.
    \label{eq:w_inv}
\end{align}
The 1PM relation between $U$ and $H$ in \eqref{eq:HfromU} then gives 
\begin{align}
\label{eq:U1_amp}
    \mathcal U^{\rm (amp)}_{\rm 1PM} = -\frac{GM}{2h}\sum_\pm\Big[(2\bg^2-1)\pm2\bg\sqrt{\bg^2-1}\Big]\frac{1}{\sqrt{(\ys\pm w)^2}}\,.
\end{align}
Note that 
\begin{align}
   (\ys \pm w)^2 = \rs^2 + w^2 \pm \frac{2 \lambda}{\sqrt{\bg^2 - 1}}  \,. 
   \label{eq:y_pm_w}
\end{align}
Expanding~\eqref{eq:U1_amp} perturbatively in spin gives
\begin{align}
\label{eq:U1_amp_exp}
    \mathcal U^{\rm (amp)}_{\rm 1PM} = \frac{GM}{h}\left[-\frac{2\bg^2-1}{\rs}+\frac{2\bg \lambda}{\rs^3}-\frac{2\bg^2-1}{2\rs^5}\left(\frac{3\lambda^2-\rs^2 \tilde{w}^2}{\bg^2-1} \right)+\mathcal O(\as^3)\right].
\end{align}
At $\mathcal{O}(\as^0)$ and $\mathcal{O}(\as^1)$ all factors of $\sqrt{\bg^2 - 1}$ cancel. However, starting at $\mathcal{O}(\as^2)$ the potential~\eqref{eq:U1_amp} develops explicit $(\bg^2 - 1)^{-1}$ poles, 
in sharp contrast to \eqref{eq:U1_kerr_exp}. 

\paragraph{Canonical equivalence} 

The generator of the canonical transformation between $\cU_{1\mathrm{PM}}^{(\mathrm{amp})}$ and 
$\cU_{1\mathrm{PM}}^{(\mathrm{Kerr})}$ can be written down; see Appendix~\ref{sec:1pm-spin-equivalence}. 
The equivalence shows that, when spins are included, the requirement that $\cU$ be independent of $\ell$ does not fix $\cU$ uniquely. 
More importantly, the $(\bg^2-1)^{-1}$ poles of $\cU_{1\mathrm{PM}}^{(\mathrm{amp})}$ are gauge artifacts. The canonical generator carries an explicit pole. 
Since we prefer using the same $\cU$ for unbound $(\bg >1)$ and bound $(\bg <1)$ orbits, 
we adopt $\cU_{1\mathrm{PM}}^{(\mathrm{Kerr})}$ in the rest of the paper.

\subsection{2PM up to quadratic in spin from Magnusian}\label{sec:spin-2PM-paper}

We determine the spin-dependent 2PM potential for two Kerr black
holes by the matching method of Section~\ref{sec:3PM}.
The scattering result of Ref.~\cite{Bohnenblust:2024hkw} supplies
$N_{(2)}$, while the chosen 1PM potential \eqref{U1PM-spin-Kerr}
fixes its iteration contribution. Subtracting this contribution
leaves the part generated by $\cU_{\rm 2PM}$.
We keep terms through quadratic order in spin, with exact
dependence on $\bg$ and the mass ratio $\nu$.

To organize the spin terms, we start from the invariants in
\eqref{eq:spin-invariants-cov}. In addition to the spin-orbit couplings
$\lambda_a$ in \eqref{eq:lambda_def}, we need the following invariants
\begin{equation}
\begin{aligned}
&a_1^2 = a_1\cdot a_1, \qquad
a_2^2 = a_2\cdot a_2, \qquad
a_1\cdot a_2,  \\
\qquad 
\alpha_a \equiv \frac{a_a\cdot \ys}{\rs} \,, \qquad 
&\varrho_1 \equiv -\frac{a_1\cdot P}{m_2} = -\frac{s_1\cdot P}{m_1 m_2}, \qquad
\varrho_2 \equiv +\frac{a_2\cdot P}{m_1} = +\frac{s_2\cdot P}{m_1 m_2} \,.
\end{aligned}
\label{eq:building_blocks}
\end{equation}
The first row has dimensions of length squared, whereas the second row has dimensions of length.
We label each spin contribution by $(n_1,n_2)$, the powers of
$s_1$ and $s_2$, and retain $1\leq n_1+n_2\leq2$.
As in Section~\ref{sec:spin-1PM}, we use a potential with no
explicit $\ell$ dependence.

In the quasi-Newtonian gauge, 
the interaction Hamiltonian is $V=\mu\cU$. 
We evaluate it on the unperturbed trajectory written in terms
of the covariant relative position $\ys$ as 
\begin{align}
\begin{split}
  & |\ps| = p_\infty =\frac{\mu}{h}\sqrt{\bg^2-1},
 \qquad b\cdot P =b\cdot \ps =0,
 \qquad b=\sqrt{b^2}>0,
 \\
 & \ys^\mu(z) =b^\mu+\frac{\ps^\mu}{p_\infty}z,
 \qquad \rs^2 =b^2+z^2, \qquad 
 z=\frac{p_\infty}{\mu}\tau,
 \qquad d\tau =\frac{\mu}{p_\infty}\,dz.   
\end{split}
\end{align}
Here we consider unbound motion, with $\bg>1$, and $p_\infty$
is the incoming COM momentum magnitude. Since $\cU_{\rm 2PM}$
is already of order $G^2$, an order-$G$ correction to the trajectory
affects its integral only at order $G^3$.

Let $N_{(2)}$ denote the term of order $G^2$ in
the scattering generator $N$.
For the chosen potential, the Magnus expansion \cite{Kim:2024svw} gives
\begin{align}
\begin{split}
 N_{(2)}
 &=\mu\int_{-\infty}^{\infty}d\tau\,
                         \cU_{\rm 2PM}+N_{(2),\mathrm{iter}},\\
 N_{(2),\mathrm{iter}}
 &=\frac{\mu^2}{2}\int_{\tau_1>\tau_2}d\tau_1d\tau_2\,
  \{\cU_{\rm 1PM}(\tau_1),
                    \cU_{\rm 1PM}(\tau_2)\}_{\circ}.
 \end{split}
\end{align}
The first term is linear in $\cU_{\rm 2PM}$; the second contains two 1PM interactions.\footnote{
The iteration $N_{(2),\mathrm{iter}}$ is part of the 2PM scattering generator. Expanding the scattering map yields a separate 2PM contribution to observables through the nested bracket $\frac12\{\{\mathcal O,N_{(1)}\}_\circ,N_{(1)}\}_\circ$.} 
We determine $\cU_{\rm 2PM}$ by matching this expression for
$N_{(2)}$ to the general-relativistic result of
Ref.~\cite{Bohnenblust:2024hkw}, in the same variables and sign
convention. Subtracting the known 1PM iteration gives
\begin{align}
 \mu\int_{-\infty}^{\infty}d\tau\,\cU_{\rm 2PM}
 =\frac{\mu^2}{p_\infty}\int_{-\infty}^{\infty}dz\,\cU_{\rm 2PM}
 =N_{(2)}-N_{(2),\mathrm{iter}}.
\end{align}
 The right-hand side is thus known once the scattering input and
the 1PM potential have been specified. We integrate the chosen
form of the 2PM potential on the left and equate the coefficients of the
independent spin structures. The spin-independent part of this iteration vanishes as in
\eqref{chi123-almost}, while its spin-dependent part contributes at 2PM. Appendix~\ref{sec:2pm-spin-more}
gives the iteration and the coefficient comparison.
\paragraph{Linear in spin} 
For the terms linear in spin, parity allows the spin-orbit couplings
$\lambda_a$. 
At 2PM, the corresponding radial factor is
$\lambda_1/\rs^4$ \cite[Eq.~(6.36)]{Bern:2020buy}. We write this term as %
\begin{align}
 \cU_{\rm 2PM}^{(1,0)}
 =\frac{(GM)^2}{2h\,\rs^4}\lambda_1 c^{(1,0)} \,,
\end{align}
where the coefficient $c^{(1,0)}$ is dimensionless and depends only on
$\bg$ and the mass ratios.  
The factor $\lambda_1$ is
constant along the trajectory, since $\ps$ is a linear combination
of $p_1$ and $p_2$:
\begin{align}
 \epsilon[p_1,p_2,\ps,a_1]=0
 \quad\Longrightarrow\quad \lambda_1(z)=\lambda_1(0).
\end{align}
The remaining $z$ dependence is therefore entirely in $\rs^{-4}$.
The substitution $z=b\tan\theta$, together with $\mu M=m_1m_2$, gives
\begin{align}
\begin{split}
 \frac{\mu^2}{p_\infty}\int_{-\infty}^{\infty}dz\,
                   \cU_{\rm 2PM}^{(1,0)}
 &=\frac{\mu^2(GM)^2 \lambda_1c^{(1,0)}}{2hp_\infty}
       \int_{-\infty}^{\infty}\frac{dz}{(b^2+z^2)^2}
       \\
 &=\frac{\mu^2(GM)^2 \lambda_1c^{(1,0)}}{2hp_\infty}
       \frac{\pi}{2b^3}
\; =\; \frac{\pi G^2Mm_1m_2\lambda_1}{4b^3\sqrt{\bg^2-1}}\,c^{(1,0)}.
 \end{split}
 \label{eq:linear-integral}
\end{align}
Matching the coefficient of $\lambda_1$ to the difference between
$N_{(2)}^{(1,0)}$ and $N_{(2),\text{iter}}^{(1,0)}$ 
gives the following result. Its first numerator term comes from
the scattering input; the last two subtract the iteration.
\begin{align}
\begin{split}
      c^{(1,0)} &= \frac{1}{\bg^2-1}\bigg[
  \frac{4m_1+3m_2}{M}\, \bg(5\bg^2-3)
  \\
  &\hskip 2cm
  - 8h\,\bg(2\bg^2-1) 
  + \frac{2m_2(m_1+m_2 \bg)}{hM^2}(2\bg^2-1)^2
\bigg] \,.
\end{split}
\label{eq:linear-potential}
\end{align}
The $(0,1)$ sector follows by exchange ($1\leftrightarrow2$).
The numerator cancels the apparent pole at $\bg=1$
(Appendix~\ref{app:checks}).

We can check the two probe limits. For a spinning probe in Schwarzschild,
$m_1\to\mu$, $m_2\to M$, and $\mu/M\to0$ give
$c^{(1,0)} \to 8\bg^3-\bg$ in agreement with \eqref{U-probe-Sch-spin-odd}.
For a spin-less probe in Kerr,
$c^{(0,1)} \to  4 \bg$ in agreement with \eqref{eq:kerr-probe-2PM}.

\paragraph{Quadratic in spin}
At quadratic order, we choose the following scalars from
\eqref{eq:building_blocks}, all even under parity and time reversal:
\begin{align}
 O\in\{a_1\cdot a_2,\ \alpha_1\alpha_2,\ \varrho_1\varrho_2,\
         a_a^2,\ \alpha_a^2,\ \varrho_a^2\},\qquad a=1,2.
\end{align}
We choose a potential without additional $\lambda_a\lambda_b/\rs^2$ terms;
the matching below tests whether these three structures in each
spin sector reproduce the scattering result for generic spin
orientations.
Each $O$ has dimensions of length squared, so the classical 2PM
radial dependence \cite[Eqs.~(6.35)--(6.36)]{Bern:2020buy} gives the form
\begin{align}
    \mathcal U^{(s^2)}_{\rm 2PM} 
 = \frac{1}{2h}\left(\frac{GM}{\rs}\right)^2\frac{1}{\rs^2}\sum_O\hat c_O\,O\,.
\label{eq:quadratic-potential}
\end{align}
Here the coefficients $\hat c_O$ are dimensionless. 
The separation projections $\alpha_a$ vary along the trajectory.
Using the spin constraints $a_a\cdot p_a=0$, 
we find
\begin{align}
 \alpha_a(z)&=\frac{a_a\cdot b+(a_a\cdot \ps)z/p_\infty}
                         {\sqrt{b^2+z^2}}, \qquad 
 \frac{a_a\cdot \ps}{p_\infty}
 =\frac{\cE_{a,\mathrm C}}{m_a\sqrt{\bg^2-1}}\varrho_a.
\end{align}
The terms odd in $z$ vanish after integration. The even terms
require three radial integrals:
\begin{align}
 \int_{-\infty}^{\infty}\frac{dz}{\rs^4}
 &=\frac{\pi}{2b^3},
 &\int_{-\infty}^{\infty}\frac{dz}{\rs^6}
 &=\frac{3\pi}{8b^5},
 &\int_{-\infty}^{\infty}\frac{z^2\,dz}{\rs^6}
 &=\frac{\pi}{8b^3}.
\end{align}
In particular, expanding $\alpha_1(z)\alpha_2(z)$ and applying
these integrals gives
\begin{align}
 \int_{-\infty}^{\infty}\frac{\alpha_1\alpha_2}{\rs^4}\,dz
 =\frac{\pi}{2b^3}\left[
   \frac34\frac{(a_1\cdot b)(a_2\cdot b)}{b^2}
   +\frac{\cE_{1,\mathrm C}\cE_{2,\mathrm C}}
           {4m_1m_2(\bg^2-1)}\varrho_1\varrho_2\right].
 \label{eq:alpha-integral}
\end{align}
Thus the $\alpha_1\alpha_2$ term contributes to both the impact
parameter and momentum projections of the spins. Including the
constant contractions $a_1\cdot a_2$ and $\varrho_1\varrho_2$, the integrated
potential gives the mixed-spin matching equation
\begin{align}
\begin{split}
  &\hat c(a_1\cdot a_2)a_1\cdot a_2
       +\frac34\hat c(\alpha_1\alpha_2)
                    \frac{(a_1\cdot b)(a_2\cdot b)}{b^2}
      \\
      &+\left[\hat c(\varrho_1\varrho_2) +\frac{\cE_{1,\mathrm C}\cE_{2,\mathrm C}}
             {4m_1m_2(\bg^2-1)}\hat c(\alpha_1\alpha_2)\right]\varrho_1\varrho_2
 =\frac{4b^3\sqrt{\bg^2-1}}{\pi G^2Mm_1m_2}
       \left(N_{(2)}-N_{(2),\mathrm{iter}}\right)^{(1,1)}.   
\end{split}
\label{eq:mixed-matching}
\end{align}
The procedure to extract the coefficients is explained in Appendix~\ref{app:coefficients}. The results are 
\begin{subequations}
\label{eq:mixed-coefficients}
\begin{align}
\begin{split}
\hat c(a_1\cdot a_2) &=
  \frac{1}{\bg^2-1}\left[2(-3 + 21\bg^2 - 20\bg^4) + 4h(1 - 12\bg^2 + 16\bg^4 - 4\bg^6)\right] 
  \\
&\quad + \frac{16\nu}{h}(\bg - 3\bg^3 + 2\bg^5) \,,
\end{split}
\\
\begin{split}
\hat c(\alpha_1\alpha_2) &=
  \frac{1}{\bg^2-1}\left[ 4(3 - 21\bg^2 + 20\bg^4) + 2h(-5 + 43\bg^2 - 58\bg^4 + 16\bg^6)\right] 
  \\
&\quad + \frac{4\nu}{h}(-7\bg + 22\bg^3 - 16\bg^5) \,,
\end{split}
\\
\begin{split}
 \hat c(\varrho_1 \varrho_2) &=
  \frac{1}{(\bg^2-1)^2}\left[ 4(-4\bg^3 + 5\bg^5) + h(-\bg + 28\bg^3 - 41\bg^5 + 10\bg^7)\right]
  \\
&\quad - \frac{\nu}{h}(\bg^2 + 14\bg^4)
  + \frac{\nu}{h^2(\bg^2-1)}(3 - 21\bg^2 + 20\bg^4) 
  \\
&\quad 
- \frac{6\nu^2}{h^3}(\bg -3\bg^3 +2\bg^5) \,.  
\end{split}
\end{align}
\end{subequations}
Applying the same procedure to the $(2,0)$ sector 
gives 
\begin{subequations}
\label{eq:self-coefficients}
 \begin{align}
\hat c(a_1^2) &=
  \frac{1}{\bg^2-1}\left[
    \frac{1}{4} f_1 
    + 2h(1 - 10\bg^2 + 10\bg^4)
  \right] - \frac{8\bg(2\bg^2-1)}{hM^2}\,m_2(m_1 + m_2 \bg), 
\\
\hat c(\alpha_1^2) &=
  \frac{1}{\bg^2-1}\left[    2 f_2  -\frac{1}{2} f_1   \right] 
+ \frac{2m_2}{hM^2}\left[6 m_1 \bg (2\bg^2-1) + m_2(1 - 10\bg^2 + 16\bg^4)\right], 
\\
\begin{split}
  \hat c(\varrho_1^2) &=
  \frac{1}{(\bg^2-1)^2}\left[ 
    f_2 +
   \frac{m_1}{4M} \!\left(9 - 66\bg^2 + 65\bg^4\right)
    + \frac{m_2}{2M} \!\left(1 - 12\bg^2 + 15\bg^4\right)
  \right] 
  \\
&\quad + \frac{m_2}{hM^2(\bg^2-1)}\left[ 8  m_1 \bg (2\bg^2-1) + 4m_2 \bg^2 ( 5\bg^2 - 3)\right] 
\\
&\quad + \frac{m_2^2}{8h^2M^2(\bg^2-1)} 
  f_1  - \frac{3\bg(2\bg^2-1)}{h^3M^4}\,m_2^3(m_1 + m_2 \bg) \,,  
\end{split}
\end{align}   
\end{subequations}
where the two polynomials are
\begin{align}
\begin{split}
    f_1 &= \frac{m_1}{M}(-15+102\bg^2 - 95 \bg^4)+\frac{4m_2}{M} (-2 + 15\bg^2 -15\bg^4) \,,
    \\  
    f_2 &= 2h(-1+8\bg^2-8\bg^4) \,.
\end{split}
\label{eq:f}
\end{align}
The $(0,2)$ coefficients follow by $1\leftrightarrow2$.
Substitution into the matching equations reproduces all three
independent spin structures in each quadratic sector for generic
orientations. The retained terms therefore suffice at this order,
and their coefficients are fixed within the form
\eqref{eq:quadratic-potential}.
This does not fix the freedom to change coordinates discussed in
Section~\ref{sec:spin-1PM}.
All coefficients have finite limits as $\bg\to1$.
In the Kerr-probe limit, the potential agrees with
\eqref{eq:kerr-probe-2PM} up to a total derivative which integrates to zero.
Appendix~\ref{app:checks} gives these checks.

\section{Discussion} \label{sec:discussion}

We proposed a manifestly covariant EOB model  
of a spinning binary. In the spin-less case, 
our UEOB model is equivalent to the LEOB model of Ref.~\cite{Damour:2025uka}. 
In the spinning case, to our knowledge, 
UEOB is the first EOB model with equations of motion in the covariant spin gauge. 
In the conservative local-in-time sector, we fixed the low-order PM/PN/SF terms of the potential $U$. 
In the $\ell$-free gauge, the spin-less $U$ is uniquely determined in the PM expansion, up to the regularity assumption of Section~\ref{sec:coord-uniqueness}.
In the spinning case, the $\ell$-free condition does not fix $U$ uniquely and leaves room for canonical equivalence.  

The UEOB model should be improved in a few obvious directions. 
First, it should incorporate \emph{all} PM/PN/SF data available in the literature, as has been pursued in other EOB models such as SEOBNR~\cite{Khalil:2023kep,vandeMeent:2023ols,Gamboa:2026jht}, TEOBResumS~\cite{Nagar:2023zxh,Albanesi:2025txj} and SEOBNR-PM~\cite{Buonanno:2024byg}. 
Second, the non-local-in-time and dissipative effects should be taken into account within the covariant formulation. 
Third, its equations should be implemented in an efficient computer code to generate the trajectories of the binary and the waveforms, to be compared with the corresponding predictions from numerical relativity. 

When the binary as a whole is regarded as a gravitational source with a multipole expansion, the boost generator can be used to define the center position of the binary~\cite{Damour:2000kk,deAndrade:2000gf,Georg:2015afa,Bernard:2017ktp,Blanchet:2018yqa}. 
It would be interesting to see if a covariant description of the center has further applications; see e.g.~\cite{Khairnar:2026mtm}.
Lastly, 
when we determine the coefficients of $U$ from the PM point of view, we used the matching of the Magnusian. Individual Magnusian terms often carry $(\bg^2-1)^{-1}$ poles, but the resulting potential is regular at $\bg=1$. 
It would be desirable to find a more direct way to compute the $U$-coefficients bypassing the Magnusian. 

\paragraph{Disclosure of AI use} 

The authors acknowledge the use of AI models (Claude Opus, ChatGPT Astra, Gemini Neon), assisting with extensive literature search,  algebraic manipulation of equations, and generation of figures. 
More substantial contributions 
include the potential for a spinning probe in Section~\ref{spin_sch} and the coordinate transformation for the Kerr metric in Section~\ref{sec:kerr-probe}. 
All outputs were independently verified by the authors, who take full responsibility for the final results.

\acknowledgments 

We are grateful to Fei Teng for helpful discussions. 
The work of HL is supported by KIAS Individual Grant PG105701. 
The work of KL is supported by the National Research Foundation of Korea (NRF) grant funded by the Korea government (MSIT) RS-2025-24533223 and KIAS Individual Grant QP106001. 
The work of SL is supported by the National Research Foundation of Korea (NRF) grant RS-2024-00351197 and KIAS Individual Grant PG006002.
The work of TR is supported by KIAS Individual Grant QP108201 via the Quantum Universe Center at KIAS.

\newpage 
\appendix

\section{Bottom-up construction from Poincar\'e algebra} \label{sec:poincare}

In Section~\ref{sec:kin-no-spin}, we derived the kinematics of the spin-less UEOB model from a manifestly covariant action. 
In this appendix, we present a complementary bottom-up approach, which reaches the same result from the Poincar\'e algebra alone. 
In view of Refs.~\cite{Lee:2023nkx,Lee:2023zuu}, 
we begin with an ansatz for a fixed-frame PM Hamiltonian 
and boost generator: 
\begin{align}
\label{main-non-spin}
\begin{split}
     &H = \cE_1 + \cE_2 \,,
    \quad 
    \vec{G} = \cE_1 \vec{x}_1 + \cE_2 \vec{x}_2 \,, 
    \\
    &\cE_a = (\vec{p}_a^{\,2} + m_a^2 + 2\mu^2 U)^{1/2} =  (\vec{p}_a^{\,2} + \bm_a^2 )^{1/2}\,.  
\end{split}
\end{align}
The common mass-shell-shift function $U$ depends on the constant parameters $(G,m_a)$ and the dynamical variables $(\vec{x}_a,\vec{p}_a)$ obeying the elementary Poisson bracket algebra 
\begin{align}
\label{eq:PB-xp}
     \pb{x_a^i}{p_b^j }=\delta_{ab}\,\delta^{ij}\qquad     (a,b=1,2)  \,.
\end{align}
The Poincar\'e algebra puts restrictions on the potential $U$, 
which is used to identify variables suitable for restoring covariance.

In the free theory (0PM) the energies of the bodies and their ratios are denoted by
\begin{align}
\label{E12-z12}
    E_a = \sqrt{\vec{p}_a^2 + m_a^2} \,, 
    \quad 
    E = E_1 + E_2\,,
    \quad 
           z_a = \frac{E_a}{E} \,,
       \quad 
       z_{12} = z_1 - z_2 \,, 
       \quad 
       \xi = z_1 z_2  \,. 
\end{align}
The relative Lorentz parameter in the free theory is defined as 
\begin{align}
\label{gamma-free}
    \gamma = \left(- \frac{p_1 \cdot p_2}{m_1 m_2}\right)_\text{free} = \frac{E_1E_2 - \vec{p}_1 \cdot \vec{p}_2}{m_1m_2} \,. 
\end{align}

\paragraph{Solving Poincar\'e algebra exactly}

We begin by reviewing the 0PM-2PM results \cite{Lee:2023nkx,Lee:2023zuu}. 
The translation/rotation generators are exact to all PM orders. 
For spin-less bodies, 
\begin{align}
    \vec{P} = \vec{p}_1 + \vec{p}_2 \,,
    \quad 
    \vec{J} = \vec{x}_1 \times \vec{p}_1 + \vec{x}_2 \times \vec{p}_2 \,. 
\end{align}
The nontrivial part of the Poincar\'e algebra consists of the ``$H/P/J$-conditions'': 
\begin{equation}
\pb{G_i}{P_j}=\delta_{ij}H,\qquad \pb{G_i}{H}=P_i,\qquad \pb{G_i}{G_j}=-\epsilon_{ijk}J_k .
\label{eq:HPJ}
\end{equation}

The 0PM Hamiltonian and the boost generator are 
\begin{align}
    H^{[0]} = E_1 + E_2 \,,
    \quad 
    \vec{G}^{[0]} = E_1 \vec{x}_1 + E_2 \vec{x}_2 \,. 
    \label{G-0PM}
\end{align}
With weighted position vectors, 
\begin{align}
\label{eq:X-r}
       \vec{X} = z_2 \vec{x}_1 + z_1 \vec{x}_2  \,,
        \quad 
      \vec{r} = \vec{x}_1 - \vec{x}_2 \,,
      \quad 
      r = | \vec{r}| \,,
      \quad
      \hat{n} = \frac{\vec{r}}{r} \,,
\end{align}
the 1PM and 2PM boost generators can be written as \cite{Lee:2023nkx,Lee:2023zuu} 
\begin{align}
    \vec{G}^{[1]} = H^{[1]} \vec{X} \,, 
    \qquad
    \vec{G}^{[2]} = H^{[2]} \vec{X} + z_{12} \frac{(H^{[1]})^2}{2E}  \vec{r} \,.  
 \label{G-1PM-2PM}
\end{align}
Using $\mathcal{E}_1^2-\mathcal{E}_2^2=E_1^2-E_2^2=E^2 z_{12}$ and $\mathcal{E}_1+\mathcal{E}_2=H$, we can rewrite the boost generator in \eqref{main-non-spin} in terms of $\Delta H = H - E$ as 
\begin{equation}
\vec G=\vec G\PM{0}+(\Delta H)\vec X + z_{12} \frac{(\Delta H)^2}{2H}\,\vec r \,.
\label{eq:G-all}
\end{equation}
The first two orders reproduce \eqref{G-1PM-2PM} exactly, 
regardless of the precise form of $H\PM{1}$, $H\PM{2}$.

\paragraph{Restrictions on $U$} 

The translation/rotation invariance requires that 
\begin{align}
    \pb{\vec{P}}{H} = 0 \,,
    \quad 
      \pb{\vec{J}}{H} = 0 
      \quad 
      \Longrightarrow
      \quad 
          \pb{\vec{P}}{U} = 0 \,,
    \quad 
      \pb{\vec{J}}{U} = 0 \,.
\end{align}
$U$ is a 3d scalar that depends on $\vec{x}_{1,2}$ only through $\vec{r} = \vec{x}_1 - \vec{x}_2$. 
This fact and the form of the ansatz \eqref{main-non-spin} ensure that the $H$-condition is automatically satisfied. 

Turning to the $P/J$-conditions, we first note that the elementary brackets \eqref{eq:PB-xp} give 
\begin{equation}
\pb{\cE_1}{\cE_2}=-\frac{\mu^2}{\cE_1\cE_2} (\vec P\cdot \vec{\nabla}_{r} U) \,,
\end{equation}
and 
\begin{equation}
\vec{\mathcal{P}} \equiv\pb{\vec{G}}{H} - \vec{P} 
= \frac{\mu^2}{\cE_1\cE_2} \left[ H\,(\cE_1 \vec{\nabla}_{p_1}+\cE_2\vec{\nabla}_{p_2})U-\vec{r}(\vec P\cdot\vec\nabla_r U)\right] \,.
\end{equation}
A direct computation of the remaining bracket gives 
\begin{equation}
\pb{G_i}{G_j}+\epsilon_{ijk}J_k = - (\cX_i \cP_j - \cX_j\cP_i)  \,,
\qquad \vec\cX=\frac{1}{H}(\cE_2\vec x_1+\cE_1\vec x_2),
\label{eq:Jidentity}
\end{equation}
where $\vec\cX$ is the dressed analogue of $\vec{X}$ in \eqref{eq:X-r}. Hence the $J$-condition follows from the $P$-condition, and the whole algebra is equivalent to
\begin{equation}
\vec{\cB}\, U \;\equiv\; \left(\cE_1\vec\nabla_{p_1}+\cE_2\vec\nabla_{p_2}- \frac{\vec r}{H}\,\vec P\cdot\vec\nabla_r \right)U = 0 \,.
\label{eq:completion}
\end{equation}

\paragraph{Solution} 

With a constant vector $\vec{\eta}$ and $\cB_\eta \equiv \vec{\eta} \cdot \vec{\cB}$, under \eqref{eq:completion}, 
we find 
\begin{equation}
\cB_\eta\,\vec r=-\frac{\vec\eta\cdot\vec r}{H}\vec P, 
\qquad 
\cB_\eta\,\vec p_a=\cE_a\vec\eta
\quad \Longrightarrow \quad
 \cB_\eta\,\cE_a=\vec p_a\cdot\vec\eta \,,
\label{eq:char}
\end{equation}
so $p^\mu_a \equiv (\cE_a, \vec{p}_a)$ transform as ``four-vectors'' 
with $\cB_\eta$ acting as a ``boost'' generator. 

Introduce the dressed total momentum four-vector, 
\begin{align}
    P^\mu \equiv p^\mu_1 + p^\mu_2 = (H,\vec{P}) \,, 
    \qquad 
    \cM^2 \equiv -P^2 \,,
\end{align}
and the covariant relative momentum four-vector 
\begin{equation}
\ps^\mu \equiv \frac12(p_1-p_2)^\mu -\frac{m_1^2-m_2^2}{2\cM^2}\,P^\mu,\qquad \ps\cdot P = 0 \,.
\label{eq:piminus}
\end{equation}
As for the position variable, $x \equiv (0,\vec{r})$ cannot transform as a four-vector since it lacks the time component.
Nevertheless, its projection orthogonal to $P$, 
\begin{align}
    \xs^\mu \equiv x^\mu + \frac{x\cdot P}{\cM^2} P^\mu \,,
    \qquad 
    \xs \cdot P = 0 \,,
\end{align}
does transform as a four-vector. 

The $\cB$ generators do not commute in general: one finds
\begin{equation}
[\cB_{\eta_1} ,\cB_{\eta_2}]\,\vec v=(\vec\eta_1 \times\vec\eta_2)\times\vec v\qquad\text{for}\quad \vec v=\vec p_1,\vec p_2,\vec r ,
\end{equation}
an infinitesimal rotation. It does vanish on rotationally invariant functions such as $U$.

On the nine-dimensional space of $(\vec p_1,\vec p_2,\vec r)$ the six generators $(\vec{J}, \vec{\cB})$ leave three independent ``Lorentz scalar'' invariants:  
\begin{align}
    \cM^2 \equiv -P^2\,,
    \qquad 
    \rs \equiv (\xs^2)^{1/2} \,, 
    \qquad 
    \ell \equiv \ps\cdot \xs \,.
\end{align}
In terms of $(\vec p_1,\vec p_2,\vec r)$, they become 
\begin{equation}
\cM = (H^2-\vec P^{2})^{1/2}, \quad 
\rs^2= \vec{r}^{\,2}+\frac{(\vec P\cdot\vec r)^2}{\cM^2} \,,\quad 
\ell =\frac12(\vec p_1-\vec p_2)\cdot\vec r-\frac{m_1^2-m_2^2}{2\mathcal M^2}\,\vec P\cdot\vec r \,.
\label{eq:invariants}
\end{equation} 

In summary, in order for the $U$ function to be compatible with 
the Poincar\'e invariance, 
it should be of the form 
\begin{align}
\label{U-general-no-spin}
    U(\vec{r}, \vec{p}_1 ,\vec{p}_2) = \cU(\cM,\rs,\ell) \,.
\end{align}
Thus we have shown that the bottom-up approach arrives at the same $U$ function with the same arguments as in the top-down approach; see \eqref{U-cU-cov}. 
Importantly, \eqref{eq:invariants} is an implicit equation; $(\cM, \rs, \ell)$ all contain $H$, hence $U$ itself. One can solve the relation recursively, order by order in $G$. 

In what follows, we will use the definitions of $\bg$ and $h$ in \eqref{bg-h} as in the main text.

\paragraph{Potential vs. Hamiltonian} 

The relation between $H$ and $U$ \eqref{main-non-spin} can be inverted:
\begin{equation}
2\mu^2 U 
=\frac{(H^2-(E_1+E_2)^2)(H^2-(E_1-E_2)^2)}{4H^2} \,.
\label{eq:kallen}
\end{equation}
Let $U\PM{n}$ denote the $\mathcal{O}(G^n)$ term of $U$. 
Expanding \eqref{eq:kallen} in $\Delta H$ gives
\begin{subequations}
\label{eq:UfromH}
\begin{align}
\mu^2 U\PM{1}&= E\xi\,H\PM{1} \,,
\\
\mu^2 U\PM{2}&= E\xi\,H\PM{2} + \frac{1}{2} (1-3\xi) (H\PM{1} )^2 \,,
\\
\mu^2 U\PM{3}&= E\xi\,H\PM{3}+ (1-3\xi)H\PM{1}H\PM{2}-\frac{1-4\xi}{2E} (H\PM{1})^3 \,,
\end{align}    
\end{subequations}
and conversely
\begin{subequations}
\label{eq:HfromU}
 \begin{align}
H\PM{1} &= \frac{1}{E\xi} \mu^2 U\PM{1} \,,
\\
H\PM{2}&=\frac{1}{E\xi} \mu^2 U\PM{2} - \frac{1-3\xi}{2E^3\xi^3} \mu^4 (U\PM{1})^2 \,,
\\
H\PM{3}&=\frac{1}{E\xi} \mu^2 U\PM{3} -\frac{1-3\xi}{E^3\xi^3} \mu^4U\PM{1}U\PM{2}+\frac{1-5\xi+5\xi^2}{2 E^5\xi^5}\mu^6 (U\PM{1})^3 \,.
\end{align}   
\end{subequations}
The PM expansion of $H$ is parametrized as 
\begin{align}
\label{PM-coeff}
    \Delta H = \mu \sum_{n\ge 1} \left(\frac{GM}{r}\right)^n \tth_n \,.
\end{align}
A similar expansion of $\cU(\cM,\rs)$ in $(GM/\rs)$ is parametrized as 
\begin{equation}
\cU(\cM, \rs) = \frac{1}{h} \sum_{n\ge1} \left(\frac{GM}{\rs}\right)^n\, u_n(\bg)  \,.
\label{eq:Useries}
\end{equation}
Recall that $\rs$ and $\bar{\gamma}$ are non-trivial functions of $(\vec{r},\vec{p}_1,\vec{p}_2)$ 
whose explicit forms are revealed only after solving the implicit relation between $U$ and $H$ discussed earlier. 
Since $\rs \neq r$ and $\bar{\gamma} \neq \gamma$, the naive expectation $U\PM{n} \propto u_n$ fails. 
There are two sources of iteration terms: the 
nonlinear map \eqref{eq:HfromU} and the dependence of \eqref{eq:Useries} on $H$ through $\cM$ and $\rs$. 
Consequently, $U\PM{n}$ receives contributions from $u_k$ for all $k\le n$.

\paragraph{Iteration}

At fixed $(\vec{r},\vec{p}_1, \vec{p}_2)$, \eqref{eq:Useries} is a function of $H$ alone. We can rewrite it as 
\begin{align}
\label{eq:Useries-var}
U = \sum_{n\ge1} \left( \frac{GM}{r} \right)^n b_n u_n \,, \qquad 
  b_n\equiv  \frac{M}{\cM} \frac{r^n}{\rs^n} = M ( \Gamma_c/H)^n (\Gamma_o/H)^{1-n} \,, 
\end{align}
where the dressed Lorentz factors are defined as 
\begin{align}
   \Gamma_c \equiv (1 - (\vec{P}^2-(\vec{P}\cdot\hat{n})^2)/H^2 )^{-1/2} \,,
    \quad 
    \Gamma_o \equiv (1 - \vec{P}^2/H^2)^{-1/2} \,,
\end{align}
generalizing the 0PM Lorentz factors introduced in Ref.~\cite{Lee:2023nkx}, 
\begin{align}
\label{gamma12}
      \vec{u}_c = \frac{\vec{P}}{E} \,, 
      \quad 
      \gamma_c = \left[ 1-\vec{u}_c^2 + (\hat{n}\cdot\vec{u}_c)^2 \right]^{-1/2} \,, \quad
\gamma_o = (1-\vec{u}_c^2 )^{-1/2} \,.
\end{align}
The iteration involves expanding in $\Delta H =  H\PM{1} + H\PM{2} + \cdots$: we need derivatives such as 
\begin{align}
    \frac{\partial{\bar{\gamma}}}{\partial H} = \frac{H}{m_1m_2} \,,
    \quad 
    \frac{\partial }{\partial H} \left(\frac{\Gamma_c}{H}\right) =  - \frac{\Gamma_c^3}{H^2} \,,
    \quad 
     \frac{\partial }{\partial H} \left(\frac{\Gamma_o}{H}\right) =  - \frac{\Gamma_o^3}{H^2} \,.
\end{align}
With $U\PM{n} = (GM/r)^n \tilde{u}_n$, we have 
\begin{align}
\begin{split}
    \tilde{u}_1 &= [b_1 u_1]_{H=E} \,,
    \\
    \tilde{u}_2 &= \left[ b_2 u_2 + \mu \tth_1 \partial_H(b_1u_1) \right]_{H=E} \,, 
    \\
    \tilde{u}_3 & = \left[ b_3 u_3 + \mu \tth_1 \partial_H (b_2u_2) + \mu \tth_2 \partial_H (b_1u_1) + \frac{\mu^2}{2} \tth_1^2 \partial_H^2(b_1u_1)\right]_{H=E} \,.
\end{split}
\end{align}
For example, the evaluation of $\tilde{u}_2$ includes 
\begin{align}
\mu\,\partial_H(b_1u_1)\big|_{H=E} = \gamma_c\,\dot u_1 - \frac{m_1m_2}{E^2}\,\gamma_c^3\,u_1\,, 
\end{align}
where the dot denotes 
\begin{align}
    \dot{u}_1(\gamma) = \left. \frac{du_1(x)}{dx} \right|_{x=\gamma} \,. 
 \end{align}

With dimensionless ratios $\kappa = m_1 m_2/(E_1 E_2)$ and $\epsilon = E/M$, 
the resulting Hamiltonian coefficients of the PM expansion \eqref{PM-coeff} are
\begin{subequations}
    \begin{align}
\tth_1 &= \gamma_c\,\kappa\,u_1\,, 
\label{eq:H1}
\\
\tth_2 &= \gamma_c^2\left[\frac{\kappa\,u_2}{\gamma_o} + \kappa^2\epsilon\,u_1\dot u_1
      + \frac{(3\xi-1-2\xi\gamma_c^2)}{2}\,\kappa^3\epsilon\,u_1^2\right], 
\label{eq:H2}
      \\
      \begin{split}
\tth_3 &= \gamma_c^3\Big\{\frac{\kappa\,u_3}{\gamma_o^2} + \frac{\kappa^2\epsilon}{\gamma_o}\frac{d(u_1u_2)}{d\gamma}
      + \kappa^3\epsilon\Big[\gamma_o\xi+\frac{1}{\gamma_o}(3\xi-1-3\xi\gamma_c^2)\Big]u_1u_2
      \\
      &\qquad + \kappa^3\epsilon^2\Big[u_1\dot u_1^2+\tfrac12u_1^2\ddot u_1\Big] + \frac{(10\xi-3-6\gamma_c^2\xi)}{2}\,\kappa^4\epsilon^2\,u_1^2\dot u_1 \\
    &\qquad 
      + \frac{5\xi^2-5\xi+1-\xi(10\xi-3)\gamma_c^2+5\xi^2\gamma_c^4}{2}\,\kappa^5\epsilon^2\,u_1^3\Big\}.
          \label{eq:H3}
      \end{split}
\end{align}
\end{subequations}
The 1PM and 2PM coefficients are well known (see Section~\ref{sec:3PM} for details):
\begin{equation}
u_1(\gamma) =- (2\gamma^2-1) \,,
\quad 
u_2(\gamma) =-\frac{3}{4} (5\gamma^2-1) \,.
\label{eq:N12grav}
\end{equation}
Inserting these into \eqref{eq:H1}--\eqref{eq:H2} reproduces
the general frame $H\PM{1}$ in Refs.~\cite{Jones:2022aji,Lee:2023nkx}, 
\begin{subequations}
\begin{align}
\label{H-1PM}
\begin{split}
      H\PM{1} &= - \frac{G}{r} \left(   \frac{m_1^2 m_2^2}{E_1 E_2}  \right) \gamma_c (2\gamma^2 -1) \,, 
\end{split}
\end{align}
and the general frame $H\PM{2}$ in Ref.~\cite{Lee:2023zuu}, 
\begin{align}
\label{H-2PM}
\begin{split}
&H\PM{2} 
= \frac{G^2 }{r^2} M m_1 m_2 \left[F_1+F_2+F_{3} \right]\,,
\\
&F_1 = -\frac{3}{4} \left( \frac{m_1m_2}{E_1E_2}\right)  \gamma_c^2\gamma_o^{-1} (5\gamma^2 -1 ) \,,
    \quad
    F_{2} = 4 \left( \frac{m_1m_2}{E_1E_2}\right)^2 \frac{E}{M} \gamma_c^2  \gamma(2\gamma^2-1) \,,
    \\
     &F_{3} = -\frac{1}{2} \left( \frac{m_1m_2}{E_1E_2}\right)^3 \frac{E}{M} \gamma_c^2 \left[ (1-3\xi) +  2 \gamma_c^2 \xi\right] (2\gamma^2-1)^2 \,. 
\end{split}
\end{align}
\end{subequations}
In the COM frame, both $\gamma_c$ and $\gamma_o$ become 1, 
so the dependence on $(\gamma_c, \gamma_o)$ is a
notable indicator of the frame dependence. 

Knowing $u_3$ would produce the general frame $H\PM{3}$ via \eqref{eq:H3}, which should reduce to $H\PM{3}_\text{COM}$ first obtained in Ref.~\cite{Bern:2019nnu}. Conversely, $H\PM{3}_\text{COM}$ can be used to determine $u_3$. A more efficient way to determine $u_3$ is to use the deflection angle (or equivalently radial action or Magnusian) as carried out in Section~\ref{sec:3PM}.

\section{Uniqueness of the \texorpdfstring{$\ell$}{l}-free gauge} \label{sec:uniqueness-proof}

In this appendix, we prove the statement of Section~\ref{sec:coord-uniqueness} that the $\ell$-free gauge fixes the spin-less potential $\cU$ uniquely in the PM expansion. We also show that the gauge can always be reached. 

We use the six invariants \eqref{eq:six_invariants}. By the algebra \eqref{eq:six_algebra}, any two Poincaré-invariant functions $F$ and $G$ satisfy
\begin{equation}
  \{F, G\}
  = \left(\frac{\partial F}{\partial \tau_\text{rel}}\frac{\partial G}{\partial \varphi_-}
        - \frac{\partial F}{\partial \varphi_-}\frac{\partial G}{\partial \tau_\text{rel}}\right)
  + \left(\frac{\partial F}{\partial \cT}\frac{\partial G}{\partial \cK}
        - \frac{\partial F}{\partial \cK}\frac{\partial G}{\partial \cT}\right) ,
  \label{eq:exact_PB}
\end{equation}
with $\cM$ and $\cJ$ held fixed. 

\paragraph{Perturbative uniqueness}

Consider two actions $S_\text{cov}[U]$ and $S_\text{cov}[U']$ of the form~\eqref{eq:action-cov}, with constraint surfaces 
\begin{align}
    \Sigma = \{\varphi_- = 0,\, \tilde{\varphi}_+ = 0\}\quad \mbox{and} \quad \Sigma' = \{\varphi_- = 0,\, \tilde{\varphi}'_+ = 0\} \,.
\end{align} 
A Poincaré-invariant canonical transformation $\Phi = e^{\{C,\circ\}}$ 
establishes physical equivalence between $U$ and $U'$ if $\Phi$ maps $\Sigma$ onto $\Sigma'$. Allowing for an invertible redefinition of the einbeins $e_a$, this means
\begin{equation}
  e^{\{C,\circ\}}\varphi_a = \sum_{b=1,2} M_{ab}\,\varphi'_b , \qquad \det M \neq 0 ,
  \label{eq:weak_equiv}
\end{equation}
or equivalently that both $e^{\{C,\circ\}}\varphi_-$ and $e^{\{C,\circ\}}\tilde{\varphi}_+$ vanish weakly on $\Sigma'$. 

Let $\cU(\cM, \rs)$ and $\cU'(\cM, \rs)$ be two $\ell$-independent potentials of the form~\eqref{eq:PM_U} that are canonically equivalent via $\Phi = e^{\{C,\circ\}}$ in the sense of~\eqref{eq:weak_equiv}, where the Poincaré-invariant generator $C = \sum_{k \ge 1} C^{[k]}$, with $C^{[k]} = \mathcal{O}(G^k)$, is \emph{regular}: each $C^{[k]}$ is a smooth function on phase space wherever $\rs > 0$. In particular, $C^{[k]}$ is smooth at the head-on configurations $\cJ = 0$, $\rs > 0$, i.e.\ at $c \equiv \ell / (\rs |\ps|) = \pm 1$. 
Then $\cU'(\cM, \rs) = \cU(\cM, \rs)$ to all orders in $G$, and $\Phi$ is trivial: it is composed of world-line reparametrizations, generated by $\beta_1 \varphi_1 + \beta_2 \varphi_2$, and of flows generated by functions of $\cM$ alone, which are translations along $P^\mu$ and leave every $\varphi_a$ invariant. 

We do not require $C \to 0$ as $\rs \to \infty$. By dimensional analysis, $C^{[n]} \propto \rs^{\,1-n}$ at fixed momenta, so a 1PM generator never decays. For example, $C^{[1]} = -GM\,\ell/\rs$ shifts $\rs \to \rs + GM$ and relates the Schwarzschild and isotropic coordinates of a probe at 1PM.

To prove the uniqueness, we proceed by induction on the PM order $n \ge 1$. Assume that for all $k < n$ we have already established $\cU'^{[k]} = \cU^{[k]}$ and, after stripping off trivial generators, 
that $C^{[k]} = 0$. 

Then $C = C^{[n]} + \mathcal{O}(G^{n+1})$ and
\begin{equation}
  \tilde{\varphi}'_+ = \tilde{\varphi}_+ + \mu^2\,\delta\cU^{[n]}(\cM, \rs) + \mathcal{O}(G^{n+1}) ,
  \qquad
  \delta\cU^{[n]}(\cM, \rs) \equiv \frac{1}{h}\left(\frac{GM}{\rs}\right)^n \delta u_n(\bar{\gamma}) ,
\end{equation}
with $\delta u_n \equiv u'_n - u_n$. Because $C = \mathcal{O}(G^n)$ with $n \ge 1$, all nested brackets in $e^{\{C,\circ\}}$ start at $\mathcal{O}(G^{2n}) \subseteq \mathcal{O}(G^{n+1})$, so
\begin{align}
\begin{split}
  e^{\{C,\circ\}}\varphi_- &= \varphi_- + \{C^{[n]}, \varphi_-\} + \mathcal{O}(G^{n+1}) , \\
  e^{\{C,\circ\}}\tilde{\varphi}_+ &= \tilde{\varphi}_+ + \{C^{[n]}, \tilde{\varphi}_+^{[0]}\} + \mathcal{O}(G^{n+1}) ,
  \end{split}
\end{align}
where $\tilde{\varphi}_+^{[0]} \equiv \mu\cK - \frac{1}{2} p_\infty^2(\cM)$.

Restricting to $\Sigma'$, where $\varphi_- = 0$, $\tilde{\varphi}_+ = -\mu^2\,\delta\cU^{[n]} + \mathcal{O}(G^{n+1})$, and the leading constraint surface is the free mass shell $\Sigma^{[0]} = \{\varphi_- = 0,\, 2\mu\cK = p_\infty^2(\cM)\}$, Eq.~\eqref{eq:weak_equiv} at $\mathcal{O}(G^n)$ yields two conditions via the exact bracket~\eqref{eq:exact_PB}:
\begin{subequations}
 \begin{align}
  \left.\frac{\partial C^{[n]}}{\partial \tau_\text{rel}}\right|_{\Sigma^{[0]}} &= 0 , \label{eq:master_trel} \\
  \left.\frac{\partial C^{[n]}}{\partial \cT}\right|_{\Sigma^{[0]}} &= \mu\,\delta\cU^{[n]}(\cM, \rs) . \label{eq:master_T}
\end{align}   
\end{subequations}
Eq.~\eqref{eq:master_trel} states that $C^{[n]}|_{\Sigma^{[0]}}$ is independent of the relative time $\tau_\text{rel}$.

Now work in the scattering domain $\bar{\gamma} > 1$, where on $\Sigma^{[0]}$ we have
\begin{align}
\begin{split}
  &|\ps| = \sqrt{2\mu\cK} = p_\infty(\cM) = \frac{\mu}{h}\sqrt{\bar{\gamma}^2 - 1} > 0 ,
  \\
  &v \equiv \frac{|\ps|}{\mu} = \frac{\sqrt{\bar{\gamma}^2 - 1}}{h} > 0 ,
  \qquad
  b \equiv \frac{\cJ}{|\ps|} ,   
\end{split}
\end{align}
so that $\rs = \sqrt{b^2 + v^2\cT^2}$. Define the dimensionless angle cosine
\begin{equation}
  c \equiv \frac{\ell}{\rs |\ps|} = \frac{v\cT}{\rs} \in [-1, 1] , \qquad
  1 - c^2 = \frac{b^2}{\rs^2} = \frac{\cJ^2}{\rs^2 \ps^2} .
\end{equation}
Since $C^{[n]}|_{\Sigma^{[0]}}$ does not depend on $\tau_\text{rel}$, it is a function of $(\cM, \rs, c)$ alone. The dimensions are 
\begin{align}
   [C] = [L][M]\,,\quad [GM] = [L]\,,\quad [\mu] = [\cM] = [M] \,,\quad 
   [\rs] = [L]\,,\quad [\bar{\gamma}] = [c] = 1 \,.   
\end{align}
Since $G$ enters $C^{[n]}$ only through the overall factor $G^n$, dimensional analysis fixes the $\rs$-dependence to
\begin{equation}
  C^{[n]}\Big|_{\Sigma^{[0]}} = \frac{\mu(GM)^n}{\sqrt{\bar{\gamma}^2 - 1}}\,\frac{F_n(\bar{\gamma}, c)}{\rs^{n-1}} .
  \label{eq:scaling_ansatz}
\end{equation}
At fixed $(\cJ, \cM)$ on $\Sigma^{[0]}$, we have $\partial_{\cT} \rs = v c$ and $\partial_{\cT} c = (v/\rs)(1 - c^2)$. Substituting~\eqref{eq:scaling_ansatz} into~\eqref{eq:master_T} and using $v/\sqrt{\bar{\gamma}^2 - 1} = 1/h$, all overall factors cancel, leaving the ordinary differential equation
\begin{equation}
  (1 - c^2)\,F_n'(\bar{\gamma}, c) - (n - 1)\,c\,F_n(\bar{\gamma}, c) = \delta u_n(\bar{\gamma}) ,
  \label{eq:ode}
\end{equation}
where the prime denotes $\partial_c$. Multiplying by the integrating factor $(1 - c^2)^{(n-3)/2}$ puts~\eqref{eq:ode} in total-derivative form:
\begin{equation}
  \frac{\partial}{\partial c}\!\left[ (1 - c^2)^{(n-1)/2}\, F_n(\bar{\gamma}, c) \right]
  = \delta u_n(\bar{\gamma})\,(1 - c^2)^{(n-3)/2} .
  \label{eq:ode_int}
\end{equation}
We treat $n = 1$ and $n \ge 2$ separately. 
At 1PM, Eq.~\eqref{eq:ode} integrates to
  \begin{equation}
    F_1(\bar{\gamma}, c) = \frac{\delta u_1(\bar{\gamma})}{2}\,\ln\frac{1+c}{1-c} + f_1(\bar{\gamma}) .
    \label{eq:n1_sol}
  \end{equation}
Regularity at $c = \pm 1$ forces $\delta u_1(\bar{\gamma}) = 0$. The remaining $C^{[1]}|_{\Sigma^{[0]}} \propto f_1(\bar{\gamma})$ is a function of $\cM$ alone. It commutes with $\varphi_a$ and can be stripped off as a trivial generator, leaving $F_1 = 0$.

For $n\ge 2$, $F_n(\bar{\gamma}, c)$ is finite at $c = \pm 1$ by regularity, 
so $(1 - c^2)^{(n-1)/2} F_n(\bar{\gamma}, c)$ vanishes at both endpoints $c = \pm 1$. Integrating~\eqref{eq:ode_int} therefore gives
  \begin{equation}
    0 = \delta u_n(\bar{\gamma}) \int_{-1}^{+1} (1 - c^2)^{(n-3)/2}\, dc
      = \delta u_n(\bar{\gamma})\,\frac{\sqrt{\pi}\,\Gamma\left((n-1)/2\right)}{\Gamma(n/2)} .
  \end{equation}
  Since the integral is strictly positive for every $n \ge 2$, it follows that $\delta u_n(\bar{\gamma}) = 0$. Eq.~\eqref{eq:ode_int} then implies $(1 - c^2)^{(n-1)/2} F_n(\bar{\gamma}, c) = f_n(\bar{\gamma})$, and evaluating at $c = \pm 1$ forces $f_n(\bar{\gamma}) = 0$, hence $F_n \equiv 0$.

In both cases, $\delta u_n(\bar{\gamma}) = 0$ and $C^{[n]}|_{\Sigma^{[0]}} \equiv 0$. Because $C^{[n]}$ vanishes identically on $\Sigma^{[0]}$, it lies in the leading constraint ideal:
\begin{equation}
  C^{[n]} = \beta_1^{[n]}\varphi_1^{[0]} + \beta_2^{[n]}\varphi_2^{[0]}
          = \beta_1^{[n]}\varphi_1 + \beta_2^{[n]}\varphi_2 + \mathcal{O}(G^{n+1}) ,
\end{equation}
where $\beta_a^{[n]}$ inherit the regularity of $C^{[n]}$. Composing $\Phi$ on the right with the exact constraint-preserving reparametrization $e^{-\{\beta_1^{[n]}\varphi_1 + \beta_2^{[n]}\varphi_2, \circ\}}$ leaves $\cU$ and $\cU'$ unchanged while setting $C^{[n]} = 0$ identically. 
This completes the induction. 
The proof was given for $\bg > 1$. Since the coefficients $u_n(\bg)$ are analytic at $\bg = 1$, the result extends to the bound domain $\bg < 1$. 

\paragraph{Reaching the $\ell$-free gauge} 
The same equation shows that the gauge can always be reached. Let $(1/h) (GM/\rs)^n \hat{u}_n(\bg, c)$ be the $\mathcal{O}(G^n)$ potential on $\Sigma^{[0]}$ in a generic gauge, including the iteration of lower-order generators, with $\hat{u}_n$ smooth and even in $c$ (time-reversal invariance). Replacing $\delta u_n(\bg)$ in \eqref{eq:ode} by $u_n(\bg) - \hat{u}_n(\bg, c)$, a regular solution $F_n$ exists if and only if
\begin{align}
\begin{split}
   u_1(\bg) &= \hat{u}_1(\bg, \pm 1) \,, 
   \\
   u_n(\bg) &= \frac{\Gamma(n/2)}{\sqrt{\pi}\,\Gamma\left((n-1)/2\right)} \int_{-1}^{+1} (1 - c^2)^{(n-3)/2}\, \hat{u}_n(\bg, c)\, dc 
   \qquad (n \ge 2) \,.
\end{split}
\end{align}
For instance, a probe in Schwarzschild coordinates has $\hat{u}_1 = -\bg^2 - (\bg^2 - 1) c^2$, which gives $u_1 = -(2\bg^2 - 1)$.

\section{Radial action} \label{sec:radial-action}

In the spin-less quasi-Newtonian mechanics, the radial action is a function of the conserved COM energy $E$ and 
angular momentum $J$. Equivalently, it can be regarded as a function of the magnitude $p$ of the asymptotic momentum and the impact parameter $b$: 
\begin{align}
    E = \frac{p^2}{2\mu} \,, 
    \quad 
    J = pb \,.
\end{align}
Eq.~(A.26) of Ref.~\cite{Kim:2024svw} states that, 
in our sign convention, 
\begin{align}
\label{radial-action-old} 
\begin{split}
    N = \sum_{n=1}^\infty \frac{p}{2\,n!} \int_{-\infty}^{+\infty} dz\,  (\partial_\rho)^{n-1}[\rho^{n-1}  \widetilde{U}(\rho)^n ]\,, 
\end{split}
\end{align}
where $\widetilde{U}$ is some effective potential 
that depends on $p$ and $\rho \equiv b^2 + z^2$. 

We can show that \eqref{radial-action-old} implies 
the formula \eqref{radial-V} in Section~\ref{sec:3PM} (reproduced here) 
\begin{align}
\label{radial-V-re}
    N = \sum_{n\ge 1} \frac{(-1)^{n-1}}{n!} (\partial_\mathcal{K})^{n-1} \int_{-\infty}^{+\infty} d\tau \, V(\tau)^n\,, 
\end{align}
upon a suitable identification of variables (this appendix vs. Section~\ref{sec:3PM}):
\begin{align}
    b =  b \,,
    \quad 
    p =  |\ps| \,,
    \quad 
    E = \cK \,, 
    \quad 
    J =  \cJ  \,, 
    \quad 
       z = \frac{p}{\mu} \tau \,,
     \quad 
     \widetilde{U} = \frac{2\mu^2}{p^2} U = \frac{1}{\cK} V\,.
\end{align}
We also note that 
\begin{align}
\label{rho-to-tau-sq}
    \rho = \frac{\cJ^2}{2\mu \cK} + \frac{2\cK}{\mu}\tau^2 \,,
    \quad 
    p \, dz = 2\cK d\tau \,. 
\end{align}
The equality of \eqref{radial-action-old} and \eqref{radial-V-re} 
amounts to 
\begin{align}
\label{moving-derivatives}
  (-1)^{n-1}  \cK^{n-1} (\partial_\cK)^{n-1} \int_{-\infty}^{+\infty} d\tau \, V(\tau)^n =   \int_{-\infty}^{+\infty} d\tau (\partial_\rho)^{n-1}[\rho^{n-1}  V(\tau)^n ] \,.
\end{align}
It holds trivially for $n=1$. 
To extend it to all $n$, we need to move the derivatives from inside the integral to outside. 
At fixed $\cJ,\cM$, changing $\cK$ changes both $b$ and $p$. 
Eq.~\eqref{rho-to-tau-sq} implies 
\begin{align}
   \cK\partial_{\cK}\rho=\tau\partial_\tau\rho-\rho \,.
\end{align}
For any function $f(\rho)$ with no further $\cK$ dependence, the chain rule gives
\begin{align}
\label{KdK-rhodrho}
    \cK \partial_{\cK} f(\rho) = 
    \tau \partial_\tau f(\rho) - \rho \partial_\rho f(\rho)
    = \partial_\tau[\tau f(\rho)]-\partial_\rho[\rho f(\rho)] .
\end{align}
For a function $f(\rho)$ that decays faster than $\rho^{-1/2}$ as $\rho \rightarrow \infty$, define the $\tau$-integral
\begin{align}
    \cI[f] = \int_{-\infty}^{+\infty} d\tau\, f(\rho) \,.
\end{align}
Upon integration of \eqref{KdK-rhodrho}, the total derivative term drops out and leaves 
\begin{align}
    \cK \partial_\cK \cI[f] = -\cI[\partial_\rho(\rho f)] \,.
\end{align}
Iterating this identity, we get 
\begin{align}
\begin{split}
\mathcal{K}^{n-1} \partial_{\mathcal{K}}^{n-1} \cI[f] 
&=\prod_{j=0}^{n-2}\left(\mathcal{K} \partial_{\mathcal{K}}-j\right) \cI [f]
\\
&=(-1)^{n-1} \cI \left[\prod_{j=1}^{n-1}( \rho \,\partial_\rho+j) f\right]  
= (-1)^{n-1} \cI \left[\partial_\rho^{n-1}\left(\rho^{n-1} f\right)\right] \,.
\end{split}
\end{align}
Setting $f(\rho) = V(\rho)^n$ $(n\ge 2)$, which decays as $\rho^{-1}$ or faster, we arrive at \eqref{moving-derivatives}.

\section{0SF and 1PM with spin}

\subsection{New coordinates for Kerr} \label{sec:kerr-more}

The new coordinates $(t,\vec{x})$ introduced in Section~\ref{sec:kerr-probe} do not cover the whole Kerr geometry. To determine which part the coordinates cover, we start from the range of $Q$. The inner and outer horizons in BL coordinates are at $R_\pm=GM\pm Q_H$, where $Q_H\equiv\sqrt{(GM)^2-a^2}$. The function $\Delta$ vanishes at the horizons and is positive everywhere except in the region between the horizons, $R_{-}<R<R_{+}$, where it becomes negative. The corresponding range of $Q$ is given by
\begin{equation}
\begin{aligned}
  \text{Region (A)}&: R_{+}\le R < \infty\,,\qquad Q_H\leq Q <\infty\,,
  \\
  \text{Region (B)}&: 0\leq R\leq R_-\,,\qquad-Q_H\leq Q \leq a-GM \,.
\end{aligned}\label{Q-range}
\end{equation}
Region (A) is outside of the outer horizon and Region (B) is inside of the inner horizon. 
In region (B), $Q<0$, but $\tR+\sqrt{\tR^2+a^2}$ is positive, so the second equation of \eqref{R-tR-1} cannot be satisfied. Thus, real $\tR$ exists only in region (A), where $Q>Q_H$.

For $Q\ge Q_H$ the relation \eqref{R-tR-1} is inverted by
\begin{equation}\label{R-Q}
\tR=\frac{Q^2-a^2}{2Q}\,,\qquad
R-GM=\frac{Q^2+Q_H^2}{2Q}\,,\qquad
\sqrt{\Delta}=\frac{|Q^2-Q_H^2|}{2Q}\,,
\end{equation}
and since $\tR$ increases with $Q$,
\begin{equation}
  \tR_H\le\tR<\infty\,,
  \qquad
  \tR_H=\frac{(GM)^2-2a^2}{2\sqrt{(GM)^2-a^2}}\,,
\label{tR-range}\end{equation}
where $\tR_H$ is the image of the outer horizon $R_+$. For $a=0$ it reduces to $GM/2$, which is the horizon value in isotropic Schwarzschild coordinates. As the spin grows, $\tilde R_H$ decreases, vanishes at $a=GM/\sqrt2$, and $\tilde R_H\to-\infty$ in the extremal limit, where $\tilde R$ takes all real values. 

\begin{figure}[t]
\centering
\includegraphics[width=0.9\linewidth]{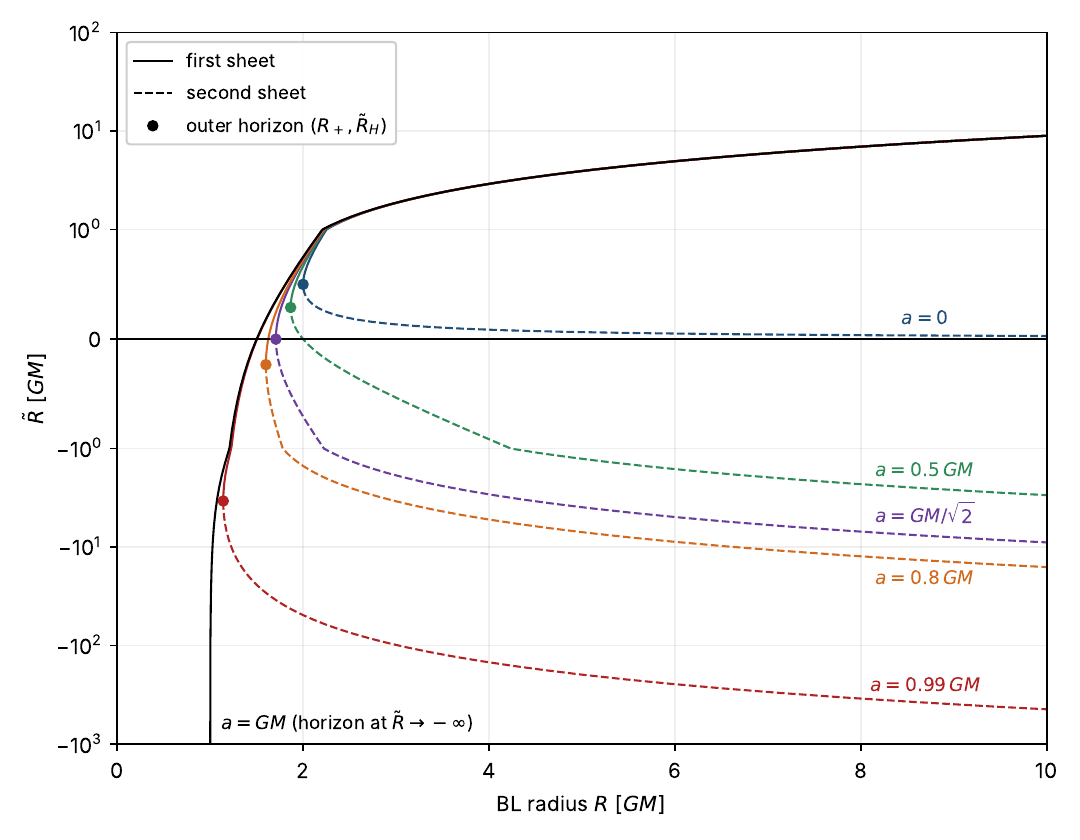}
\caption{$\tR$ as a function of the BL radius $R$ for $GM=1$, with each curve labeled by its spin.
Solid curves: first sheet ($Q>Q_H$). Dashed curves: second sheet ($0<Q<Q_H$).
Dots: outer horizon $(R_+,\tR_H)$. For $a=GM$ there is only one sheet.}
\label{fig:tR-R}
\end{figure}

Read in the opposite direction, as an equation for $\tR$ at fixed $R$, the first relation in \eqref{R-tR-2} has two real solutions for every $R>R_+$. Solving the second equation of \eqref{R-Q} gives $Q_\pm=R-GM\pm\sqrt{\Delta}$, both of which are positive. The corresponding $\tR$ are
\begin{equation}
  \tR_\pm(R)=\frac{\big[(GM)^2-2a^2\big](R-GM)\pm(GM)^2\sqrt{\Delta}}{2\big[(GM)^2-a^2\big]}\,.
\label{tR-pm}\end{equation}
Both expressions yield the same $R$. 
They coincide at the horizon, $\tR_\pm(R_+)=\tR_H$, and elsewhere $\tR_+-\tR_-=(GM)^2\sqrt{\Delta}/Q_H^2>0$.
Every point with $R>R_+$ is thus represented by two sheets glued along $\tR=\tR_H$:
\begin{equation}\label{sheets}
  \text{first sheet:}\ \ \tR=\tR_+(R)\in[\tR_H,\infty)\,,
  \qquad
  \text{second sheet:}\ \ \tR=\tR_-(R)\in(-\infty,\tR_H]\,.
\end{equation}
The two sheets are exchanged by $Q\to Q_H^2/Q$ for every $a<GM$, which leaves $R$ unchanged. Region (A), the exterior of the outer horizon containing our asymptotic observers, is therefore the first sheet. Figure~\ref{fig:tR-R} shows $\tR$ against $R$ for several values of $a$. On the first sheet $\tR$ grows with $R$ and is bounded from below by its value at the horizon. The minimum $\tR_{\min}=\tR_H$ exists for every $a<GM$, and \eqref{tR-range} shows how it depends on the spin: it is positive for $a<GM/\sqrt{2}$, zero at $a=GM/\sqrt{2}$, and negative above. 

This is the structure familiar from isotropic Schwarzschild coordinates. At $a=0$, \eqref{tR-pm} reduces to $\tR_\pm=\frac12\big[R-GM\pm\sqrt{R(R-2GM)}\big]$, the two solutions meet at the horizon $\tR=GM/2$, where $R$ attains its minimum, and the inner branch $\tR<GM/2$ is a second copy of the exterior. The only difference is that for the Kerr case the second sheet extends to $\tR\to-\infty$ rather than ending at $\tR\to0^+$. As in the Schwarzschild case, our physical region is the first sheet.

Note that the sign of $\tR_H$ is important because the Cartesian coordinates only cover $\tR\ge0$, and by \eqref{eq:Rks} the surface $\tR=0$ is the disk $x^2+y^2\le a^2$, $z=0$. For $a<GM/\sqrt2$, $\tilde R_H>0$ and the Cartesian chart contains the whole first sheet, $\tilde R\ge\tilde R_H$, together with the part $0\le\tilde R<\tilde R_H$ of the second sheet. The latter is not needed, and we keep only the first sheet. At $a=GM/\sqrt{2}$ the spheroid degenerates onto the disk. For $a>GM/\sqrt{2}$, $\tR_H<0$ and the disk lies outside the horizon, in the physical region. By \eqref{R-Q} it is then the surface of constant BL radius
\begin{equation}\label{R-disk}
R=R_{\rm disk}\equiv GM+\frac{(GM)^2}{2a}\,,\qquad Q=a\,,
\end{equation}
with $R_{\rm disk}>R_+$. The Cartesian chart covers only $R\ge R_{\rm disk}$, while the horizon and the shell $R_+<R<R_{\rm disk}$ sit at $\tR<0$, on the far side of the disk. The surface $R=R_{\rm disk}$ is parametrized by $(\theta, \phi)$ and the map to $\vec{x}$ coordinates flattens it onto the disk. The hemisphere $\theta<\pi/2$ goes to the upper face, $\theta>\pi/2$ to the lower face, and the equator to the boundary ring $x^2+y^2=a^2$, $z=0$. This disk and its boundary ring have nothing to do with the disk and ring usually associated with the source of the Kerr metric \cite{Israel:1970kp}, which is the ring singularity at $R=0$ and $\theta=\pi/2$. Harmonic coordinates for Kerr share this feature \cite{Damgaard:2026ocb}. Hence $\Sigma\ge R_+^2$ and all curvature invariants are bounded in $(t,\vec{x})$.

On the ring $\tS=\tR^2+a^2\cos^2\theta$ vanishes while $\Sigma\to R_{\rm disk}^2$, so the conformal factor $\Sigma/\tS$ and the coefficient of $\omega^2$ in \eqref{kerr-iso} diverge. This is only a coordinate singularity, and the ring is an ordinary place in the Kerr geometry. 
At the horizon $\tR=\tR_H$, the divergent BL term $\Sigma\,dR^2/\Delta$ becomes $\Sigma\,d\tR^2/(\tR^2+a^2)$, so all covariant metric components in $(t,\tR,\theta,\phi)$ are finite and analytic there. However, because $t$ remains the BL time, the $(t,\phi)$ block degenerates at $\tR=\tR_H$ ($\det g_{(t,\phi)}=-\Delta\sin^2\theta=0$) and the inverse metric~\eqref{kerr-iso-inv} still diverges as $1/\Delta$, just as in isotropic Schwarzschild coordinates. Moreover, for $a>GM/\sqrt{2}$ the horizon lies at $\tR_H<0$, outside the Cartesian $(t,\vec{x})$ chart.

\subsection{Canonical spin matching for a probe} \label{sec:sch-probe-derivation}

We derive the $\cO(S^1)$ part of the spinning probe potential $U^{(s^1)}_{\rm probe,Sch}$ stated in \eqref{U-probe-Sch-spin}. The key idea is to identify the canonical spin from GR with that from UEOB. 

\paragraph{Tetrad and connection} 

Throughout this single-probe subsection, lowercase Latin letters $a,b,c$ denote local Lorentz (tetrad) indices---with split time and space components written $\hat{0}, \hat{i}, \hat{j}, \hat{k}$---while Greek indices $\mu,\nu$ (with components $0, i, j, k, l$) denote curved coordinate indices. We use the textbook notations for tetrad:
\begin{align}
    g_{\mu\nu} = \eta_{ab} e^a{}_\mu e^b{}_\nu \,.
\end{align}
The tetrad one-form and the torsion-free spin-connection one-form 
are defined as
\begin{align}
    e^a = e^a{}_\mu dx^\mu \,,
    \quad 
    \omega_{ab} = \omega_{\mu ab} dx^\mu \,.
\end{align}
They satisfy the Cartan structure equation, 
\begin{align}
    de^a + \omega^a{}_b \wedge e^b = 0 \,,
    \quad 
    \omega_{ab} = - \omega_{ba} \,. 
\end{align}
For the isotropic Schwarzschild metric, 
in the diagonal basis (identifying spatial index values of $\hat{i}$ and $i$ for this diagonal triad)
\begin{align}
    e^{\hat{0}} = \sqrt{A}\, dt\,, \quad e^{\hat{i}} = \sqrt{B}\, dx^i \,, 
\end{align}
the non-vanishing components of $\omega_{\mu}{}^{ab}$ are 
 \begin{align}
 \label{spin-conn-sch}
    \omega_0{}^{\hat{0}\hat{i}} = - \omega_0{}^{\hat{i}\hat{0}}= \frac{A'}{2\sqrt{AB}} \frac{x^i}{r} \,,
    \qquad 
    \omega_k{}^{\hat{i}\hat{j}} = \frac{B'}{2B} \left(\delta^{\hat{i}}_k \frac{x^j}{r} -  \delta^{\hat{j}}_k \frac{x^i}{r}\right) \,.  
\end{align}   

\paragraph{Spinning probe in GR}

At the linear order in spin, the symplectic potential for a spinning probe in a curved background is given by (see Ref.~\cite{Kim:2026bqi} for a review)
\begin{align}
    \theta_{\mathrm{GR}}=\pi_\mu d x^\mu+\frac{1}{2} S_{a b} \Lambda^{a A} D \Lambda^b{}_A, \quad 
    D \Lambda^b{}_A = d \Lambda^b{}_A 
    + \omega^b{ }_c \,\Lambda^c{}_A  \,, 
\end{align}
where $\pi_\mu$ is the covariant kinetic momentum. In terms of the canonical momentum, 
\begin{align}
    \theta_{\mathrm{GR}} = p_\mu d x^\mu+\frac{1}{2} S_{a b} \Lambda^{a A} d \Lambda^b{}_A, \quad 
  p_\mu = \pi_\mu -\frac{1}{2} \omega_{\mu ab} S^{ab} \,.
\end{align}
In the canonical picture, $\theta_\text{GR}$ is identical to that of the flat spacetime. The curved metric enters only through (spin and mass-shell) constraints. 

At $\mathcal{O}(S^0)$, the local tetrad momentum components $\pi^a = e^a{}_\mu \pi^\mu$ and curved coordinate components $p^\mu = g^{\mu\nu} p_\nu$ are 
\begin{align}
\label{pi-p-cano}
\begin{split}
   \pi^{\hat{0}} = -p_0/\sqrt{A} = \mu \gamma/\sqrt{A}\,, &\quad 
 \pi^{\hat{k}} = p_k/\sqrt{B}\,, 
 \\
 \quad p^0 = - p_0/A = \mu\gamma/A\,, &\quad p^k = p_k/B \,.    
\end{split} 
\end{align}

\paragraph{Spin constraints in GR}

The spin-gauge generator in GR is  
\begin{align}
    \psi_{i}^\text{GR} = \frac{1}{2} (\hat{\pi}^a + \Lambda^a{}_0 ) S_{ab} \Lambda^b{}_i \,,
\end{align}
where $\hat{\pi}^a \equiv \pi^a/\mu$.
The canonical spin-gauge fixing is done by 
\begin{align}
    \chi_i^\text{GR} = \Lambda^{\hat{0}}{}_i = 0 \,. 
\end{align}
On the gauge slice $\chi_i^{\text{GR}} = 0$, the constraint $\psi_i^{\text{GR}} = 0$ reduces to the PNW SSC: 
\begin{align}
    (\pi^{\hat{0}} + \mu) S_{\hat{0}\hat{i}} + \pi^{\hat{j}} S_{\hat{j}\hat{i}} = 0 
    \quad 
    \Longrightarrow
    \quad 
    S_{\hat{0}\hat{i}} = \frac{(\vec{\pi}\times \vec{S})_i}{\pi^{\hat{0}} + \mu} \,,
\end{align}
where the 3d spin vector is defined as usual,
$S_i = \frac{1}{2} \epsilon_{ijk} S^{\hat{j}\hat{k}}$.
Using \eqref{pi-p-cano}, we get 
\begin{align}
\label{S0i-GR}
    S_{\hat{0}\hat{i}} =  \frac{1}{\gamma + \sqrt{A}} \sqrt{\frac{A}{B}}\frac{(\vec{p}\times \vec{S})_i}{\mu} \,. 
\end{align}

\paragraph{Mass-shell constraint in GR} 

In Section~\ref{sec:probe-sch}, we obtained the potential for a spin-less probe in a Schwarzschild background via 
\begin{align}
\label{U-probe-sch-re}
\begin{split}
       &g^{\mu\nu} p_\mu p_\nu +\mu^2 = \frac{1}{B}(\eta^{\mu\nu} p_\mu p_\nu + \mu^2 +2\mu^2 U_0) \,,
\\ 
    &U_0 \equiv U_\text{probe,Sch} = \frac{1}{2} \left[ \gamma^2 \left(1 - \frac{B}{A} \right) + (B-1) \right] \,.  
\end{split}
\end{align}
For a spinning probe, the mass-shell condition reads
\begin{align}
\begin{split}
  \varphi_\text{GR} =  \frac{1}{2} \left( g^{\mu\nu} \pi_\mu \pi_\nu + \mu^2 \right) &= \frac{1}{2} g^{\mu\nu} (p_\mu p_\nu + p_\mu \omega_{\nu ab} S^{ab} ) + \frac{1}{2} \mu^2 + \cO(S^2) \,.
\end{split} 
\end{align}
Using \eqref{spin-conn-sch}, \eqref{pi-p-cano} and \eqref{S0i-GR}, we obtain the spin-linear terms: 
\begin{subequations}
  \begin{align}
     g^{00} p_0 \omega_0{}^{\hat{0}\hat{i}} S_{\hat{0}\hat{i}} &= +\frac{1}{2B} \frac{\gamma}{\gamma+\sqrt{A}} \frac{A'}{A r} \vec{S} \cdot (\vec{x} \times \vec{p}) \,, 
     \\ 
     \frac{1}{2} g^{kl} p_k \omega_l{}^{\hat{i}\hat{j}} S_{\hat{i}\hat{j}} &= -\frac{1}{2B} \frac{B'}{Br} \vec{S} \cdot (\vec{x} \times \vec{p}) \,.
\end{align}  
\end{subequations}
Factoring out the overall $1/B$ and absorbing it into the einbein $(e = B \tilde{e})$, we get
\begin{align}
    \tilde{\varphi}_\text{GR} \equiv B \varphi_\text{GR} = \frac{1}{2} \left( \eta^{\mu\nu} p_\mu p_\nu + \mu^2 \right) + \mu^2 (U_0 + U_1) \,, 
\end{align}
with $U_0$ shown in \eqref{U-probe-sch-re} and 
\begin{align}
\label{U1-cano}
    U_1 = \frac{\vec{S} \cdot (\vec{x} \times \vec{p})}{2\mu^2r} \left( \frac{\gamma}{\gamma+\sqrt{A}} \frac{A'}{A} - \frac{B'}{B} \right) 
    = \frac{\vec{S} \cdot (\vec{x} \times \vec{p})}{2\mu^2 r} \frac{\partial}{\partial r} \ln \left[ \frac{A}{B(\gamma+\sqrt{A})^2}\right] \,.
\end{align}
Both $U_0$ and $U_1$ are expressed in terms of the canonical $(\vec{x}, \vec{S})$ variables. For the covariant potential, 
we should trade $(\vec{x}, \vec{S})$ for $(y^\mu, s^\mu)$. 

\paragraph{Canonical spin from UEOB} 
Recall the constraints of the spinning UEOB:
\begin{align}
\begin{split}
      \psi_{i} &= \frac{1}{2} (\hat{p}^\mu + \Lambda^\mu{}_0) S_{\mu\nu} \Lambda^\nu{}_i = 0 \,, 
    \\
    \varphi &= \frac{1}{2} \left[ \eta^{\mu\nu} p_\mu p_\nu + \mu^2(1+2U) \right] = 0 \,. 
\end{split}
\end{align}
Under the canonical spin-gauge fixing, $\chi_i = \Lambda^0{}_i = 0$, 
we can eliminate $S_{0i}$ via 
\begin{align}
    S_{0i} = \frac{(\vec{p} \times \vec{S})_i}{\cE + \bar{\mu}} \,, 
    \qquad 
    \cE = p^0 = \mu\gamma \,, 
    \qquad 
    \bar{\mu} = \mu \sqrt{1+2U} \,.
\end{align}

\paragraph{Covariant potential} 

Having identified $(\vec{x}, \vec{p}, \vec{S})_\text{GR}$ with 
$(\vec{x}, \vec{p}, \vec{S})_\text{UEOB}$, we switch to the covariant variables: 
\begin{equation}
y^\mu = x^\mu - \frac{S^{\mu\nu} p_\nu}{|p|^2} \,, \quad
s^\mu = -\frac{1}{2}\epsilon^{\mu\nu\rho\sigma}\hat p_\nu S_{\rho\sigma} \,, \quad
p^\mu = (\cE, \vec{p}) \,.
\label{eq:eff_inv}
\end{equation} 
A bit of algebra shows 
\begin{equation}
\begin{split}
y^0 &= x^0 - \frac{S^{0k} p_k}{\bar{\mu}^2} = x^0 \,,
\\
\vec y &= \vec x - \frac{S^{k0}(-\cE) + S^{kj} p_j}{\bar{\mu}^2}\, \hat{e}_k
= \vec x + \frac{\vec S\times\vec p}{\bar{\mu}(\cE + \bar{\mu})}, 
\\
s^\mu &= \left(\frac{\vec p\cdot\vec S}{\bar{\mu}},\;\; \vec S + \frac{(\vec p\cdot\vec S)\vec p}{\bar{\mu} (\cE + \bar{\mu} )}\right) \,.
\end{split}
\label{eq:y_and_s}
\end{equation}
In the reference frame of the Schwarzschild metric, $r = |\vec{x}|$ is related to $\rs = |\vec{y}|$ by 
\begin{align}
\label{r-vs-rs}
    r = \left|\vec{y}-\frac{\vec{S} \times \vec{p}}{\bar{\mu} \left(\mathcal{E} + \bar{\mu} \right)}\right|
    = \rs+\frac{\vec{S} \cdot(\vec{y} \times \vec{p})}{\rs \bar{\mu} \left(\mathcal{E} +\bar{\mu} \right)}+\mathcal{O}\left(S^2\right) \,.
\end{align}
Applying it to $U_0$ in \eqref{U-probe-sch-re}, 
\begin{align}
    U_0(r) = U_0(\rs)  + \delta U (\rs) = U_0(\rs) +  (\delta r) 
    \frac{\partial}{\partial \rs} U_0(\rs) \,. 
\end{align}
With the dimensionless dressed mass 
\begin{align}
    \hat{\mu} = \left. \frac{\bar{\mu}}{\mu}\right|_{U=U_0} = \sqrt{1 + 2U_0} \,,
\end{align}
and $\delta r$ in \eqref{r-vs-rs}, we find
\begin{align}
    \delta U = \frac{\vec{S} \cdot (\vec{y} \times \vec{p})}{2\mu^2\rs} \frac{\partial}{\partial \rs} \ln (\gamma + \hat{\mu})^2 \,. 
\end{align}
The $\cO(S^1)$ probe potential is the sum of $U_1$ in \eqref{U1-cano} evaluated at $\bar{r}$ and $\delta U$ just obtained:
\begin{align}
    U^{(s^1)}_\text{probe,Sch} = U_1 + \delta U = \frac{\lambda_1}{2\rs} \frac{\partial}{\partial \rs} \ln\left[ \frac{A(\rs)}{B(\rs)} \left(\frac{\gamma + \hat{\mu}(\gamma,\rs)}{\gamma + \sqrt{A(\rs)}} \right)^2\right] \,,
\end{align}
where we used that the spin-orbit coupling \eqref{eq:lambda_def} equals $\lambda_1 = \vec{S}\cdot(\vec{y} \times \vec{p})/\mu^2$ in the rest frame of the background.

\subsection{Equivalence at 1PM} \label{sec:1pm-spin-equivalence}

In Section~\ref{sec:spin-1PM}, we presented two forms of the exact 1PM potential:
\begin{subequations}
\label{U1PM-both-re}
\begin{align}
    \mathcal U^{\rm (Kerr)}_{\rm 1PM} &= -\frac{GM}{h}\,\frac{\Rs}{\Ss}\left[(2\bg^2-1) - \frac{2\bg \lambda}{\Rs^2+\as^2}\right],
\\
    \mathcal U^{\rm (amp)}_{\rm 1PM} &= -\frac{GM}{2h}\sum_\pm\Big[(2\bg^2-1)\pm2\bg\sqrt{\bg^2-1}\Big]\frac{1}{\sqrt{(\ys\pm w)^2}}\,.
\end{align}   
\end{subequations}
Here we construct the canonical transformation relating the two. 

The canonical equivalence is stated as 
\begin{align}
    H' = e^{\{C, \circ\}} H = H + \{C, H\} + \frac{1}{2} \{ C, \{C, H\}\} + \cdots\,. 
\end{align}
In perturbation theory, one typically has 
\begin{align}
\begin{split}
   H &= H_0 + H_1 + H_2 + \cdots \,,
   \\
    C &= \quad \quad\;\;\, C_1 + C_2+ \cdots \,. 
\end{split}
\end{align}
The expansion of the equivalence to low orders reads
\begin{align}
\begin{split}
      H_0' &= H_0 \,,
      \\
      H_1' &= H_1 + \{C_1, H_0\} \,,
      \\
      H_2' &= H_2 + \{C_2, H_0\} + \{C_1, H_1\} + \frac{1}{2}\{ C_1 , \{ C_1 , H_0\}\} \,.
\end{split}
\end{align}
For our problem, $C$ is at 1PM and the free Hamiltonian is 
$(e_1 \varphi_1 + e_2 \varphi_2)_{U=0}$. Recall that 
\begin{align}
    \{ \varphi_- , \cU^{\text{(Kerr)}}_\text{1PM} \} = 0 =   \{ \varphi_- , \cU^{\text{(amp)}}_\text{1PM} \} \,.
\end{align} 
We look for a function $C$ satisfying 
\begin{align}
    \{ \varphi_-, C\} = \frac{1}{2} \{ p_1^2 - p_2^2, C\} = 0 \,,
\end{align}
and generating the 1PM difference 
\begin{align}
\label{C-def}
    \Delta \cU = \mathcal U^{\rm (amp)}_{\rm 1PM}  - \mathcal U^{\rm (Kerr)}_{\rm 1PM} = \ps \cdot \partial_{\ys} C \,. 
\end{align} 
Since the potential enters the constraints through $\frac{1}{2} \ps^2 + \mu^2 \cU$, the generator $C_1$ in the expansion above is $C_1 = \mu^2 C$.

Both potentials can be obtained by differentiating the Coulomb kernel,
\begin{subequations}
  \begin{align}
\cU^{\rm (Kerr)}_{\rm 1PM} &= k \left[(2\bar\gamma^2-1)\cos(\as\cdot\partial_{\ys})
   +2\bar\gamma\sqrt{\bar\gamma^2-1}\,
    (w\cdot\partial_{\ys})\frac{\sin(\as\cdot\partial_{\ys})}{\as\cdot\partial_{\ys}}\right]\frac1{\rs} \,,
 \label{eq:spinmap-kop}\\
\cU^{\rm (amp)}_{\rm 1PM} &= k \left[(2\bar\gamma^2-1)\cosh(w\cdot\partial_{\ys})
   +2\bar\gamma\sqrt{\bar\gamma^2-1}\,\sinh(w\cdot\partial_{\ys})\right]\frac1{\rs} \,,
 \label{eq:spinmap-aop}
\end{align}  
\end{subequations}
with $k = -GM/h$. 
In the Fourier representation, 
\begin{equation}
 F(\ys)=\int\frac{d^4q}{(2\pi)^3}\,
 \delta\!\left(\frac{q\cdot P}{\cM}\right)e^{iq\cdot \ys}\widetilde F(q),
 \qquad \widetilde{(1/\rs)}=\frac{4\pi}{q^2} \,, 
 \label{eq:spinmap-fourier}
\end{equation}
the two potentials are 
\begin{subequations}
  \begin{align}
 \widetilde{\cU}^{\rm (Kerr)}_{\rm 1PM} &= \frac{4\pi k}{q^2}
      \left[(2\bar\gamma^2-1)\cosh(q\cdot \as)
      +2i\bar\gamma\sqrt{\bar\gamma^2-1}\,(q\cdot w)
      \frac{\sinh(q\cdot \as)}{q\cdot \as}\right],
 \label{eq:spinmap-kft}
 \\
 \widetilde{\cU}^{\rm (amp)}_{\rm 1PM} &= \frac{4\pi k}{q^2}
      \left[(2\bar\gamma^2-1)\cos(q\cdot w)
      +2i\bar\gamma\sqrt{\bar\gamma^2-1}\,\sin(q\cdot w)\right].
 \label{eq:spinmap-aft}
\end{align}  
\end{subequations}
To compare the two, at fixed $q\cdot w$, define the entire function
\[
 f(z)=(2\bar\gamma^2-1)\cosh\sqrt z
      +2i\bar\gamma\sqrt{\bar\gamma^2-1}\,(q\cdot w)\,\frac{\sinh\sqrt z}{\sqrt z}.
\]
The brackets in \eqref{eq:spinmap-kft} and \eqref{eq:spinmap-aft} equal $f((q\cdot \as)^2)$ and $f(-(q\cdot w)^2)$, respectively. 
Using the divided difference 
\begin{align}
   f\llbracket u,t\rrbracket = \frac{f(u)-f(t)}{u-t} \quad \mbox{with} \quad 
   f\llbracket t,t\rrbracket = f'(t) \,,  
\end{align} 
we obtain
\begin{equation}
 \widetilde{\Delta \cU} = - \frac{4\pi k}{q^2}
 \big[(q\cdot \as)^2+(q\cdot w)^2\big]\,
 f\!\left\llbracket(q\cdot \as)^2,-(q\cdot w)^2 \right\rrbracket \,.
\end{equation}
Using the identity  
\begin{align}
    \epsilon_{\mu\nu\rho\sigma} \epsilon^{\alpha\beta\gamma\delta} = - \left[ \delta_{\mu}^{\alpha} \delta_{\nu}^{\beta} \delta_{\rho}^{\gamma} \delta_{\sigma}^{\delta} + \mbox{(signed permutations)} \right]\,, 
\end{align}
one can show that, on the 0PM energy shell $\ps^2 = p_\infty^2$, 
\begin{equation}
\displaystyle (q\cdot \as)^2+(q\cdot w)^2=w^2q^2+
  \frac{\ps\cdot q}{\ps^2}\left[ 2(\as\cdot \ps)(q\cdot \as)-\as^2(\ps\cdot q) \right].
 \label{eq:spinmap-gram}
\end{equation}
The first term cancels the Coulomb propagator. 
At each spin order it leaves a polynomial
in $q$, whose Fourier transform leaves $\delta(\rs)$ and its derivatives. 
The remaining term gives 
\begin{equation}
 \displaystyle
 \widetilde{C}(q) = \frac{4\pi i k}{\,\ps^2q^2}
  \left[2(\as\cdot \ps)(q\cdot \as)-\as^2(\ps\cdot q)\right]\,
  f\!\left\llbracket (q\cdot \as)^2,-(q\cdot w)^2\right\rrbracket \,. 
 \label{eq:spinmap-gen}
\end{equation}
Its Fourier transform gives the desired $C$ function in \eqref{C-def}.

\section{2PM with spin}
\label{sec:2pm-spin-more}

The scattering generator at 2PM contains a contribution from the
new 2PM potential and a contribution already fixed by the 1PM
interaction. This appendix separates these contributions and
derives the coefficients given in Section~\ref{sec:spin-2PM-paper}.
We first state the matching prescription, then evaluate the 1PM
iteration, and finally integrate the 2PM ansatz and compare the
coefficients of its spin structures. We use the Kerr-form potential
$\cU_{\rm 1PM}^{\rm (Kerr)}$ in \eqref{U1PM-spin-Kerr} and the covariant Dirac brackets
\eqref{eq:covariant-brackets}.%
The calculation retains total
spin degree at most two and assumes a scattering domain $\bg >1$. 

\subsection{Scattering input and matching prescription}
\label{app:matching}

In the quasi-Newtonian gauge, the interaction Hamiltonian is
$V=\mu\cU$. One insertion of $\cU_{\rm 2PM}$ and two insertions
of $\cU_{\rm 1PM}$ both contribute at order $G^2$.
The Magnus expansion expresses the second contribution as the
ordered bracket integral. 
In our sign convention, 
\begin{align}
 N_{(2)}
 &=\mu\int_{-\infty}^{\infty}d\tau\,\cU_{\rm 2PM}
   +\frac{\mu^2}{2}\int_{\tau_1>\tau_2}d\tau_1d\tau_2\,
      \left\{ \cU_{\rm 1PM}(\tau_1),\cU_{\rm 1PM}(\tau_2) \right\}_{\circ}.
 \label{eq:magnus}
\end{align}
The ordered bracket contribution on the right-hand side is denoted by
$N_{(2),\mathrm{iter}}$.

We evaluate the interaction on the 
0PM straight-line
trajectory specified by the incoming asymptotic momenta and impact
parameter. 
Choosing $\tau=0$ at closest approach on the unperturbed trajectory gives
\begin{align}
\begin{split}
  &\ys^\mu(\tau) =b^\mu+\frac{\ps^\mu}{\mu}\tau,
 \quad z =\frac{p_\infty}{\mu}\tau,
 \quad \rs^2 =b^2+z^2 \,,
 \\
 &\cE_{1,\mathrm C} =\frac{m_1(m_1+m_2\bg)}{\cM}, \quad
 \cE_{2,\mathrm C} =\frac{m_2(m_2+m_1\bg)}{\cM} \,,
\end{split}
 \label{eq:free-line}
\end{align}
where $p_a^2=-m_a^2$, and
$\cE_{a,\mathrm C}\equiv -P\cdot p_a/\cM$ are Lorentz scalars equal to
the incoming COM energies.
The impact parameter satisfies $b\cdot P=b\cdot \ps=0$, with
$b=\sqrt{b^2}>0$.
The momenta and spins are constant on this
unperturbed trajectory. 
 With $d\tau=\mu\,dz/p_\infty$ from \eqref{eq:free-line}, \eqref{eq:magnus} becomes the matching equation:
\begin{align}
 \mu\int_{-\infty}^{\infty}d\tau\,\cU_{\rm 2PM}
 =\frac{\mu^2}{p_\infty}\int_{-\infty}^{\infty}dz\,\cU_{\rm 2PM} = N_{(2)}-N_{(2),\mathrm{iter}}.
 \label{eq:matching}
\end{align}

We obtain the value of $N_{(2)}$ from the ancillary expressions for
generic spin orientations in Ref.~\cite{Bohnenblust:2024hkw}, with
the eikonal normalization of its Eq.~(4.27).\footnote{Specifically, we use
\texttt{eikNLO[0]}, \texttt{eikNLO[1]} and \texttt{eikNLO[2]}
from \texttt{results.mx}, with the notation documented in
\texttt{loadResults.wl}, accompanying version 2 of
arXiv:2410.23271. The file notation \texttt{d[u,v]} means
$u\cdot v$, and \texttt{l} denotes $\hat L$.
The file vector \texttt{\char92[CurlyEpsilon][a]} is
$\sqrt{\sigma^2-1}\,(\star a_a)$; it is not the normalized
dual $(\star a_a)$ defined in the paper.}
We first write the source invariants in the notation of that
paper. Its incoming four-velocities are $v_a^\mu=p_a^\mu/m_a$,
and its covariant spin-length vectors obey $a_a\cdot v_a=0$.
With $\sigma=v_1\cdot v_2$, the normalized orbital direction and
transverse dual are defined in its Eqs.~(3.15)--(3.16) by
\begin{align}
 \hat b^\mu =\frac{b^\mu}{|b|},\quad
 \;\hat L^\mu=(\star\hat b)^\mu,\quad
 (\star a_a)^\mu=\frac{\epsilon^{\mu\nu\rho\sigma}
v_{1\nu}v_{2\rho}a_{a\sigma}}{\sqrt{\sigma^2-1}}.
\end{align}
These definitions use the source's mostly-minus metric and
$\epsilon^{0123}=+1$, so that $v_a^2=1$ and $\hat L^2=-1$.
Contracting the dual vectors gives, in the same convention,
\begin{align}
\begin{split}
    (\star a_1)^2
 &=a_1^2+\frac{(a_1\cdot v_2)^2}{\sigma^2-1},
 \\
 (\star a_1)\cdot(\star a_2)
 &=a_1\cdot a_2
       -\frac{\sigma(a_1\cdot v_2)(a_2\cdot v_1)}{\sigma^2-1}. 
\end{split}
\end{align}
The body-2 identity follows by exchange.
We now change to our mostly-plus metric, identify
$\sigma\mapsto\bg$ and $|b|\mapsto b$, and use
\eqref{eq:lambda_def} and \eqref{eq:building_blocks}. Every expression on the left of the
following arrows uses the source's conventions; every expression
on the right uses ours:
\begin{align}
\begin{split}
    \hat L\cdot a_a
 &\longmapsto\frac{\lambda_a}{b\sqrt{\bg^2-1}},\\
 a_1\cdot v_2&\longmapsto-\frac{a_1\cdot p_2}{m_2}=\varrho_1,
 \qquad a_2\cdot v_1\longmapsto-\frac{a_2\cdot p_1}{m_1}=-\varrho_2,
 \\
 (\star a_a)^2
 &\longmapsto\frac{\varrho_a^2}{\bg^2-1}-a_a^2,\quad 
 (\star a_1)\cdot(\star a_2)
 \longmapsto\frac{\bg \varrho_1\varrho_2}{\bg^2-1}-a_1\cdot a_2. 
\end{split}
 \label{eq:source-map}
\end{align}
The velocity contractions use $a_a\cdot p_a=0$ and the opposite
signs in the definitions of $\varrho_1$ and $\varrho_2$.
The last two rules follow from the displayed dual contractions,
with $a_a^2\mapsto-a_a^2$ and
$a_1\cdot a_2\mapsto-a_1\cdot a_2$ under the metric change.
For the first rule, the Levi-Civita convention above and our
$\epsilon_{0123}=+1$ give the stated sign of $\lambda_a$.
Finally, we reverse the overall phase sign to obtain our
$N_{(2)}$; this sign is fixed by the spin-independent result
in Section~\ref{sec:3PM}.

\paragraph{Trajectory integrals}
Every integral along a single unperturbed trajectory is of the form
\begin{align}
 I_{k,n}\equiv\int_{-\infty}^{\infty}\frac{z^{2k}\,dz}{(b^2+z^2)^{n/2}}
 =b^{2k+1-n}\,
  \frac{\Gamma(k+\tfrac12)\,\Gamma(\tfrac{n-1}{2}-k)}{\Gamma(\tfrac{n}{2})}\,,
 \qquad n>2k+1\,,
 \label{eq:moments}
\end{align}
with integer $k\ge0$; odd powers of $z$ integrate to zero.
The iteration in \eqref{eq:magnus} involves integrals over the
ordered domain $z_1>z_2$. Its integrand is the bracket of one
function evaluated at two times, so it is antisymmetric under
$z_1\leftrightarrow z_2$. We restrict both variables to $|z_i|<T$ and take $T\to\infty$ at the end.
The substitution $(z_1,z_2)\to(-z_2,-z_1)$ keeps this ordered domain and
flips the sign of the part of the integrand with an even total power of
$z_1$ and $z_2$. Hence this part integrates to zero. 

In the remaining terms, one variable
appears with an odd power and the other with an even power.
Using $z^2=r^2-b^2$, we reduce the odd power to one, and integrate
over that variable first, with
$\int_{z}^{\infty}z'dz'/r'^{\,n}=r^{2-n}/(n-2)$.
The ordered integral then becomes a single one:
\begin{align}
 \int_{z_1>z_2}\!\!dz_1dz_2\left(\frac{z_1}{r_1^{n}}\frac{z_2^{2k}}{r_2^{m}}
 -\frac{z_1^{2k}}{r_1^{m}}\frac{z_2}{r_2^{n}}\right)
 =\frac{2}{n-2}\,I_{k,\,n+m-2}\,,\quad n>2\,,\quad n+m>2k+3\,,
 \label{eq:ordered-moments}
\end{align}
where $r_i=\sqrt{b^2+z_i^2}$. For $m\le 2k+1$ the double integral
converges only conditionally. It is then defined by a common cutoff
$|z_i|<T$ with $T\to\infty$, which gives the same value. The boundary term at $|z_i|=T$ vanishes as $T\to\infty$.

\subsection{Iteration of the Kerr-form 1PM potential}
\label{app:iteration}

To calculate the iteration, we must first differentiate the
potential as a function on the covariant phase space. Imposing
the free mass-shell conditions before differentiation can change
these derivatives. 
For a translation-invariant function $F$ of the relative variables,
\begin{align}
 \{P_\mu,F\}_{\circ}&=0,
 &\{\cM,F\}_{\circ}&=\{\bg,F\}_{\circ}
                      =\{\Pi^\mu{}_{\nu},F\}_{\circ}=0.
 \label{eq:centrality}
\end{align}
Consequently, functions of $\cM$, including $\bg$ and the COM
energy factors, and the projector $\Pi^\mu{}_{\nu}$ do not
contribute to brackets between translation-invariant functions.
This fixes how the energy-dependent coefficients are treated in
the calculation. Replacing $\bg$ by
$-p_1\cdot p_2/(m_1m_2)$ before differentiation would change this
off-shell prescription. We differentiate at fixed $\tau_1,\tau_2$,
then impose $p_a^2=-m_a^2$, and finally use
$z_i=p_\infty\tau_i/\mu$ in the integrals.

The nonzero brackets among the relative variables are
\begin{align}
\begin{split}
  \{\ys^\mu(\tau_1),\ys^\nu(\tau_2)\}_{\circ}
 &=\frac{\tau_2-\tau_1}{\mu}\Pi^{\mu\nu} 
                  +\sum_a\frac{\Sigma_{a\perp}^{\mu\nu}}{m_a^2}, \quad 
                  \{\as^\mu,\as^\nu\}_{\circ}=\sum_a\frac{\Sigma_{a\perp}^{\mu\nu}}{m_a^2}\,,
                  \\
 \{\ys^\mu(\tau),\ps^\nu\}_{\circ}&=\Pi^{\mu\nu},\qquad
 \{\ys^\mu(\tau),\as^\nu\}_{\circ}
       =\sum_a\frac{\Pi^\mu{}_\rho a_a^\rho\, \ps^\nu}{m_a^2},   
\end{split}
 \label{eq:reduced-brackets}
\end{align}
where $\Sigma_{a\perp}^{\mu\nu}\equiv
\Pi^\mu{}_\rho\Pi^\nu{}_\sigma\Sigma_a^{\rho\sigma}$, and
$\Sigma_a^{\mu\nu}$ is the tensor in
\eqref{eq:covariant-brackets}, evaluated on the free mass
shells. The projections are needed because $\Sigma_a^{\mu\nu}$ and
$a_a^\mu$ in general have components along $P^\mu$. The projected spin $\as$ is the one defined in
\eqref{eq:a0_def}. The calculation therefore uses the covariant
spin variables throughout.
For translation-invariant functions $F$ and $G$ at $\tau_1$ and
$\tau_2$, respectively, the chain rule gives
\begin{align}
\begin{split}
  \{F,G\}_{\circ}
 ={}&\partial_{\ys^\mu}F\,\partial_{\ps_\mu}G
      -\partial_{\ps_\mu}F\,\partial_{\ys^\mu}G
      +\frac{\tau_2-\tau_1}{\mu}
                       \partial_{\ys^\mu}F\,\partial_{\ys_\mu}G
 \\
 &+\sum_a\frac{\Sigma_a^{\mu\nu}}{m_a^2}
   \left(\partial_{\ys^\mu}F\,\partial_{\ys^\nu}G
           +\partial_{\as^\mu}F\,\partial_{\as^\nu}G\right)
 \\
 &+\sum_a\frac{a_a^\mu \ps^\nu}{m_a^2}
   \left(\partial_{\ys^\mu}F\,\partial_{\as^\nu}G
           -\partial_{\as^\nu}F\,\partial_{\ys^\mu}G\right).   
\end{split}
 \label{eq:contractions}
\end{align}
Here $F$ and $G$ are functions of $(\ys,\ps,\as)$ and $P^\mu$. We used
\eqref{eq:reduced-brackets}, and $P^\mu$ does not contribute by
\eqref{eq:centrality}. The derivatives with respect to the projected vectors
$\ys^\mu,\ps^\mu,\as^\mu$ are taken to be orthogonal to $P^\mu$.
They project $\Sigma_a^{\mu\nu}$ and $a_a^\mu$ automatically.
In the explicit momentum derivatives,
$\ys^\mu,\as^\mu$ are held fixed. The term proportional to
$\tau_2-\tau_1$ accounts for the time dependence of
$\ys^\mu(\tau_i)$; $\as^\mu$ is constant on the unperturbed
trajectory.
Below, we group this spin-independent time term with the
position-momentum terms. The remaining position-position term,
proportional to $\Sigma_a^{\mu\nu}$, is linear in spin.

The spin derivatives of $\lambda_a$ involve the covariant orbital
angular momentum
\begin{align}
 L^\mu\equiv\frac{1}{\cM}\,\epsilon^{\mu\nu\rho\sigma}
              P_\nu\ps_\rho\ys_\sigma\,,
 \qquad \lambda_a=\frac{h}{\mu}\,L\cdot a_a\,,
 \qquad L\cdot P=L\cdot\ps=L\cdot\ys=0\,,
 \label{eq:L-def}
\end{align}
which is constant on the unperturbed trajectory, with
$L^2=b^2p_\infty^2$.
The vector $\tilde w^\mu$ in \eqref{eq:w0_def} is obtained by the same
map from the spin instead of the position, with an additional factor
$-h/\mu$, so that $\lambda=\tilde w\cdot\ys=(h/\mu)\,L\cdot\as$.
The source vector $\hat L^\mu$ in \eqref{eq:source-map} equals
$-L^\mu/(b\,p_\infty)$; the sign is compensated by the
metric change in $\hat L\cdot a_a$.

\paragraph{Linear spin}
We now insert the spin expansion \eqref{eq:U1_kerr_exp} into
\eqref{eq:contractions}. At linear order in spin, the
position-momentum terms combine the spin-independent and
linear-spin parts of the potential. The spin-dependent
position-position term acts on two spin-independent parts.
Using $\lambda=\lambda_1+\lambda_2$ gives
\begin{align}
\begin{split}
 &\left.\{\cU_{\rm 1PM}(\tau_1),
                  \cU_{\rm 1PM}(\tau_2)\}_{\circ}\right|_{s^1}
 =\left(\frac{GM}{h}\right)^2\frac{z_1-z_2}{p_\infty}
 \bigg[\frac{6\bg(2\bg^2-1)\lambda(b^2+z_1z_2)(r_1^2+r_2^2)}
                  {r_1^5r_2^5}\\
 &\hspace{24mm}
 -\frac{m_1m_2(2\bg^2-1)^2}{\cM r_1^3r_2^3}
        \left(\frac{\cE_{1,\mathrm C}}{m_1^2}\lambda_1
                    +\frac{\cE_{2,\mathrm C}}{m_2^2}\lambda_2\right)
 \bigg].
\end{split}
\label{eq:linear-kernel}
\end{align}
The first term is the position-momentum contribution; the second
is the position-position contribution. At this order the
position-spin terms vanish because
$\ps^\mu\partial_{\as^\mu}\lambda=0$.
The spin-spin term vanishes because the two spin derivatives of
$\lambda$ are parallel to $L^\mu$.

All spin factors in \eqref{eq:linear-kernel} are constant
along the unperturbed trajectory. The two $z$-dependences are
integrated by \eqref{eq:ordered-moments}:
\begin{align}
\begin{split}
   \int_{z_1>z_2}\frac{(z_1-z_2)\,dz_1dz_2}{r_1^3r_2^3}
 &=2I_{0,4}=\frac{\pi}{b^3}\,,\\
 \int_{z_1>z_2}\frac{(z_1-z_2)(b^2+z_1z_2)(r_1^2+r_2^2)}
                         {r_1^5r_2^5}\,dz_1dz_2
 &=\frac83\left(b^2I_{0,6}-I_{1,6}\right)=\frac{2\pi}{3b^3}\,.
\end{split}
 \label{eq:ordered-integrals}
\end{align}
The spin-independent iteration also vanishes by
\eqref{eq:ordered-moments}: its integrand is proportional to
$(z_1-z_2)(b^2+z_1z_2)/(r_1^3r_2^3)$, which integrates to
$2(b^2I_{0,4}-I_{1,4})=0$.

We can now integrate each of the two terms in
\eqref{eq:linear-kernel}. The coefficient of $\lambda_1$
receives the integral $2\pi/(3b^3)$ from its first term and
$\pi/b^3$ from its second. Multiplication by $\mu^2/2$ from
\eqref{eq:magnus} and by the Jacobian
$d\tau_1d\tau_2=\mu^2dz_1dz_2/p_\infty^2$ gives
\begin{align}
 N_{(2),\mathrm{iter}}^{(1,0)}
 =\frac{\pi G^2Mm_1m_2\lambda_1}{4b^3(\bg^2-1)^{3/2}}
 \left[8h\bg(2\bg^2-1)
 -\frac{2m_2(m_1+m_2\bg)}{hM^2}(2\bg^2-1)^2\right].
 \label{eq:iteration-linear}
\end{align}
The $(0,1)$ term follows by particle exchange.

\paragraph{Quadratic spin}
All four types of bracket in \eqref{eq:contractions}
contribute at quadratic order in spin. The position-momentum
and position-spin terms preserve the total spin degree, so they
can combine the spin-independent and quadratic parts, or two linear
parts, of the potential. The spin-spin bracket
lowers the total spin degree by one, so its quadratic contribution
comes from the linear and quadratic terms of
$\cU_{\rm 1PM}^{\rm (Kerr)}$. The spin-dependent
position-position term contributes one power of spin and
therefore combines the spin-independent and linear terms of the
potential. Terms cubic
in spin are not needed: their only possible quadratic contribution
would contain a spin derivative of the spin-independent potential,
which vanishes.

For example, the spin derivatives needed in the spin-spin term
follow directly from \eqref{eq:U1_kerr_exp}:
\begin{align}
\begin{split}
     \frac{\partial}{\partial\as_\mu}
       \left(\left.\cU_{\rm 1PM}\right|_{s^1}\right)
 &=\frac{2GM\bg}{\mu}
                \frac{L^\mu}{\rs^3},\\
 \frac{\partial}{\partial\as_\mu}
       \left(\left.\cU_{\rm 1PM}\right|_{s^2}\right)
 &=-\frac{GM(2\bg^2-1)}{h}
   \left[\frac{\as^\mu}{\rs^3}
       -\frac{3(\as\cdot\ys)\ys^\mu}{\rs^5}\right].
\end{split}
\end{align}
The first derivative is independent of spin, the second is linear
in spin, and $\Sigma_a^{\mu\nu}$ supplies the remaining power.
Their two time assignments therefore give a quadratic-spin
contribution to the ordered bracket.

Substituting $\ys^\mu(z_i)=b^\mu+z_i\,\ps^\mu/p_\infty$ expresses the
integrand of each bracket as a sum of products of powers of $z_i$ and
$r_i^{-1}$, to which \eqref{eq:ordered-moments} applies term by term.
We show the spin-spin term as an example. Insert the two spin derivatives
above into the term proportional to
$\Sigma_a^{\mu\nu}\partial_{\as^\mu}F\,\partial_{\as^\nu}G$ in
\eqref{eq:contractions}, including both assignments of
the linear and quadratic potentials to $\tau_1,\tau_2$.
For any vector $V^\mu$ with $V\cdot P=0$, the condition
$a_a\cdot p_a=0$ gives
\begin{align}
 L_\mu\Sigma_a^{\mu\nu}V_\nu
 =\frac{m_a^2}{\cE_{a,\mathrm C}}(a_a\cdot\ps)(\ys\cdot V)
 -\left[\cE_{a,\mathrm C}(a_a\cdot\ys)
        -\frac{\ell}{\cE_{a,\mathrm C}}(a_a\cdot\ps)\right](\ps\cdot V)\,.
 \label{eq:L-Sigma}
\end{align}
Terms with one spin projection along $b$ and one along $\ps$
are of even total degree in $(z_1,z_2)$ and drop out. The remaining part of
the bracket integrand is
\begin{align}
\begin{split}
  &6\left(\frac{GM}{h}\right)^2
    \frac{\bg(2\bg^2-1)\cM p_\infty b^2}{m_1m_2}
 \left[\frac{\as\cdot b}{b^2}
              \sum_a\frac{\cE_{a,\mathrm C}}{m_a^2}(a_a\cdot b)
       -\frac{\as\cdot \ps}{p_\infty^2}
              \sum_a\frac{a_a\cdot \ps}{\cE_{a,\mathrm C}}\right]\\
 &\hspace{25mm}\times
       \left(\frac{z_1}{r_1^5r_2^3}
                         -\frac{z_2}{r_1^3r_2^5}\right).  
\end{split}
\end{align}
The spin contractions are constant along the trajectory, and
\eqref{eq:ordered-moments} with $(n,m,k)=(5,3,0)$ gives
\begin{align}
 \int_{z_1>z_2}dz_1dz_2
       \left(\frac{z_1}{r_1^5r_2^3}
                         -\frac{z_2}{r_1^3r_2^5}\right)
 =\frac23I_{0,6}=\frac{\pi}{4b^5}\,.
\end{align}
Multiplying by
$\mu^4/(2p_\infty^2)$ includes the Magnus factor and both time
Jacobians. This gives the spin-spin contribution displayed below.

Together, the four types of bracket give
\begin{align}
\begin{split}
 &\frac{4b^3\sqrt{\bg^2-1}}{\pi G^2Mm_1m_2}
                    N_{(2),\mathrm{iter}}\big|_{s^2}
 \\
 &=\frac{h(2\bg^2-1)^2}{\bg^2-1}
       \left[\as^2-\frac{3\lambda^2}{b^2(\bg^2-1)}\right]
       -\frac{12h\bg^2\lambda^2}{b^2(\bg^2-1)}\\
 &\quad+\mu\bg(2\bg^2-1)\sum_a\frac{\cE_{a,\mathrm C}}{m_a^2}
   \left[\frac{8\lambda\lambda_a}{b^2(\bg^2-1)}
       -\frac{4(\as\cdot b)(a_a\cdot b)}{b^2}\right]\\
 &\quad-\frac{\mu^2(2\bg^2-1)^2}{2h}\sum_a\frac{1}{m_a^2}
   \left[\frac{3(\as\cdot b)(a_a\cdot b)}{b^2}
      +\frac{(\as\cdot \ps)(a_a\cdot \ps)}{p_\infty^2}\right]\\
 &\quad+3\mu\bg(2\bg^2-1)\sum_a
   \left[\frac{\cE_{a,\mathrm C}}{m_a^2}
            \frac{(\as\cdot b)(a_a\cdot b)}{b^2}
       -\frac{(\as\cdot \ps)(a_a\cdot \ps)}
             {\cE_{a,\mathrm C}\,p_\infty^2}\right].
\end{split}
\label{eq:iteration-quadratic}
\end{align}
The four lines on the right are the position-momentum terms
(including the one proportional to $\tau_2-\tau_1$ in
\eqref{eq:contractions}), the position-position, the position-spin
and the spin-spin terms, in this order.

\subsection{Scattering generator and coefficient extraction}
\label{app:coefficients}

Applying \eqref{eq:source-map} to the cited result gives
the $(1,0)$ contribution to $N_{(2)}$,
\begin{align}
 N_{(2)}^{(1,0)}
  =\frac{\pi G^2Mm_1m_2\lambda_1}{4b^3(\bg^2-1)^{3/2}}\,
                 \frac{4m_1+3m_2}{M}\,\bg(5\bg^2-3).
 \label{eq:gr-linear}
\end{align}
Subtracting \eqref{eq:iteration-linear} from \eqref{eq:gr-linear} and
dividing by the integral \eqref{eq:linear-integral} of the potential
gives $c^{(1,0)}$ in \eqref{eq:linear-potential}.

At quadratic order, the iteration
\eqref{eq:iteration-quadratic} contains $\lambda^2$ and
contractions with $\ps$, whereas the potential is written using
$a_a\cdot a_b$, $\alpha_a\alpha_b$, and $\varrho_a\varrho_b$.
Before comparing coefficients, we must express both sides in the
same set of invariants. The conditions
$b\cdot \ps=b\cdot P=0$ and $a_a\cdot p_a=0$ give the Gram
identities
\begin{align}
\begin{split}
   \frac{\lambda_1^2}{b^2(\bg^2-1)}
 &=a_1^2-\frac{(a_1\cdot b)^2}{b^2}
                          -\frac{\varrho_1^2}{\bg^2-1},\\
 \frac{\lambda_1\lambda_2}{b^2(\bg^2-1)}
 &=a_1\cdot a_2-\frac{(a_1\cdot b)(a_2\cdot b)}{b^2}
                          -\frac{\bg \varrho_1\varrho_2}{\bg^2-1}.  
\end{split}
 \label{eq:impact-gram}
\end{align}
The body-2 identity follows by particle exchange. These identities
express the integrated iteration in terms of spin projections
along the impact parameter and the incoming momentum. They are
used on the scattering trajectory; they do not remove local
$\lambda_a\lambda_b$ terms from a potential at arbitrary phase-space points.

For the remaining momentum contractions, use
$\ps^\mu=(\cE_{2,\mathrm C}\,p_1^\mu
-\cE_{1,\mathrm C}\,p_2^\mu)/\cM$.
Since $a_a\cdot p_a=0$, the definitions in \eqref{eq:building_blocks} give
$a_1\cdot p_2=-m_2\varrho_1$ and $a_2\cdot p_1=m_1\varrho_2$.
Contracting $\ps^\mu$ with $a_a$ and dividing by
$p_\infty=m_1m_2\sqrt{\bg^2-1}/\cM$ yields the first line below.
For the second line, the projector in \eqref{eq:a0_def} gives
$\as^2=(a_1+a_2)^2+[(a_1+a_2)\cdot P]^2/\cM^2$.
Thus
\begin{align}
\begin{split}
     &\frac{a_1\cdot \ps}{p_\infty}
 =\frac{\cE_{1,\mathrm C}}{m_1\sqrt{\bg^2-1}}\varrho_1, 
 \quad 
 \frac{a_2\cdot \ps}{p_\infty}
 =\frac{\cE_{2,\mathrm C}}{m_2\sqrt{\bg^2-1}}\varrho_2,
 \\
 &\as^2 =a_1^2+a_2^2+2a_1\cdot a_2
              +\frac{(-m_2\varrho_1+m_1\varrho_2)^2}{\cM^2}.
\end{split}
 \label{eq:spin-relations}
\end{align}
These relations express the iteration in the basis of
\eqref{eq:building_blocks}. In the same basis, the contribution
to $N_{(2)}$ quadratic in the spin of body 1 is
\begin{align}
\begin{split}
 &\frac{4b^3\sqrt{\bg^2-1}}{\pi G^2Mm_1m_2}
                    N_{(2)}^{(2,0)}
 =\frac{f_1}{4(\bg^2-1)}a_1^2
       -\frac{3f_1}{8(\bg^2-1)}\frac{(a_1\cdot b)^2}{b^2}\\
 &\quad+\frac{3\varrho_1^2}{8(\bg^2-1)^2}
 \left[\frac{m_1}{M}(11-78\bg^2+75\bg^4)
                   +\frac{4m_2}{M}(1-9\bg^2+10\bg^4)\right].
\end{split}
\label{eq:gr-self}
\end{align}
Here $f_1$ is defined in \eqref{eq:f}. The mixed-spin
contribution is
\begin{align}
\begin{split}
 &\frac{4b^3\sqrt{\bg^2-1}}{\pi G^2Mm_1m_2}
                    N_{(2)}^{(1,1)}
 =\frac{2(-3+21\bg^2-20\bg^4)}{\bg^2-1}\,a_1\cdot a_2\\
 &\quad+\frac{3(3-21\bg^2+20\bg^4)}{\bg^2-1}
                    \frac{(a_1\cdot b)(a_2\cdot b)}{b^2}
       +\frac{\bg(3-37\bg^2+40\bg^4)}{(\bg^2-1)^2}\varrho_1\varrho_2.
\end{split}
\label{eq:gr-mixed}
\end{align}
The $(0,2)$ contribution follows by $1\leftrightarrow2$.
These expressions retain generic spin orientations, as supplied in
Ref.~\cite{Bohnenblust:2024hkw}. For spins aligned with the orbital
angular momentum, $a_a\cdot b=\varrho_a=0$, so that configuration alone
cannot determine the coefficients of all the quadratic structures.

Using \eqref{eq:impact-gram} and \eqref{eq:spin-relations}, we bring
the iteration \eqref{eq:iteration-quadratic} to the same basis.
For each pair $(a,b)$ of bodies, the terms with one factor of $a_a$
and one factor of $a_b$ then take the form
\begin{align}
 \frac{4b^3\sqrt{\bg^2-1}}{\pi G^2Mm_1m_2}
       \left(N_{(2)}-N_{(2),\mathrm{iter}}\right)\Big|_{a_aa_b}
 =A\,a_a\cdot a_b+B\,\frac{(a_a\cdot b)(a_b\cdot b)}{b^2}
       +C\,\varrho_a\varrho_b\,.
 \label{eq:ABC-def}
\end{align}
On the potential side, \eqref{eq:alpha-integral} and its analogue for
$\alpha_a^2$ show that $\alpha_a\alpha_b$ contributes to both $B$ and $C$.
Comparing the three structures, as in \eqref{eq:mixed-matching}, gives
\begin{align}
 \hat c(a_a\cdot a_b)=A\,,\qquad
 \hat c(\alpha_a\alpha_b)=\frac43B\,,\qquad
 \hat c(\varrho_a\varrho_b)
   =C-\frac{\cE_{a,\mathrm C}\cE_{b,\mathrm C}}{3m_am_b(\bg^2-1)}\,B\,.
 \label{eq:extraction-rules}
\end{align}
The results are \eqref{eq:mixed-coefficients} for $(a,b)=(1,2)$ and
\eqref{eq:self-coefficients} for $a=b=1$, after using the identities
\begin{align}
\begin{split}
 &\mu\left(\frac{\cE_{1,\mathrm C}}{m_1^2}
                         +\frac{\cE_{2,\mathrm C}}{m_2^2}\right)
 =\frac{2m_1m_2+\bg(m_1^2+m_2^2)}{hM^2}\,,
 \\
 &\frac{\cE_{1,\mathrm C}\cE_{2,\mathrm C}}{m_1m_2}
 =\bg-\frac{\nu(\bg^2-1)}{h^2}\,,\qquad
 \frac{\cE_{1,\mathrm C}^2}{m_1^2}
 =1+\frac{m_2^2(\bg^2-1)}{h^2M^2}\,,
\end{split}
 \label{eq:energy-identities}
\end{align}
which follow from \eqref{eq:free-line}. Particle exchange gives the
$(0,2)$ sector.

The two sources of each coefficient remain visible in the final form.
At fixed $\bg$ and $m_a$, the terms even in $h$ in
\eqref{eq:linear-potential}, \eqref{eq:mixed-coefficients} and
\eqref{eq:self-coefficients} come from the scattering input, and the
terms odd in $h$ are minus the iteration.

\paragraph{Example: mixed spin}
For $(a,b)=(1,2)$, the coefficients in \eqref{eq:ABC-def} are
\begin{align}
\begin{split}
 A&=\frac{2(-3+21\bg^2-20\bg^4)}{\bg^2-1}
       +\frac{4h(2\bg^2-1)^2}{\bg^2-1}+24h\bg^2
       -8\mu\bg(2\bg^2-1)\sum_a\frac{\cE_{a,\mathrm C}}{m_a^2}\,,
 \\
 B&=\frac{3(3-21\bg^2+20\bg^4)}{\bg^2-1}
       -\frac{6h(2\bg^2-1)^2}{\bg^2-1}-24h\bg^2\\
  &\quad+\frac{3(m_1^2+m_2^2)(2\bg^2-1)^2}{2hM^2}
       +9\mu\bg(2\bg^2-1)\sum_a\frac{\cE_{a,\mathrm C}}{m_a^2}\,,
 \\
 C&=\frac{\bg(3-37\bg^2+40\bg^4)}{(\bg^2-1)^2}
       -\frac{3h\bg(1-13\bg^2+14\bg^4)}{(\bg^2-1)^2}
       +\frac{8\mu\bg^2(2\bg^2-1)}{\bg^2-1}
          \sum_a\frac{\cE_{a,\mathrm C}}{m_a^2}\\
  &\quad+\frac{(2\bg^2-1)^2}{h(\bg^2-1)}
       \left[2\nu+\frac{m_1^2+m_2^2}{2M^2}
          \frac{\cE_{1,\mathrm C}\cE_{2,\mathrm C}}{m_1m_2}\right].
\end{split}
\end{align}
The first term in each coefficient is the scattering input
\eqref{eq:gr-mixed}, and the remaining terms are minus the iteration.
Inserting these coefficients into \eqref{eq:extraction-rules} and using
\eqref{eq:energy-identities} gives \eqref{eq:mixed-coefficients}.

\subsection{Threshold and probe checks}
\label{app:checks}

The potential coefficients contain factors $(\bg^2-1)^{-1}$ and
$(\bg^2-1)^{-2}$. To determine whether these are actual
singularities, their numerators must be expanded together with
the energy ratio $h$. At fixed masses,
\begin{align}
 h = \frac{\cM}{M}
 &=\sqrt{1+2\nu(\bg-1)}
  =1+\nu(\bg-1)-\frac{\nu^2}{2}(\bg-1)^2
                 +\mathcal O((\bg-1)^3).
\end{align}
After putting each coefficient over a common denominator, the
numerator's constant term vanishes for the simple poles. For the
double poles, both its constant and linear terms vanish.
All negative powers of $\bg-1$ therefore cancel.
For example, in the linear-spin
coefficient, the first-order term in the numerator is divided by
$\bg^2-1=2(\bg-1)+\mathcal O((\bg-1)^2)$. The result is
\begin{align}
 \lim_{\bg\to1}c^{(1,0)}
     =7-9\frac{m_1}{M}+7\frac{m_1^2}{M^2}-\frac{m_1^3}{M^3}.
\label{eq:linear-threshold}
\end{align}
The quadratic limits are
\begin{align}
\begin{split}
  \lim_{\bg\to1}\hat c(a_1\cdot a_2)&=-6+2\nu,
 \\
 \lim_{\bg\to1}\hat c(\alpha_1\alpha_2)&=26-8\nu,
 \\
 \lim_{\bg\to1}\hat c(\varrho_1\varrho_2)
       &=9-\frac{17}{2}\nu-\frac32\nu^2\,,
\end{split}
\label{eq:mixed-threshold}
\end{align}
and
\begin{align}
\begin{split}
  \lim_{\bg\to1}\hat c(a_1^2)
       &=-3+2\frac{m_1}{M}-\frac{m_1^2}{M^2},\\
 \lim_{\bg\to1}\hat c(\alpha_1^2)
       &=12-4\nu,\\
 \lim_{\bg\to1}\hat c(\varrho_1^2)
       &=9-\frac{35m_1}{2M}+\frac{23m_1^2}{2M^2}
          -\frac{2m_1^3}{M^3}-\frac{3m_1^4}{4M^4}\,,
\end{split}
\label{eq:self-threshold}
\end{align}
with the body-2 limits obtained by $1\leftrightarrow2$.
The scattering integrals are derived for $\bg>1$. The displayed
limits establish that the potential coefficients remain finite at
$\bg=1$. The change of variable $z=p_\infty\tau/\mu$ itself becomes
singular at that threshold, where $p_\infty=0$.

The linear-spin probe checks are given in
Section~\ref{sec:spin-2PM-paper}. At quadratic order, the matched
potential and the earlier Kerr-probe potential can differ by a
coordinate change. We therefore compare their contributions to
the scattering generator. For a spin-less probe in Kerr,
$a_1=0$, $m_1\to\mu$, $m_2\to M$, and $\mu/M\to0$ give
\begin{align}
 \cU_{\rm 2PM}^{(0,2)}\longrightarrow
 \frac{(GM)^2}{2\rs^4}\left[
       \frac{7-15\bg^2}{4}a_2^2
       +\frac{31\bg^2-7}{2}\alpha_2^2+\frac14\varrho_2^2\right].
\label{eq:quadratic-probe}
\end{align}
The term quadratic in the background spin in the Kerr-probe potential
\eqref{eq:kerr-probe-2PM} is
\begin{align}
 \cU_{\rm 0SF,2PM}^{(0,2)}=
 \frac{(GM)^2}{16\rs^4}\left[
       (11-27\bg^2)a_2^2+24(5\bg^2-1)\alpha_2^2
                                    -\frac{4\lambda_2^2}{\rs^2}\right].
\label{eq:kerr-quadratic}
\end{align}
To compare the two local potentials, we evaluate their difference
in the same limit, where $P^\mu/\cM\to p_2^\mu/m_2$ and hence
$\Pi^\mu{}_\nu a_2^\nu\to a_2^\mu$:
\begin{align}
\begin{split}
 \cU_{\rm 2PM}^{(0,2)}-\cU_{\rm 0SF,2PM}^{(0,2)}
 &=\frac{(GM)^2}{16\rs^4}\left[
       -3(\bg^2-1)a_2^2+4(\bg^2-1)\alpha_2^2
                                 +2\varrho_2^2+\frac{4\lambda_2^2}{\rs^2}\right]\\
 &=\frac{(GM)^2}{16\mu^2}\,\ps^\mu\partial_{\ys^\mu}
  \left[\frac{a_2^2(\ys\cdot\ps)
       -2(a_2\cdot\ys)(a_2\cdot\ps)}{\rs^4}\right].
\end{split}
\label{eq:probe-gauge}
\end{align}
In this limit, the scalars are
\begin{align}
 \ps^2=\mu^2(\bg^2-1), \quad
\alpha_2=a_2\cdot\ys/\rs, \quad 
\varrho_2=a_2\cdot\ps/\mu, \quad 
\lambda_2=L\cdot a_2/\mu .   
\end{align}
The last equality in \eqref{eq:probe-gauge} follows by differentiating the expression in
square brackets and using the
Gram identity for $(L\cdot a_2)^2$. The identity is given by
\begin{align*}
 (L\cdot a_2)^2
 ={}&(\rs^2\ps^2-\ell^2)a_2^2
     -\ps^2(a_2\cdot\ys)^2
     -\rs^2(a_2\cdot\ps)^2\\
    &+2\ell(a_2\cdot\ys)(a_2\cdot\ps),
\end{align*}
where we used $a_2\cdot P/\cM\to a_2\cdot p_2/m_2=0$ in this limit.
With it, the terms with $\ell$ from the derivative combine into $\lambda_2^2$.

Along the unperturbed trajectory,
$\ps^\mu\partial_{\ys^\mu}=p_\infty d/dz$. The numerator
inside the derivative grows at most linearly in $z$, whereas the
denominator grows as $z^4$, so the expression in square brackets
tends to zero at both limits of integration. Since
$d\ys^\mu/d\tau=\ps^\mu/\mu$, the contribution to the generator is
\begin{align}
 &\mu\int_{-\infty}^{\infty}d\tau\,
       \left(\cU_{\rm 2PM}^{(0,2)}
                         -\cU_{\rm 0SF,2PM}^{(0,2)}\right)
 =\frac{(GM)^2}{16}
   \left[\frac{a_2^2(\ys\cdot\ps)
       -2(a_2\cdot\ys)(a_2\cdot\ps)}{\rs^4}
   \right]_{\tau=-\infty}^{\tau=+\infty}=0.
\end{align}
The 1PM interactions also coincide in this limit, so their
iterations agree. The two quadratic probe potentials therefore
give the same 2PM scattering generator. Their difference is a
total derivative along the unperturbed motion, corresponding to
a coordinate-gauge transformation at the order considered.

\newpage 
\bibliographystyle{JHEP}
\bibliography{reference}

\end{document}